\documentclass[a4paper,11pt]{article}
\usepackage{jheppub} 
\usepackage{bm,amsmath,amssymb,slashed,graphicx,%
            enumerate,alltt,xspace,multirow,xcolor,mathrsfs,mathtools}
\usepackage{fancyvrb,upquote}
\usepackage{cancel}
\usepackage{float}

\usepackage{subcaption}

\usepackage{changes}

\definechangesauthor[name=pn, color=red]{pn}

\RequirePackage{braket}
\RequirePackage{graphicx}

\RequirePackage[numbers,sort&compress]{natbib}

\makeatletter
\g@addto@macro\bfseries{\boldmath}
\makeatother

\definecolor{labelkey}{rgb}{0,0.5,0.0}

\usepackage{listings}
\definecolor{darkgreen}{rgb}{0,0.4,0}
\DeclarePairedDelimiter{\abs}{\lvert}{\rvert}

\newcommand\mathd{\mathrm{d}}

\newcommand{\as}{\alpha_s}

\newcommand{\MSbar}{\ensuremath{\overline{\text{MS}}}}

\newcommand{\muF}{\mu_{\scriptscriptstyle \rm F}}
\newcommand{\muR}{\mu_{\scriptscriptstyle \rm R}}

\newcommand{\mtop}{m}

\newcommand{\POWHEG}{{\tt POWHEG}}
\newcommand{\POWHEGBOX}{{\tt POWHEG BOX}}

\newcommand{\POWHEGhvq}{{\tt POWHEG-hvq}}
\newcommand{\hvq}{\POWHEGhvq}
\newcommand{\hvqg}{{\tt hvq}}
\newcommand{\bbfourl}{{\tt POWHEG-BOX-RES/b\_bbar\_4l}}

\newcommand{\POWHEGbbfourl}{{\tt POWHEG-b\_bbar\_4l}}

\newcommand\mtt{M_{t{\bar t}}}

\newcommand{\thrt}{{\tt thr2}}
\newcommand{\bbfl}{{\tt bb4l}}

\newcommand\Hyp{{}_2\mkern-1.5mu F_1}
\newcommand\upperlower[2]{^{+#1}_{#2}}

\newcommand\aell{a_\ell}

\newcommand{\operator}[1]{{\mathbf #1}}

\title{Top-Antitop Production and Decay at Threshold\\
  with Off-Shell Top Quarks at the LHC}

\preprint{
  \begin{flushright}
CERN-TH-2026-365
  \end{flushright}
}

\author[a,b]{Luca Buonocore,}
\author[c,d]{Paolo Nason}

\emailAdd{luca.buonocore@cern.ch}
\emailAdd{paolo.nason@mib.infn.it}

\affiliation[a]{CERN, Theoretical Physics Department, CH-1211 Geneva 23,Switzerland}
\affiliation[b]{Albert Einstein Center for Fundamental Physics, Institut f\"ur Theoretische Physik, Universit\"at
Bern, Sidlerstrasse 5, CH-3012 Bern, Switzerland}
\affiliation[c]{INFN, Sez. di Milano-Bicocca}
\affiliation[d]{Dipartimento di Fisica G. Occhialini, Universit\`a degli Studi di Milano-Bicocca}

\date{Received: date / Accepted: \today}

\abstract{
  In this work we address the production of top-antitop pairs near threshold, in the
  framework of next-to-leading order parton level generators that can be interfaced
  to shower Monte Carlo programs. We consider two such generators: a version of the
  \hvq{} generator with an improved treatment of top off-shell effects, and the \bbfourl{}
  generator, which implements the full production and decay chain of the top quarks, and
  also includes non-resonant contributions.
  Addressing specifically problems raised by the
  presence of off-shell top quarks, we compute analytically the needed momentum-dependent Coulomb
  Green's function at leading and next-to-leading order in QCD, and implement it
  in the two parton level generators we are considering. Threshold-enhanced contributions
  already present at next-to-leading order in the parton level generators are properly
  subtracted to avoid overcounting. We propose a matching procedure that should account
  for hard production corrections, yielding contributions that are formally of the same
  order as the next-to-leading correction to the Green's functions.
  We then present a study of the impact of these corrections and of their potential relevance
  for current experimental measurements of top pair production near threshold.
  Our calculations have been implemented in a public code.
}


\begin{document}

\maketitle


\addtocontents{toc}{\protect\linespread{1.02}\protect\selectfont}
\section{Introduction}
\label{sec:intro}

The ATLAS and CMS experiments are both studying top-quark pair
production near threshold. An excess in the cross section in that region has
been reported by both experiments~\cite{CMS:2025kzt,ATLAS:2026dbe,CMS:2026ani}
prompting considerable theoretical activity aiming at understanding its origin.
The theoretical work has proceeded mainly along two directions. On one hand, the
contribution of a pseudoscalar coupled to the $t{\bar t}$ system has been added
to the production cross section~\cite{Fuks:2021xje}. More recently, higher-order
calculations of the pseudoscalar production cross section have appeared in
Refs~\cite{Klein:2026uoj,Huss:2026cqr}. On the other hand, higher-order effects
enhanced in the threshold region have been included within a non-relativistic
treatment~\cite{Fuks:2024yjj,Fadin:1990wx,Nason:2025hix,Sjostrand:2026rcz}.
The inclusion of threshold-enhanced corrections has been sometimes (somewhat
misleadingly) presented as the inclusion of toponium production in the cross
section, and the corresponding experimental results have consequently been
described as the observation of toponium at the LHC.
As pointed out in Ref.~\cite{Nason:2025hix}\footnote{ In
  Refs~\cite{Beneke:2011mq,Beneke:2016jpx} the same conclusion is reached
  regarding the total $t\bar{t}$ cross section. However, since the bin near
  threshold is rather large, those results are also relevant for the present
  case.} (that we will dub NRR from now on), however, threshold-enhanced effects
are not uniquely associated with toponium production (see also
Refs.~\cite{Braun:1968njz,Eides:2014swa,Melnikov:2014lwa,Beneke:2016jpx}). In
particular, the fixed-order QCD perturbative expansion, when carried out to
sufficiently high order (i.e. at N$^3$LO order), already includes the
contribution of bound states.

The calculation of threshold-enhanced effects is based upon the
resolvent of the Schrödinger equation for the $t{\bar t}$ system
\begin{equation}
  \operator{R}(E) = \frac{1}{E-\operator{H}}
\end{equation}
where $\operator{H}$ is the (reduced) Hamiltonian for the $t{\bar t}$ system.
The resolvent is a function of the energy of the $t{\bar t}$ system in its rest
frame, $E=\mtt-2m$, where $\mtt$ is the mass of the $t{\bar t}$ system and $m$
is the pole mass of the top quark. It is analytic in the complex plane with the
exclusion of the points where $E$ coincides with an eigenvalue of the
Hamiltonian (i.e. the bound states poles for negative $E$ and the continuum cut
for positive $E$).
Finite width effects can be included through the replacement
$E \to E+i\Gamma_{t{\bar t}}/2$, where $\Gamma_{t{\bar t}}=2\Gamma$ is the width
of the $t{\bar t}$ system, and $\Gamma$ is the width of the top quark.
The threshold-enhanced non-relativistic corrections at a given energy $E$
can be obtained from the imaginary part of the forward resolvent.
Schematically
\begin{equation}\label{eq:ImForwardResolvent}
  \sigma(E) = \sigma_0(E) \times \frac{{\rm Im}\langle 0 | \operator{R}(E+i\Gamma) | 0 \rangle }{{\rm Im}\langle 0 | \operator{R}_0(E+i \Gamma) | 0 \rangle },
\end{equation}
where $|0\rangle $ denotes the position eigenstate of the
reduced $t{\bar{t}}$ system at zero separation, and $R_0$ is
the free resolvent, namely the resolvent obtained by setting the strong
coupling to zero.
The zero-width form of Eq.~\eqref{eq:ImForwardResolvent} was used in NRR, while
its finite-width generalization was first obtained by Fadin and Khoze in
Ref.~\cite{Fadin:1988fn,Fadin:1987wz}, and used in
Refs~\cite{Fadin:1990wx,Sjostrand:2026rcz, Nason:2026oka}.
Within the same framework for describing threshold-enhanced
non-relativistic corrections, the resummation of additional
logarithmically enhanced contributions arising from soft-gluon
radiation has been considered up to next-to-leading logarithmic
accuracy in
Refs.~\cite{Kiyo:2008bv,Garzelli:2024uhe,Garzelli:2026ctb}.

In Ref.~\cite{Nason:2026oka} (from now on the NPRR paper), it was
pointed out that the implementation of threshold resummation within a
Monte Carlo generator poses an additional problem.
Formula~\eqref{eq:ImForwardResolvent} is only applicable after integration over
the virtualities of the top and antitop, whereas in a Monte Carlo simulation
these quantities take definite values for each generated event.\footnote{This
  problem was also recognized in Ref.~\cite{Sjostrand:2026rcz}, where possible
  remedies were proposed.}
It was argued in NPRR that, rather than the imaginary part of
the forward resolvent of
formula~(\ref{eq:ImForwardResolvent}), one should instead use the expression
\begin{equation}\label{eq:masterThreshold}
  \abs*{\langle 0 | \operator{R}(E+i\Gamma) | \vec{p}^{\,*} \rangle }^2\,,
\end{equation}
which depends upon the top (or antitop) momentum in the pair rest frame
$\vec{p}^{\,*}$ . In fact, in the on-shell limit $p^*$ is constrained by the
value of the invariant mass of the pair $\mtt$, and thus by $E$, while for
off-shell tops $p^*$ becomes independent of $E$.
This observation is not new. It was already considered in the
literature~\cite{Jezabek:1992np,Sumino:1992ai, Bach:2017ggt} in the context of
$t{\bar t}$ production in $e^+e^-$ annihilation near threshold, and the
formalism developed in
Ref.~\cite{Jezabek:1992np,Sumino:1992ai} has also been used in
Ref.~\cite{Fuks:2021xje} in the framework of hadronic collisions.

At first sight, one may choose to neglect the complication associated with
off-shell effects, since by an unrestricted integration in $\vec{p}^{\,*}$ of
formula~(\ref{eq:masterThreshold}) one recovers
Eq.~(\ref{eq:ImForwardResolvent}) as implied by the optical theorem.\footnote{In
  the following, approaches based upon Eq.~\eqref{eq:ImForwardResolvent} will be
  referred to as ``inclusive'', while those based upon
  Eq.\eqref{eq:masterThreshold} as ``exclusive''.} However, in NPRR it was also
  shown that, already at the Born level, imposing standard fiducial cuts on the
  top and antitop virtualities leads to a sizeable suppression of the threshold
  region as compared to the fully inclusive result (see Fig.~7 of NPRR).
The question of whether this suppression
persists in the presence of the threshold corrections embodied in
formula~\eqref{eq:masterThreshold}, remained unanswered in NPRR.

The purpose of the present work is to address the open question
formulated above. We do the following:
\begin{itemize}
  \item We derive a manageable analytical expression for
        Eq.~\eqref{eq:masterThreshold}. We do this both for the leading order
        Coulomb interaction, and also including corrections of relative order
        $\as$. To the best of our knowledge, this is the first publication where
        an analytic expression for these ${\cal O}(\as)$ corrections has been
        presented.
  \item We implement our formulae in Monte Carlo generators that correctly
        describe the phase space near threshold, including finite-width effects;
  \item We compare the resulting predictions with those obtained using the
        inclusive expression in Eq.~\eqref{eq:ImForwardResolvent}.
\end{itemize}
The \hvq{} generator~\cite{Frixione:2007nw} labelled as \thrt{} in NPRR already
implements the phase space taking into account off-shell effects for the
top quarks while treating the matrix
elements in the zero-width approximation, and is thus well suited for our
purpose. The \POWHEGbbfourl{} generator~\cite{Jezo:2016ujg}, labelled as \bbfl{},
which correctly implements finite-width
effects in both the phase space and the matrix elements, will also be considered.
We stress that these generators are already next-to-leading-order accurate and
matched to parton showers. To the best of our knowledge, our calculation
provides the first implementation of threshold effects both at leading and at
next-to-leading order in an NLO+PS generator for top-quark pair production in
hadronic collisions. In particular, it consistently avoids double counting with
the fixed-order calculation and retains the momentum dependence of the Green's
function required for the treatment of off-shell top quarks. Furthermore, hard
corrections to the resummation formula, which are of the same order as the NLO
corrections to the Green's function, are included using a multiplicative
matching scheme.

The paper is organized as follows. A formalism based upon the Sturmian
representation for the calculation of the Coulomb Green's function was
introduced long ago~\cite{Rotenberg1962,Hostler:1963zz,Hostler1970}. In
Section~\ref{sec:Sturm} we present a brief self-contained derivation of this
formalism. In Section~\ref{sec:redevFadin} we use it to obtain a simple
derivation of the formula of Ref.~\cite{Fadin:1988fn} for the inclusive case. In
Section~\ref{sec:mixedG} we use the Sturm formulation to derive a closed
expression for our main formula~\eqref{eq:masterThreshold} for the exclusive
case. An equivalent formula has already been obtained in the framework of
$e^+e^-$ annihilation in Ref.~\cite{Bach:2017ggt}.

In Section~\ref{sec:BoundState} we separate from the total result
the contribution to the Green's function arising from the bound states alone,
and in Section~\ref{sec:fixedOrderSubtr} we compute the fixed order terms that we should subtract when matching this result to an NLO generator. 
In Section~\ref{sec:numerics} we detail our numerical implementation of the
Green's function calculation.

In Section~\ref{sec:nlo_thr}, using the Sturm formalism, we compute analytically
the NLO corrections to the Coulomb Green's function. We present a relatively
simple derivation of a formula which is valid for negative energy and zero
width, and write down a formula identical to the previous one in this region but
valid also in the region of interest of any energy and finite width. Details on
the derivation of this last formula are given in Appendix~\ref{app:S_an}. A
confirmation of its correctness can be easily obtained numerically by checking
the equality of the two formulas in the common domain of validity.

As a byproduct of the formalism used in Section~\ref{sec:nlo_thr}, we also re-derive
in Section~\ref{sec:FadinKhozeNLO} a formula for the corrections of relative order
$\as$ to the inclusive Fadin-Khoze formula.

Besides the NLO corrections to the Green's function, in order to achieve NLO
accuracy, we should also include NLO corrections to the hard interaction. We
approach this problem by implementing a scheme of multiplicative matching as
discussed in Section~\ref{sec:nlo_thr_match}.

Section~\ref{sec:pheno} deals with our phenomenological results. In
Section~\ref{sec:Plots} we study the cross section differential in the
$t{\bar t}$ invariant mass. We find that, in the presence of fiducial cuts on
the top and antitop virtualities, the inclusive treatment leads to a
substantially larger suppression of the cross section in the region right below
the nominal threshold. This is a consequence of the fact that, in the exclusive
approach, the phase-space suppression sets in at considerably lower energies
than in the inclusive treatment, as clearly demonstrated by the study presented
in Fig.~\ref{fig:massCutsStudy}.

In Section~\ref{sec:tables} we provide representative cross sections obtained
with our generators in the region $\mtt<350\,$Gev and $p^{*}<50\,$GeV, that we
dub the ATLAS bin. Leading order and next-to-leading order cross sections
are presented, with and without the inclusion of leading threshold corrections.
They are obtained both with a Monte Carlo level reconstruction of the top
particles, and with a reconstruction based upon the final state leptons and
jets. We find that a jet radius of $R=1.5$ is best suited to avoid distortions
of the top reconstruction peak, and thus we use this value for our simulations.

In Section~\ref{sec:NLOTC1} we discuss the effect of the inclusion of the
next-to-leading correction to the threshold resummation formula. It is found
that the scale factor dependence is strongly reduced when this correction is
included. It also indicates to which region it is better to restrict the choice
of the scale factor. In this section we also present our best estimate for the
cross section in the ATLAS bin, and we give our recommandation for the settings
to use in our code to determine the central values and the errors.

In Section~\ref{sec:scalechoice} we compare the use of a dynamical scale choice,
which is mandatory for a Monte Carlo generator, with a scale appropriate for the
particular bin size that has been measured. We show that our prescription for
the dynamical scale produces results that are close in central values to the
fixed scale ones, albeit with larger errors.

Moreover, as done in the NRR and NPRR references, in Section~\ref{sec:ordbyord}
we show that by expanding our result in perturbation theory, after the inclusion
of terms of relative order $\as^3$, very little is gained by including the full
resummation. This confirms the fact that for integrated cross sections over
large enough bins comprising the threshold region the resummation of threshold
effects is not really needed.

In Section~\ref{sec:HO} we estimate the impact of higher-order corrections to
the Green's function. Firstly, we made a numerical estimate of higher-order
effects that arise from second order corrections to the static potential
stemming from running coupling effects and from further expanding
the Green function. Secondly, in Section~\ref{sec:BKMP} we consider available
higher-order corrections to the fully inclusive cross sections
(Refs~\cite{Beneke:2015kwa,Beneke:2024sfa}) in the framework of $e^{+}e^{-}$
annihilation into top pairs.

In Section~\ref{sec:Conc} we give our conclusions.

\section{Calculation of the Green's Function}\label{sec:Sturm}
In this section we compute the Green's function for the Coulomb problem of the
$t\bar{t}$ system. At the leading order level for the Coulomb interaction
our result is not new. However, we are formulating it in a language that makes
it easy to extend the calculation with the inclusion of next-to-leading
corrections, and furthermore it leads to fairly simple formulae.

The Green's function is defined by the equation
\begin{equation}
  \left[ i \frac{\partial}{\partial t} - \operator{H} \right] \operator{G}(t)
  =  \delta (t)  \mathbf{1}
\end{equation}
where $\operator{H}$,  $\operator{G}$ and ${\mathbf 1}$ are
to be interpreted as Hilbert space operators.
The retarded solution is given by
\begin{equation}
\operator{G}(t) =  -i\theta (t) \exp [- i \operator{H} t].
\end{equation}
The usual coordinate space Green's function is defined as
\begin{equation}
  G(t,\vec{r}',\vec{r})\equiv\langle \vec{r}' |  \operator{G}(t) | \vec{r} \rangle
\end{equation}
and satisfies the equation
\begin{equation}
  \left[ i \frac{\partial}{\partial t} - H \right] G(t,\vec{r}',\vec{r})
  =  \delta (t)  \delta^3(\vec{r}'-\vec{r}),
\end{equation}
where $H$ stands for the ordinary Hamiltonian differential operator acting
on the coordinate $\vec{r}$.
The resolvent is the Fourier transform of the retarded Green's function
\begin{equation}
\int_{-\infty}^\infty \mathd t \, e^{i(E+i\epsilon)t}\, \operator{G}(t) = -i \int_0^{\infty} \mathd
  t \exp [i (E - \operator{H} + i \epsilon) t] \\
   =  \frac{1}{E - \operator{H} + i \epsilon} \equiv \operator{G}(E + i
  \epsilon),
\end{equation}
and we will denote it (with a slight abuse of notation) as $\operator{G}(E)$.
Finite width effects are accounted for by analytically continuing the argument
of the resolvent to $E+i\Gamma$.
As discussed in~NRRP we need the expectation value of $\operator{G}(E)$
between the position eigenstate at $\vec{r}=0$ and a three momentum eigenstate.

\subsection{The $t{\bar t}$ Non-Relativistic Hamiltonian}
The leading order non-relativistic Hamiltonian
for the $t\bar{t}$ bound state is
\begin{eqnarray}
H_{\rm full} &=&  -\frac{1}{2m} \nabla^2_{x_t}  -\frac{1}{2m} \nabla^2_{x_{\bar{t}}}
-\frac{a_\ell}{|\vec{x}_t-\vec{x}_{\bar t}|}
                 = H+H_{\rm CM}, \\
  H&=&-\frac{1}{2\hat{m}} \nabla^2_x-\frac{a_\ell}{|\vec{x}|}, \label{eq:NRHdef}\\
  H_{\rm CM}&=&-\frac{1}{2(2m)} \nabla^2_X \nonumber ,
\end{eqnarray}
where $H$ is the reduced Hamiltonian, $H_{\rm CM}$ is the Hamiltonian describing
the motion of the centre of mass, $m$ is the top mass,
$\vec{x}_{t}$, $\vec{x}_{\bar t}$ are the coordinates of the top and
antitop, $\vec{x}=\vec{x}_{t}-\vec{x}_{\bar t}$,
$\vec{X}=(\vec{x}_{t}+\vec{x}_{\bar t})/2$, and $\hat{m}=m/2$ is the reduced mass
for the $t{\bar t}$ system. The coupling $a_\ell$, where $\ell=1$ or 8 for the
$t\bar{t}$ pair in a colour singlet or octet configuration, is given
by the strong coupling constant multiplied by the corresponding colour factor,
i.e. $C_F=4/3$ for the singlet, and $-1/(2C_A)=-1/6$ for the octect.
We write the 
corresponding Schr{\"o}dinger equation as
\begin{equation}
  \left[ - \frac{1}{2 \hat{m}} \nabla^2 - \frac{a_\ell}{r} \right] \psi = E \psi
  .
\end{equation}

\subsection{The Sturm wavefunction}
We focus upon the case $E<0$, introduce the following notation
\begin{equation}
  \kappa \equiv \sqrt{- 2 \hat{m} E} = \sqrt{- m E}\\
\end{equation}
and re-write $a_\ell$ as $\nu/(2\hat{m})$, considering now $\nu$ as a free variable.
We write the Schrödinger equation in two equivalent forms:
\begin{eqnarray}
  \left[ - \nabla^2 - \frac{\nu}{r} \right] \psi &=& - \kappa^2 \psi,  \label{eq:schr}\\
  \left\{\sqrt{r} [- \nabla^2 + \kappa^2] \sqrt{r} \right\} 
  \frac{\psi}{\sqrt{r}} &=& \nu \frac{\psi}{\sqrt{r}}. \label{eq:Sturm}
\end{eqnarray}
Both equations can be viewed as an eigenvalue problem. At fixed $\nu$,
Eq.~(\ref{eq:schr}) is the standard Schrödinger problem, with eigenvalue
$-\kappa^2$. Eq.~(\ref{eq:Sturm}) also represents an eigenvalue problem, since
the operator in the curly braket is Hermitian and positive for $\kappa^2>0$,
thus its eigenvectors form a complete set. In this case $\kappa$ is regarded as
fixed, and $\nu$ are the (positive) eigenvalues.

For $\kappa^2>0$ and $\nu>0$, solutions of the Sturm equation~(\ref{eq:Sturm})
must also be solutions for the bound states of the Schr\"odinger
equation~(\ref{eq:schr}). Such solutions are written as
\begin{equation}
  \psi_{nlm} (\vec{r}) = R_{n l} (r; \kappa) Y_{l m}  (\vec{r} / r)\,,
\end{equation}
where
\begin{equation} R_{n l} (r;\kappa) = N_{n l} e^{- r\kappa}(2r\kappa)^l
  L^{2 l + 1}_{n - l - 1} (2 r\kappa).
\end{equation}
Here $Y_{lm}(\vec{r}/r)$ denote the spherical harmonics and
  $L_k^\alpha(x)$ the generalized Laguerre polynomials of degree $k$, with
  $k=n-l-1$ and $\alpha=2l+1$.
For the Schrödinger equation~(\ref{eq:schr}), we have $\kappa=\nu/(2n)$, whereas
for the Sturm equation~(\ref{eq:Sturm}), $\kappa$ is a free positive
parameter, and instead $\nu$ is given by $2 n \kappa$. In the Schr\"odinger case
we have the orthogonality relation (for an appropriate choice of the
normalization $N_{n l}$)
\begin{equation}\label{eq:schrOrtho}
  \int \mathd^3 \vec{r} \psi_{nlm}^\star (\vec{r}) \psi_{n'l'm'} (\vec{r})
  = \delta_{nn'} \delta_{ll'} \delta_{mm'},
\end{equation}
that holds when keeping $\kappa=\nu/(2n)$ and $\nu$ fixed.
For the Sturm problem, the orthogonality condition follows immediately from
the form of eq.~(\ref{eq:Sturm}), and is given by
\begin{equation}\label{eq:SturmOrtho}
  \int \frac{\mathd^3 \vec{r}}{r} \psi^\star_{nlm} (\vec{r}) \psi_{n'l'm'} (\vec{r})
  = \delta_{nn'} \delta_{ll'} \delta_{mm'}.
\end{equation}
that holds for fixed positive $\kappa$. Observe that in this case the normalization $N_{n l}$
is different than in the Schrödinger case.

Since the Sturm eigenfunctions form a complete set, they satisfy the completeness relation
\begin{equation} \sum_{n l m}  \frac{1}{r} \psi_{n l m} (\vec{r})
  \psi^\star_{n l m} (\vec{r}') = \delta^{(3)} (\vec{r} - \vec{r}'), \label{eq:sturmCompleteness}
\end{equation}
while the set of the Schr\"odinger solution for fixed $\nu>0$ and $\kappa=\nu/(2n)$
do not form a complete set. The Schr\"odinger operator for $\nu>0$ is not
negative definite, and thus solutions with $\kappa^2<0$ also exist, and correspond to
asymptotically-free states.

In the following we will only need the Sturm wavefunctions for $l=0$. In this
case, dropping the unneeded dependence on $l$ and $m$, we write
\begin{equation} \psi_n (r) =
  \frac{\kappa}{\sqrt{n \pi}} e^{- r \kappa} L^1_{n -
    1} (2 r \kappa) , \label{eq:Psir}
\end{equation}
where the normalization factor is chosen to satisfy Eq.~(\ref{eq:SturmOrtho}), so that
\begin{equation}   \int \frac{\mathd^3 \vec{r}}{r} \psi_n (r) \psi_{n'} (r)
=4\pi  \int \mathd r\;r\, \psi_n (r) \psi_{n'} (r)   = \delta_{nn'}.
\end{equation}
\subsection{The Green's function}
The Schr{\"o}dinger Green's function can be computed in terms of the Sturm's
wave functions. We compute if first for $E<0$ (defining, as before,
$\kappa=\sqrt{-m E}$), and extend it later to the relevant region by analytic
continuation. We assume the following ansatz
\begin{equation}
  G(E,\vec{r}', \vec{r}) = \sum_{n l m}
  \psi^\star_{n l m} (\vec{r}') \psi_{n l m} (\vec{r}) A_{_{n l m}}\,.
\end{equation}
We must have
\begin{eqnarray*}
  &  & \\
  \left( - \frac{\kappa^2}{2 \hat{m}} - H \right) G(E,\vec{r}',\vec{r}) & = & \delta(\vec{r}-\vec{r}') .
\end{eqnarray*}
Using (see eq.~(\ref{eq:Sturm}))
\begin{equation}
  \left[ - \nabla^2 +\kappa^2 \right] \psi_{n l m}
  =  \frac{\nu_n}{r} \psi_{n l m},
\end{equation}
using Eq.~\eqref{eq:NRHdef} and setting $\nu_n=2n\kappa$,
we get
\begin{equation}
  \left( - \frac{\kappa^2}{2 \hat{m}} - H \right) \psi_{n l m} =
  - \left(\frac{-\nabla^2 + \kappa^2}{2 \hat{m}} - \frac{a_\ell}{r}
  \right) \psi_{n l m}
   =  - \left(  \frac{\nu_n}{2 \hat{m}}  \frac{1}{r} - \frac{a_\ell}{r} \right)
  \psi_{n l m}
\end{equation}
and thus
\begin{equation} \left( - \frac{\kappa^2}{2 \hat{m}} - H \right) G(E,\vec{r}',\vec{r}) = - \sum_{n l m} \left(
   \frac{\nu_n}{2 \hat{m}} - a_\ell \right) \frac{1}{r} \psi^\star_{n l m}
   (\vec{r}') \psi_{n l m} (\vec{r}) A_{n l m} \end{equation}
The right hand side must be a delta function. This is the case if
\begin{equation}
  \left(  \frac{\nu_n}{2 \hat{m}} - a_\ell \right) A_{n l m} = - 1,
\end{equation}
which yields
\begin{equation} \left( - \frac{\kappa^2}{2 \hat{m}} - H \right) G(E,\vec{r}',\vec{r})
  = \sum_{n l m} \frac{1}{r} \psi^\star_{n l m}
   (\vec{r}') \psi_{n l m} (\vec{r}) = \delta^3(\vec{r} - \vec{r}')
 \end{equation}
by completeness~(\ref{eq:sturmCompleteness}).
Thus
\begin{equation} G(E,\vec{r}', \vec{r}) = \sum_{n l m}
  \frac{\psi^\star_{n l m} (\vec{r}') \psi_{n l m} (\vec{r})}{a_\ell -
   \frac{\kappa}{\hat{m}} n},  \end{equation}
with $a_\ell = \alpha C_\ell$ (for the singlet $C_1 = C_F$) and $\kappa = \sqrt{- 2
\hat{m} E} =\sqrt{- m E} $.

The denominator can be conveniently written as
\begin{equation}
  \frac{1}{a_\ell - \frac{\kappa}{\hat{m}} n} =  \frac{1}{2}  \frac{1}{a - x n},
\end{equation}
where $x = \kappa / (2\hat{m}) = \kappa/m$
and $a = \aell/2$,
yielding our final expression
\begin{equation}
  G(E, \vec{r}', \vec{r}) = \frac{1}{2} \sum_{n l m}
  \frac{\psi^\star_{n l m} (\vec{r'}) \psi_{n l m}
    (\vec{r})}{a - x n}. \label{eq:Greens0}
\end{equation}

\subsection{Re-derivation of the Fadin-Khoze formula}\label{sec:redevFadin}
As $\vec{r}\to 0$ only the $l=0$, $m=0$ wavefunctions survive.
Thus we can write forward Green's function as
\begin{equation}
  G(E, \vec{0}, \vec{0})= \frac{1}{2} \lim_{\vec{r} \to 0}\sum_{n} 
  \frac{\psi_n (\vec{0}) \psi_n
    (\vec{r})}{a - x n}\,.
\end{equation}
 Writing
\begin{equation}
  \frac{n}{a-xn}=-\frac{1}{x}-\frac{a}{n x^2}+\frac{a^2}{nx^2(a-nx)}
\end{equation}
we get
\begin{align}
  G(E, \vec{0}, \vec{r})
  &=G^{(a^0)} (E, \vec{0}, \vec{r})+G^{(a)}(E, \vec{0}, \vec{r})+G^{\rm (rest)}(E, \vec{0}, \vec{r})
       \\ \label{eq:ga0}
  G^{(a^0)}(E, \vec{0}, \vec{0})
  &= \lim_{\vec{r}\to 0}
      \frac{1}{2} \sum_{n} \psi_{n} (\vec{0}) \psi_{n}
      (\vec{r})\left(-\frac{1}{nx}\right), 
       \\ \label{eq:ga}
  G^{(a)}(E, \vec{0}, \vec{0})
  &= \lim_{\vec{r}\to 0}
      \frac{1}{2} \sum_{n} \psi_{n} (\vec{0}) \psi_{n}
      (\vec{r})\left(-\frac{a}{n^2 x^2}\right), 
       \\ \label{eq:grest}
  G^{\rm (rest)}(E, \vec{0}, \vec{0})&=\frac{1}{2\pi} \sum_{n}
  \frac{\kappa^2 a^2}{nx^2(a - x n)},
\end{align}
where eq.~(\ref{eq:grest}) follows from
\begin{equation} \label{eq:psi0}
  \psi_n(0)=\frac{\sqrt{n}\kappa}{\sqrt{\pi}},
\end{equation}
which in turn follows from eq.~(\ref{eq:Psir}) using the relation $L^1_{n-1}(0)=n$.
Unfortunately we cannot take the $\vec{r}\to 0$ limit inside the summation in
eqs.~(\ref{eq:ga0}) and~(\ref{eq:ga})
since the sum would diverge.

Considering first eq.~(\ref{eq:ga0}), using~(\ref{eq:Psir}) we get
\begin{equation}
 G^{(a^0)}(E, \vec{0}, \vec{0})
  =  - \lim_{\vec{r}\to 0}
  \frac{\kappa^2}{2\pi x} \sum_{n}\frac{1}{n}e^{-r\kappa}L^1_{n-1}(2\kappa r).
\end{equation}
Using the generating function relation
\begin{equation}
  \sum_{n=0}^\infty t^n L^1_n(x)=\frac{1}{(1-t)^2}e^{-tx/(1-t)},
\end{equation}
we find
\begin{equation}
  \sum_{n=1}^\infty \frac{1}{n} L^1_{n-1}(2\kappa r)=\sum_{n=1}^\infty
  \int_0^1 \mathd t\,t^{n-1} L^1_{n-1}(2\kappa r) = \int_0^1\frac{\mathd t}{(1-t)^2}
   e^{-t/(1-t)(2\kappa r)}
   =\frac{1}{2\kappa r}
\end{equation}
where the integration is easily performed by changing variable to $t/(1-t)$.
This leads to
\begin{equation}
  G^{(a^0)}(E, \vec{0}, \vec{0})=\lim_{r\to 0} \frac{\kappa^2}{2\pi x}
  \frac{-e^{-r\kappa}}{2\kappa r}=\lim_{r\to 0} \frac{m}{4\pi}\left[-\frac{1}{r}+\kappa\right].
\end{equation}

Introducing the finite width of the top, we replace $E \to E + i \Gamma$. We
notice that the real part is divergent, but for the Fadin-Khoze formula we only
need the density of states, which is proportional to its imaginary part. In fact
\begin{equation}
  \rho(E) =-\frac{1}{\pi}{\rm Im} \langle \vec{0} |
  \frac{1}{E + i \Gamma-\operator{H}} | \vec{0} \rangle\,.
\end{equation}
Hence
\begin{equation}
  \rho^{(a^0)}=-\frac{1}{\pi} {\rm Im}  G^{(a^0)}(E+i\Gamma, \vec{0}, \vec{0}) = -\frac{m^2}{4\pi^2} {\rm Im}\, x.
\end{equation}
With a slightly more complex
procedure we can also determine $ \rho^{(a)} $. We have
\begin{equation}
 G^{(a)}(E+i\Gamma, \vec{0}, \vec{0})
  = - \lim_{\vec{r}\to 0}
  \frac{a\kappa^2}{2\pi x^2} \sum_{n}\frac{1}{n^2}e^{-r\kappa}L^1_{n-1}(2\kappa r),
\end{equation}
and
\begin{equation}\label{eq:Lon2sum}
 \sum_{n=1}^\infty \frac{L^1_{n-1}(y)}{n^2}=1-\gamma_E-\log y+o(y^0),
\end{equation}
where the ``little o'' notation $o(y^0)$ means something that
vanishes as $y$ goes to zero.
Thus
\begin{eqnarray}
  G^{(a)}(E+i\Gamma, \vec{0}, \vec{0})
  &=& -\lim_{\vec{r}\to 0} \frac{a m^2}{2\pi} {\rm Im} (1-\gamma_E-\log(2\kappa r)).
      \nonumber \\
  \rho^{(a)}&=&-\frac{1}{\pi} {\rm Im} \, G^{(a)}(E+i\Gamma, \vec{0}, \vec{0})=-\frac{a m^2}{2\pi^2} {\rm Im}(\log x),
\end{eqnarray}
and our final result is
\begin{eqnarray}
  \rho &=& - \frac{m^2}{4\pi^2}\,{\rm Im}\left[ x + 2a\,\log(x)+ \sum_{n=1}^\infty
           \frac{2a^2}{n(a - x n)} \right] \nonumber \\
       &=&  - \frac{m^2}{4\pi^2}\,{\rm Im}\left[ x + 2a\,\log(x)+ 2 a \psi(1-a/x) \right]
           ].
\end{eqnarray}
This form is well known (see for example Ref.~\cite{Pivovarov:1999is}).
It is easily seen to coincide with the Fadin-Khoze result~\cite{Fadin:1988fn}.

\subsection{The Mixed Green's function}\label{sec:mixedG}
We need to compute
\begin{equation}
  G(E,\vec{0},\vec{p})=\frac{1}{2}\sum_{n}\frac{\psi_n(0) \psi_n(p)}{a-xn},
\end{equation}
where by a slight abuse of notation we imply that the $p$ argument corresponds to the Fourier
transform of the corresponding function.
We have
\begin{equation}
  \psi_n (\vec{p})
  = 2 \pi \int r^2 \mathd r \int \mathd \cos \theta\;
      e^{i r p \cos \theta}\psi_n(r)
  = 2 \pi \int r \mathd r \frac{1}{i p} [e^{i
      r p} - e^{- i r p}]\psi_{n}(r) ,
\end{equation}
so
\begin{equation}
  \psi_n (\vec{p}) = \frac{2\pi \kappa}{\sqrt{\pi n}}
  \frac{1}{i p} \int r \mathd r [e^{i r p} - e^{- i r p}] e^{- r \kappa} L^1_{n-1} (2 r \kappa).
\end{equation}
Using the Laguerre integral
\begin{equation}
  \int_0^\infty \mathd y \,y\, e^{-s y} \, L^1_{n-1}(y)= n \frac{(s-1)^{n-1}}{s^{n+1}}\,,
\end{equation}
we obtain
\begin{equation}
  \psi_n (\vec{p}) = 
  \sqrt{\pi n} \frac{1}{2 i \kappa p} \left[
   \frac{\left( \frac{p + i \kappa}{2 i \kappa} - 1 \right)^{n - 1}}{\left(
       \frac{p + i \kappa}{2 i \kappa} \right)^{n + 1}} - (i \to -i)\right]= \frac{\sqrt{\pi n}(2i\kappa)}
 {p(p^2+\kappa^2)}\left[z^n-z^{-n}\right], \label{eq:psi_p}
\end{equation}
where
\begin{equation}
  z=\frac{p-i\kappa}{p+i\kappa}.
\end{equation}
Inserting eqs.~(\ref{eq:psi_p}) and (\ref{eq:psi0}) in eq.~(\ref{eq:Greens0}) we find
\begin{equation}
  G(E,0, \vec{p})  =  \frac{1}{2} \sum_{n = 1}^{\infty}
  \left( \frac{\kappa \sqrt{n}}{\sqrt{\pi}} \right)   \frac{\sqrt{\pi n} (2
  i \kappa)}{p(p^2 + \kappa^2)}  \frac{z^n - z^{- n}}{a - n x}
   =  \sum_{n = 1}^{\infty} \frac{i \kappa^2}{p} \frac{1}{p^2 + \kappa^2}
  \frac{n[z^n - z^{- n}]}{a - n x}. \label{eq:master}
\end{equation}
We carried out our reasoning for $E$ real and negative, thus $|z|=1$ in our
derivation. The summation in eq.~(\ref{eq:master}) does not converge in an ordinary sence,
since for large $n$ all terms have the same absolute value. We can proceed by
separating out its dominant large $n$ term, which corresponds to
the Green's function for zero coupling, and sum up the corresponding geometric
series
\begin{align}\label{eq:master0}
  G^{(0)}(E,0, \vec{p}) &= \sum_{n = 1}^{\infty} \frac{i \kappa^2}{p} \frac{1}{p^2 + \kappa^2}
  \frac{n[z^n - z^{- n}]}{- n x} \nonumber \\ &= -\frac{i \kappa^2}{xp} \frac{1}{p^2 + \kappa^2}
  \left[\frac{1}{1-z}-\frac{1}{1-z^{-1}}\right]=-\frac{m}{p^2+\kappa^2},
\end{align}
which is the free Green's function. The remaining part
is
\begin{equation}
  G^{(C)}(E,0, \vec{p})  =  \sum_{n = 1}^{\infty} \frac{i \kappa^2 [z^n - z^{- n}]}{p(p^2 + \kappa^2)}\left[\frac{n}{a - n x}+\frac{1}{x}\right]=
  \frac{1}{m} \frac{i a}{v\left(v^2 + x^2\right)}
  \sum_{n = 1}^{\infty}\frac{z^n - z^{- n}}{(\frac{a}{x}-n)}, \label{eq:master1}
\end{equation}
where $v=p/m$,
so that now $G(E,0,\vec{p})=G^{(0)}(E,0,\vec{p})+G^{(C)}(E,0,\vec{p})$. The summation
in eq.~(\ref{eq:master1}) is now well defined on the circle $|z|=1$. We will
need its analytic continuation away from the unit circle, since at the
end we must replace $E \to E+i\Gamma$, so that $\kappa$ becomes complex.
Notice that the factor of $1/2$ in front
of $\Gamma$ is not present, since $E$ is the sum of the top and antitop energy.
We then have
\begin{eqnarray}
  x&=& \gamma_--i\,\gamma_+, \\
  \gamma_\pm&=&\sqrt{\frac{\sqrt{E^2+\Gamma^2}\pm E}{2m}}.
\end{eqnarray}
This expression for $x$ allows for the analytic continuation from negative to positive
values of $E$. For $E<0$ and small $\Gamma$ it is real with a small
negative imaginary part. Furthermore, we have
\begin{equation}
  z=\frac{v-ix}{v+ix}=\frac{v-\gamma_+-i\,\gamma_-}{v+\gamma_++i\,\gamma_-}
  =\frac{v^2-\frac{\sqrt{E^2+\Gamma^2}}{m}- 2i v\gamma_-}{(v+\gamma_+)^2+\gamma_-^2}.
\end{equation}
Thus $|z|<1$ and ${\rm Im}(z)<0$.
We now use the relation
\begin{equation}\label{eq:HypExpansion}
  \Hyp(1; 1-c; 2-c; z)=\frac{1-c}{z}\sum_{n = 1}^{\infty}\frac{z^n}{(n-c)}
\end{equation}
that follows straightforwardly from the power series definition of the
Hypergeometric function, and write
\begin{equation}\label{eq:G1Final}
  G^{(C)}(E,0, \vec{p})  =-
  \frac{1}{m} \frac{i}{v\left(v^2 + x^2\right)}\frac{a}{1-\frac{a}{x}}
  \left[z\;
    \Hyp\left(1; 1-\frac{a}{x}; 2-\frac{a}{x}; z\right) - (z\to z^{-1})\right].
\end{equation}
Eq.~(\ref{eq:G1Final}) can be put in a form that has a clearer physical meaning.
We begin by introducing the abbreviation
\begin{equation}
  F(c,z)=\Hyp(1; 1-c; 2-c; z).
\end{equation}
Using the fact that we always have $|z|<1$ ${\rm Im}\, z<0$ (in order to be on the right
branch of the logarithm), and setting $b=a/x$, we can write
\begin{eqnarray}
  z^{-1}F(b,z^{-1})
  &=&\frac{1-b}{b} F(1-b,z)+z^{-1}\Gamma(2-b)\Gamma(b) e^{(b-1) \log(-z^{-1})} \nonumber \\
  &=& \frac{1-b}{b}\left[F(1-b,z)-\Gamma(1-b)\Gamma(1+b) e^{b \log(-z^{-1})} \right]
\end{eqnarray}
Using eq.~(\ref{eq:HypExpansion}) we find
\begin{equation}
  F(1-b,z)=\frac{b}{z}\sum_{n=1}^\infty \frac{z^n}{n-1+b}=1+b\sum_{n=1}^\infty \frac{z^n}{n+b}=1+\frac{bz}{1+b}F(-b,z),
\end{equation}
and then rewrite eq.~\eqref{eq:G1Final} as
\begin{align}
  G^{(C)}(E,0, p)
  = &-  \frac{1}{m} \frac{ix}{v\left(v^2 + x^2\right)}
  \bigg[\frac{z b F(b,z)}{1-b}-\frac{z b F(-b,z)}{1+b}
  \nonumber \\
  &+\Gamma(1-b)\Gamma(1+b) e^{b \log(-z^{-1})} -1 \bigg].
\end{align}
Using again  eq.~(\ref{eq:HypExpansion}) and the known properties of the $\Gamma$ function we arrive at our final formula
\begin{eqnarray}\label{eq:G1NiceForm}
  G(E,0, p) & = & - \frac{1}{m} \frac{1}{\left(v^2 + x^2\right)} + G^{(C)} (E,0, p), \nonumber \\
  G^{(C)}(E,0, p) &=& -  \frac{1}{m} \frac{ix}{v\left(v^2 + x^2\right)}
  \left[2b^2\sum_{n=1}^\infty \frac{z^n}{n^2-b^2}+ \frac{\pi b}{\sin(\pi b)} e^{b\log(-z^{-1})}-1\right],
\end{eqnarray}
and we also summarize here the definition and the values of the parameters
\begin{eqnarray}
  a &=& \frac{a_\ell}{2}= \left\{
        \begin{matrix}\frac{\as C_F}{2} \quad \mbox{for the singlet state}, \\
          \frac{-\as}{4 n_c} \quad \mbox{for the octect state},
        \end{matrix} \right. \\
  x &=& \sqrt{\frac{-E-i\Gamma}{m}}=\sqrt{\frac{\sqrt{E^2+\Gamma^2}-E}{2m}}
        -i\sqrt{\frac{\sqrt{E^2+\Gamma^2}+E}{2m}} \label{eq:xdef}, \\
  b &=& \frac{a}{x}, \\
  v &=& \frac{p}{m}, \\
  z &=& \frac{v-ix}{v+ix}.
\end{eqnarray}
Formula~(\ref{eq:G1NiceForm}) is easily
amenable to numerical evaluation by simple summation of the
series, which is convergent in the region of interest.

\section{Bound State Contribution} \label{sec:BoundState}
Recalling that $x$ is real when $E<0$, the poles associated with the bound
state are readily apparent. They arise from the first two terms
in the square bracket of eq.~(\ref{eq:G1NiceForm}) when $b$ is an integer.
However, we do not expect any pole if $a$ (and thus also $b$)
is negative, thus some cancellation must take place. In fact, when $b$ is near a non-zero
integer $n$, the pole structure
arising in the second term of eq.~(\ref{eq:G1NiceForm}) is
\begin{equation}
  \frac{\pi b}{\sin(\pi b)} e^{b\log(-z^{-1})}=
  \frac{\pi b(-)^n e^{b\log(-z^{-1})}}{\sin(\pi (b-n))}\approx \frac{b (-)^n(-z)^{-n}}{b-n}
  \approx \frac{2b^2\, z^{-n}}{b^2-n^2}.
\end{equation}
Introducing the notation $x_n$ and $z_n$ for $x$ and $z$ evaluated at $E=-ma^2/n^2$, near the pole we have
\begin{equation}
    G^{(C)}(E,0, p)
  \approx -  \frac{1}{m} \frac{ix}{v\left(v^2 + x^2\right)}
  \left[2b^2\frac{z^{|n|}-z^{-n}}{n^2-b^2}\right]\approx
     \frac{2 a^{2 }}{v} \frac{ i x_n}{v^2 + x_n^2}
  \left[\frac{1 }{n^2} \frac{z_n^{|n|}-z_n^{-n}}{E+\frac{m a^2}{n^2}}\right]\,.
\end{equation}
Thus, for positive coupling, $b$ is positive and so is $n$, yielding
a non-vanishing result. On the other hand, if the coupling is negative then $-n=|n|$,
and the poles cancel as expected. This also suggests a way to express the contribution
to the Green's function due to the bound states alone when $a>0$.
It is given by
\begin{equation}
  G^{({\rm Bs})}(E,0, p) = \frac{2 a^{2 }}{v}\sum_{n=1}^\infty  \frac{i x_n}{v^2 + x_n^2}
  \left[\frac{1 }{n^2} \frac{z_n^{|n|}-z_n^{-n}}{E+\frac{m a^2}{n^2}}\right]
\end{equation}
Notice that for $E$ near the bound state energies, $x_{n}=\sqrt{-E_{n}/m}$ is of
order $a$, so that the full contribution to the Green's function is of order
$a^{3}$ as is well known. This result can also be obtained by simple algebraic
manipulations starting directly from the projection of the resolvent on the
discrete spectrum of the system
\begin{equation}
  {\bf G}^{({\rm Bs})}(E) = \sum_{n,n'=1}^\infty|n \rangle \langle n | \frac{1}{E-{\bf H}} | n' \rangle \langle n' |=\sum_{n=1}^\infty \frac{|n \rangle \langle n|}{E-E_n},
\end{equation}
where now $|n\rangle $ are the normalized eigenstates of $\operator{H}$,
i.e. $\operator{H}|n\rangle = E_n|n\rangle$.
Notice that in the squared Green's function the contribution of the
bound states appear not only as the square of $G^{({\rm Bs})}(E,0, p)$, but
also in an interference term with the continuum contribution. The
interference term vanishes in cross sections that are inclusive in the
tops virtualities, but must otherwise be considered.

\section{Contribution of order $\as$ and $\as^2$} \label{sec:fixedOrderSubtr}
When using NLO and NNLO generators, a subtraction needs to be performed at order
$\as$ and $\as^2$ in order to avoid overcounting.
To this end, we first isolate the terms of order $\as$ and $\as^2$
in the Green's function.
From eq.~(\ref{eq:G1NiceForm}) we find
\begin{equation}
  G^{(\as^2)}(E,0, p)= G^{(\as^0)}(E,0,p)
  \left[1+i \frac{a}{v} \log(-z^{-1})
    + i\frac{a^2}{v x} \left(2 {\rm Li}_2(z)+\frac{1}{2} \log^2(-z^{-1})+\frac{\pi^2}{6}\right)
  \right],
\end{equation}
so that the correction to its square is
\begin{eqnarray}\label{eq:sbtrTermbb4l}
  |G(E,0, p)|^2
  &=&  |G^{(\as^0)}(E,0,p)|^2
      \Bigg[1+\frac{2a}{v}{\rm Re}(i \log(-z^{-1})) + \frac{a^2}{v^2}|\log(-z^{-1})|^2 
      \nonumber \\
  &-&
     \frac{a^2}{v} 2\, {\rm Im} \left[ \frac{1}{x} \left(2 {\rm Li}_2(z)+\frac{1}{2} \log^2(-z^{-1})+\frac{\pi^2}{6}\right)  \right]
    + {\cal O}(a^3)\Bigg].
\end{eqnarray}
Eq.~(\ref{eq:sbtrTermbb4l}) truncated at order $a$
provides the term to be subtracted in conjunction
with the \bbfl{} generator.

When using the \thrt{} one, for any configuration of the full $t\bar{t}$ phase
space, the projected phase space where the matrix elements are evaluated is
above threshold and $v$ should be evaluated according to $\mtt$, which is
preserved by the projection, and the top mass adopted in the projection. In this
way, the subtraction term matches the $1/v$ singularity appearing in the virtual
matrix element, namely
\begin{eqnarray}\label{eq:sbtrTermthr2l}
  |G(E,0, p)|^2 & \approx &  |G^{(\as^0)}(E,0, p)|^2
  \Bigg[1+\frac{\pi a}{v} + {\cal O}(a^2) \Bigg].
\end{eqnarray}

\section{Numerical implementation of the Green's function and its perturbative expansion} \label{sec:numerics}
Our final formula~(\ref{eq:G1NiceForm}) is expressed in terms of a
convergent expansion in the domain of interest. The convergence of the sum
can be improved by writing
\begin{equation}
  \sum_{n=1}^\infty \frac{z^n}{n^2-b^2}=\sum_{n=1}^\infty \frac{z^n}{n^2}
  + \sum_{n=1}^\infty z^n\left[\frac{1}{n^2-b^2}-\frac{1}{n^2}\right]
  ={\rm Li}_2(z)+ \sum_{n=1}^\infty \frac{b^2z^n}{n^2(n^2-b^2)}.
\end{equation}
 This procedure can be generalized by writing
\begin{equation}
  \frac{1}{(n^2-b^2)} = \frac{b^{2m}}{n^{2m}(n^2-b^2)}+\sum_{k=0}^{m-1}\frac{b^{2k}}{n^{2(k+1)}}
\end{equation}
so that
\begin{equation}\label{eq:powerexp}
 \sum_{n=1}^\infty \frac{z^n}{(n^2-b^2)} =  \sum_{n=1}^\infty \frac{b^{2m}z^n}{n^{2m}(n^2-b^2)}+\sum_{k=0}^{m-1}b^{2k}{\rm Li}_{2(k+1)}(z)
\end{equation}

Now the convergence problem near $|z|\to 1$ has been displaced to the
polylogarithms. These can be evaluated by power expansion if $|z|$ is
sufficiently smaller than 1, but can also be evaluated using
Jonquière formula
\begin{equation}
  \mathrm{Li}_n(e^u)=\sum_{k=0}^{n-2}\zeta(n-k)\frac{u^k}{k!}+
  \frac{u^{n-1}}{(n-1)!}\left(\sum_{k=1}^{n-1}\frac{1}{k}-\log(-u)\right)
+\sum_{k=n}^\infty \zeta(n-k)\frac{u^k}{k!},
\end{equation}
which has radius of convergence $|u|=|\log z|<2\pi$, and yields
very good convergence in a circular stripe containing the unit circle.
In practice we never need $|z|>1$. We thus use the series expansion
up to machine precision if $|z|<0.7$, and Jonquière formula otherwise.

Formula~(\ref{eq:powerexp}) also allows us to perform a power
expansion in the coupling constant of the Green's function.
We immediately find
\begin{equation}
  G^{(C)}(E,0,p)=-\frac{1}{m}\frac{ix}{v(v^2+x^2)} \left[ 2\sum_{k=0}^\infty b^{2(k+1)}{\rm Li}_{2(k+1)}(z)
    +\frac{\pi b}{\sin(\pi b)} e^{b\log(-z^{-1})}-1\right].
\end{equation}
The second term in the square bracket can be expanded in powers of $b$ with standard algebraic
codes. The power expansion in $b$ is obviously convergent as long as $b<1$ (we remind the reader
that we always have $|z|<1$).

\section{Next-to-leading order threshold corrections}
\label{sec:nlo_thr}

In this work we are interested in the pair invariant-mass threshold,
$\mtt \simeq 2\mtop$, where the relative velocity $v$ of the top quarks is
small. At leading power in $v$, the production cross section in each colour
representation factorizes into a short-distance hard function and a potential
function~\cite{Ju:2020otc}. Therefore, at next-to-leading order, relative $\as$
corrections to both the hard and potential functions must be considered.

The same counting also admits terms of the form $v(\as/v)^n$. One possible
source is interference between an $S$-wave and a $P$-wave production amplitude.
In the spin-summed cross section, such interference would give a term
proportional to $\beta\cos\theta$, where $\beta$ is the top-quark speed at Born
level and $\theta$ is the angle between the top quark and the incoming parton in
the pair rest frame. This term vanishes upon integration over $\cos\theta$, but
could in principle contribute to an angular distribution.

In hadronic collisions, terms proportional to $\beta\cos\theta$ cannot be
present in gluon fusion because of symmetry considerations, and cannot arise in
$q{\bar q}$ annihilation, since charge asymmetries in top pair production are
known to arise only at NLO~\cite{Brown:1979dd,Nason:1989zy}. A quick inspection
of the Born heavy quark production formulae (see for example eqs.~(2.1) and
~(2.2) in NRR) confirms this fact. Notice that for top pair production in
$e^+e^-$ annihilation there is a charge asymmetry due to charge-conjugation
violating couplings at leading order, and this argument does not hold.

More subtleties may arise if we consider spin dependent cross sections. These
can be found in Ref.~\cite{Bernreuther:2004jv}, section II.1. There we see,
however, that in the $gg$ channel corrections proportional to $\cos\theta$ have
a further $v^2$ suppression. For the remaining one in the $q\bar{q}$ channel, we
should remember that such channel is subleading at the LHC, and that,
furthermore, it is in a colour octet configuration, yielding a much smaller
coupling.

We thus believe that, at the level of precision that we are considering, it is
safe to ignore effects of order $v(\as/v)^n$ induced by $P$-wave
  amplitude. In the following we address only the hard matching and potential
corrections.

\subsection{Next-to-leading order corrections to the Green's function}
\label{sec:nlo_thr_greens}

We now derive the first-order correction to the mixed coordinate--momentum
Coulomb Green function induced by the one-loop correction to the static
potential. The derivation is based on the same Sturmian representation used for
the leading Coulomb Green function and leads to a convergent series in positive
powers of $z$ and an explicitly analytic continuation term.

The one-loop potential in momentum space is given by~\cite{Fischler:1977yf,Billoire:1979ih}
\begin{equation}
  V^{\rm (NLO)}(q)=-a_\ell\frac{4\pi}{q^2}\left[1+\frac{\as}{4\pi}\left(\beta_0 \log\frac{\mu^2}{q^2}+c_{1}\right)\right]
\end{equation}
where we assume that the coupling constant in $a_\ell$ is evaluated at the scale $\mu$, and
\begin{align}
   \beta_{0} &= \frac{11 C_{A}-4T_{f}n_{f}}{3} \,
  \\ c_1&=\frac{31}{9}C_A-\frac{20}{9}T_f n_f\,,
\end{align}
with $C_A=3$, $T_f=1/2$ and $n_f$ is the number of active flavours.
In coordinate space
\begin{equation}
  V^{\rm (NLO)}(r)=-\frac{a_\ell}{r}\left[1+\frac{\as}{4\pi}(2\beta_0 \log(\mu r) + 2\gamma_E\beta_0+ c_1)\right].
\end{equation}
The above formula holds if $a_{\ell}$ is evaluated in the $\overline{\rm MS}$
scheme. Following NPRR, we will use the strong coupling defined in the potential
scheme
\begin{equation}
  \alpha_s=\alpha_s^{({\rm \overline{MS}})}\left(1+\frac{\as}{4\pi} c_1\right),
\end{equation}
and thus we will drop the $c_1$ term in the following and we implicitly assumed
that $a_{\ell}$ is evaluated in the potential scheme. Using this convention the
next-to-leading correction to the static potential is
\begin{equation}
    \delta V_\beta(r)
    =
    -\frac{a_\ell}{r}\,c_\beta\,
    (\log(\mu r)+\gamma_E),
    \qquad
    c_\beta\equiv
    \frac{\alpha_s(\mu)\beta_0}{2\pi}.
    \label{eq:deltaVbeta}
\end{equation}
The corresponding first-order correction to the Green function is obtained by writing
\begin{equation}
  \frac{1}{E-\operator{H}-\delta \operator{V}} = \frac{1}{E-\operator{H}}
  +  \frac{1}{E-\operator{H}}\delta \operator{V} \frac{1}{E-\operator{H}} + \ldots\,,
\end{equation}
so that we have
\begin{eqnarray}
  \delta G(E,\vec{0},\vec{p})
  &=&\langle \vec{0}|\frac{1}{E-\operator{H}}\delta \operator{V}
      \frac{1}{E-\operator{H}} | \vec{p} \rangle
      =    \int \mathd^3 r\,  \langle  \vec{0}|\frac{1}{E-\operator{H}} \delta \operator{V}
      | \vec{r} \rangle \langle \vec{r} | \frac{1}{E-\operator{H}} | \vec{p} \rangle
      \nonumber \\
  &=& \int \mathd^3 r\,G(E,\vec{0},\vec{r}) \delta V(r) G(E,\vec{r},\vec{p})\,.
                               \label{eq:deltaGdefinition}
\end{eqnarray}

In the following we will consider $E$ real and negative, and away from the bound
state poles, if present. The full result, when also including a finite width,
will be obtained by analytic continuation.

The angular dependence in formula~\eqref{eq:deltaGdefinition} drops out in
sequence, since neither $G(E,\vec{0},\vec{r})$ nor the potential have any
angular dependence, and thus we are left with the angular integral of
$G(E,\vec{r},\vec{p})$, leading to
\begin{equation}
  \int \mathd \Omega_{r} G(E ,\vec{r},\vec{p}) = \frac{1}{2}\int \mathd \Omega_{r} \sum_{n l m}\frac{\psi_{nlm}^\star(\vec{r}) \psi_{nlm}(\vec{p})}{a- n x}
  = \frac{1}{2}\int \mathd \Omega_{r} \sum_n\frac{\psi_n(\vec{r}) \psi_n(p)}{a- n x}\,.
\end{equation}
Insertion of Eq.~\eqref{eq:Greens0} into
Eq.~\eqref{eq:deltaGdefinition} gives
\begin{equation}
    \delta G(E,0,\vec p)
    =
    -\frac{a_\ell c_\beta}{4}
    \sum_{n,k=1}^{\infty}
    \frac{
      \psi_n(\vec p)\,
      {\cal M}_{nk}\,
      \psi_k(0)
    }{(a-nx)(a-kx)},
    \label{eq:deltaGdouble}
\end{equation}
where
\begin{equation}
    {\cal M}_{nk}
    =
    \int d^3r\,
    \psi_n(\vec r)
    \frac{\log(\mu r)+\gamma_E}{r}
    \psi_k(\vec r).
\end{equation}

Introducing $\rho=2\kappa r$ and using eq.~\eqref{eq:Psir}, one finds
\begin{equation}
\begin{split}
    {\cal M}_{nk}
    &=
    \frac{1}{\sqrt{nk}}
    \int_0^\infty d\rho\,
    \rho e^{-\rho}
    L_{n-1}^{1}(\rho)L_{k-1}^{1}(\rho)
\\
    &\hspace{20mm}\times
    \left[
      \log\rho+
      \log\frac{\mu}{2\kappa}
      +\gamma_E
    \right].
\end{split}
\end{equation}
The required Laguerre integrals give (see for example Appendix of Ref.~\cite{Beneke:2005hg})
\begin{equation}
    {\cal M}_{nk}
    =
    \begin{cases}
    \displaystyle
    H_n+\log\frac{\mu}{2\kappa},
    & n=k,
    \\[3mm]
    \displaystyle
    -\frac{1}{|n-k|}
    \sqrt{\frac{\min(n,k)}{\max(n,k)}},
    & n\neq k\, ,
    \end{cases}
    \label{eq:MnmFinal}
\end{equation}
where $H_n= \sum_{j=1}^{n}1/j$ and $H_{0}=0$ are the harmonic numbers. Notice that
the explicit Euler constant in the coordinate-space potential cancels against
the Euler constant generated by the diagonal logarithmic Laguerre integral.

\subsubsection{Reduction of the double sum}

Using Eqs.~\eqref{eq:psi_p},~\eqref{eq:psi0} and $a-nx=x(b-n)$,
Eq.~\eqref{eq:deltaGdouble} becomes
\begin{equation}
    \delta G(E,0,p)
    =
    -\frac{i a c_\beta\kappa^2}
           {x^2p(p^2+\kappa^2)}
    S(b,z),
    \label{eq:deltaGprefactor}
\end{equation}
where
\begin{equation}
  S(b,z) = \sum_{n=1}^{\infty} \frac{z^n-z^{-n}}{b-n} \sum_{k=1}^{\infty} \frac{\sqrt{n k} \mathcal{M}_{nk}}{b-k}\,.
\end{equation}
Defining
\begin{equation}\label{eq:fnbdef}
f(n;b)\equiv \frac{1}{b-n}\sum_{k=1}^\infty \frac{\sqrt{n k} {\cal M}_{nk}}{b-k},
\end{equation}
we write
\begin{equation}
    S(b,z)
    =
    \sum_{n=1}^{\infty}
    \left(z^n-z^{-n}\right)f(n;b),
    \label{eq:SbetaFormal}.
\end{equation}
The sum in eq.~(\ref{eq:fnbdef}) can be performed analytically, yielding
\begin{equation}
    f(n;b)
    =
    \frac{1}{(b-n)^2}
    \left[
       1+nL_\mu
       +b\left\{\psi(b)-\psi(b-n+1)\right\}
       -n\left\{\psi(n+1-b)+\gamma_E\right\}
    \right],
    \label{eq:fnb}
\end{equation}
and
\begin{equation}\label{eq:lmu}
    L_\mu\equiv\log\frac{\mu}{2\kappa}.
\end{equation}

Equation~\eqref{eq:SbetaFormal} is not suitable for numerical evaluation, since
for $|z|<1$ the terms proportional to $z^{-n}$ do not define a convergent
series. It is however convergent when $E<0$ and real, since $z$ is a pure phase
in this case.

\subsubsection{Convergent representation and analytic continuation}

The continuation can be organized by first re-writing $S$ (in its domain of
convergence) as
\begin{equation}
\begin{split}
    S(b,z)
    ={}&
    \sum_{n=1}^{\infty}
    z^n\left[f(n;b)+f(-n;b)\right]
\\
    &-
    \sum_{n=-\infty}^{\infty}
    z^n f(-n;b).
    \label{eq:bilateralDecomposition}
\end{split}
\end{equation} The first term in
Eq.~\eqref{eq:bilateralDecomposition} is analytic in $z$ for $|z|<1$,
and $f(n;b)$ is analytic in the energy with the exception of poles
when $b$ is an integer.
For the second term a proper analytic continuation for $|z|<1$ is needed.
We introduce the notation
\begin{equation}
  S^{\rm conv}(b,z)
  =
  \sum_{n=1}^{\infty}z^n{\cal F}_n(b)\,,\quad\quad
  {\cal F}_n(b)
  \equiv f(n;b)+f(-n;b),
  \label{eq:FnDefinition}
\end{equation}
and
\begin{equation} \label{eq:San0}
  S^{\rm an}= -
  \sum_{n=-\infty}^{\infty}
  z^n f(-n;b).
\end{equation}
$S^{\rm conv}$ is convergent in the relevant region $|z|<1$, while
for $S^{\rm an}$ we have derived the formula
\begin{equation}
\begin{split}
    S^{\rm an}(b,z)
    ={}&\frac{\pi e^{bL_z}}{\sin(\pi b)}
    \Bigg\{
       L_\mu+\log(1-z)
       -2b\left[\frac{\pi^2}{6}-\operatorname{Li}_2(z)\right]
\\
    &\qquad
       +\left[1+b(L_\mu+A_b)\right]D_b
       +\frac{b}{2}\left[D_b^2+\pi^2\csc^2(\pi b)\right]
    \Bigg\},
\end{split}
    \label{eq:SanalyticExplicit1}
\end{equation}
where we have introduced the quantities
\begin{equation}
      L_z = \log(-z^{{-1}}),\qquad D_b=L_z-\pi\cot(\pi b),\qquad
    A_b=\psi(1-b)+\gamma_E.
    \label{eq:Db}
\end{equation}
Eq.~\eqref{eq:SanalyticExplicit1} agrees with formula~\eqref{eq:San0} for $E<0$
and ${\rm Im} E=0$, and analytically continues it in the relevant domain of
complex energy. In particular, we observe that it defines the same branch cut of
the leading-order Green's function. Eq.~\eqref{eq:SanalyticExplicit1} is then
suited for numerical evaluation in our region of interest. The equivalence of
the two formulae in the region of real negative $E$ can be easily checked
numerically. Details on its derivation are given in
Appendix~\ref{app:S_an}.\footnote{To the best of our knowledge, a formula of
  this kind has never appeared in previous literature.}

\subsubsection{Final result}

Using $p=mv$ and $\kappa=mx$, we obtain the next-to-leading threshold correction
\begin{equation}
  \delta G(E,0,p)
  =
  -\frac{1}{m}
  \frac{i a}{v(v^2+x^2)}
  \frac{\alpha_s(\mu)\beta_0}{2\pi}
  \left[
    \sum_{n=1}^{\infty}
    z^n{\cal F}_n(b)
    +
    S^{\rm an}(b,z)
  \right],
  \label{eq:deltaGbetaFinal}
\end{equation}
where ${\cal F}_n(b)$ and $S^{\rm an}(b,z)$ are defined in
Eq.~\eqref{eq:FnDefinition} and Eq.~\eqref{eq:SanalyticExplicit1} respectively.

We observe that the Green's function
must satisfies the equation
\begin{equation}
    \frac{\partial}{\partial L_\mu}
    \delta \operator{G}(E)
    =   \operator{G}(E)  \left(\frac{\partial}{\partial L_\mu} \delta \operator{V} \right) \operator{G}(E)
    =
    c_\beta\,
    \operator{G}\operator{V}\operator{G}.
\end{equation}
On the other hand
\begin{equation}
    \frac{\partial \operator{H}}{\partial a}
    =
    \frac{\operator{V}}{a},
\end{equation}
thus we have the resolvent identity
\begin{equation}
  \frac{\partial \operator{G}(E)}{\partial a}
  = \frac{\partial}{\partial a}\frac{1}{E-\operator{H}}
  = \frac{1}{E-\operator{H}}\frac{\partial \operator{H}}{\partial a}\frac{1}{E-\operator{H}}
  =
  \operator{G}\frac{\operator{V}}{a}\operator{G}\,.
\end{equation}
Combining these identities gives
\begin{equation}
  \frac{\partial}{\partial L_\mu}
  \delta \operator{G}(E)
  =
  a c_\beta
  \frac{\partial}{\partial a}
  \operator{G}(E),
  \label{eq:scaleCheck}
\end{equation}
which immediately gives
\begin{equation}
  \frac{\partial}{\partial L_\mu} \delta G(E,0,p) = a c_\beta \frac{\partial}{\partial a}
  G(E,0,p)
\end{equation}
which is the relation required for the explicit scale dependence of $\delta G$
to cancel the implicit scale dependence of the leading-order Green function
through the running of $a$. We have also verified numerically that, upon
including $\delta G$, the residual renormalization-scale dependence is of second
order in the perturbative expansion as it should.

When $\mu$ and $|\kappa|$ are widely separated, the scale logarithm $L_{\mu}$
(see Eq.~\eqref{eq:lmu}), which can arise to all orders in perturbation theory,
enhances the perturbative corrections. It is thus natural to choose $\mu$ to be
of order $|\kappa|$ (the absolute value is needed since $\kappa$ is generally
complex). We thus choose
\begin{equation}
  \mu = \mu_{\rm fac} |\kappa|
\end{equation}
where $\mu_{\rm fac} $ is a number of order 1.

In the phenomenological analysis, we use this expression to explore the
sensitivity to higher-order contributions. Furthermore, we also consider using
the squared modulus of the $G_{\rm full}$, rather than truncating its
square at NLO. This prescription retains a selected higher-order term, i.e. the
square of the NLO correction, and thus can also be used to gauge the importance
of missing higher orders terms.

\subsubsection{Next-to-Leading correction to the Fadin-Khoze formula}
\label{sec:FadinKhozeNLO}
By replacing $\tilde{\psi}_n(\vec{p})$ with $\psi_n(0)$ we obtain the correction
to the forward Green's function, whose imaginary part, by the optical theorem,
yields the correction to the inclusive cross section. The calculation
is presented in Appendix~\ref{app:FadinKhozeNLO}. Here we report the result:
\begin{equation}
  \delta \rho = \frac{\aell c_\beta m^2}{4\pi^2}
{\rm Im} \left\{\frac{1}{2}L_\mu^2+\sum_{n=1}^\infty [f(n; b)-f(n;0)]\right\}.
\end{equation}

This is result is not new, see for example~\cite{Penin:1998mx}.

It is easy to check that it verifies the renormalization group equation. We find,
using ${\rm Im}L_\mu=-{\rm Im} \log x$,
\begin{eqnarray}
  \mu\frac{\partial \delta \rho }{\partial\mu}
  &=& \frac{\aell c_\beta m^2}{4\pi^2} {\rm Im}\left\{-\log x+\sum_{n=1}^\infty
      \frac{n}{(b-n)^2}\right\},
  \\
  \mu\frac{\partial \rho}{\partial\mu}&=&\left[\mu\frac{\partial a}{\partial\mu}\right]
  \left[ \frac{\partial \rho} {\partial a}  \right]
  = \left[ -\frac{a_l c_\beta}{2}  \right] \left[-\frac{m^2}{4\pi^2} 
      {\rm Im}\left\{2\,\log x-\sum_{n=1}^\infty \frac{2n}{(b-n)^2} \right\} \right],
\end{eqnarray}
so that their sum cancels.

\subsection{Next-to-leading-order matching corrections}
\label{sec:nlo_thr_match}

The hard function includes both virtual and real corrections to the production
process. Real radiation can be hard even in this limit, since the pair can
recoil against it while its invariant mass remains close to threshold. The
partonic centre-of-mass energy can therefore satisfy $\hat s > \mtt^2$. In the
threshold counting, $\as/v$ is of order unity, and the NLO hard matching
coefficient gives a correction of relative order $\as$ to the Coulomb-resummed
cross section. It thus enters at the same order as the NLO correction to the
potential discussed above. Both contributions are required at this accuracy.

Our generators already provide the NLO corrections to the short-distance
processes they describe. We use multiplicative matching to combine these
corrections with Coulomb resummation. We start from the POWHEG formula~\cite{Nason:2004rx} for
the hardest emission, which can be written schematically as
\begin{equation}
  \mathrm{d}\sigma =
  \sum_b \mathrm{d}\Phi_B\,\bar B_b(\Phi_B)
  \left[
    \Delta_b(p_{\mathrm{T},\min})
    + \sum_{\alpha\to b}
      \mathrm{d}\Phi_{\mathrm{rad}}^\alpha\,
      \frac{R_{\mathrm{s}}^\alpha(\Phi_R)}{B_b(\Phi_B)}
      \Delta_b(k_{\mathrm{T},\alpha})
  \right]
  + \mathrm{d}\sigma_{\mathrm{rem}} \,.
  \label{eq:powheg_hard_match}
\end{equation}
Here $b$ labels the underlying Born channel, $\alpha$ runs over the singular
regions associated with $b$, and $\Delta_b$ is the corresponding Sudakov
form factor. The function $\bar B_b$ contains the Born contribution $B_b$,
the virtual correction, the subtracted real contribution integrated over
the radiation phase space, and the collinear remnants. There is some freedom
in partitioning the real matrix element into a part $R_{\mathrm{s}}$ that
contains all its singular limits and a finite remainder. POWHEG generates
the latter contribution separately as remnant events, with differential
cross section $\mathrm{d}\sigma_{\mathrm{rem}}$.

Let $F_{\ell}(\Phi_B)$ denote the threshold factor obtained from the Green's
function for a heavy-quark pair in the colour representation $\ell=1,8$,
normalized to unity in the non-interacting limit. The NLO weights in \hvqg{} and
\bbfl{} are summed over the colour of the pair. As a first approximation, we
therefore weight the singlet and octet threshold factors by their respective
Born fractions,
\begin{equation}
  F_b = \sum_{\ell} f^{(0)}_{b,\ell} F_{\ell} \,,
  \qquad
  \bigl(f^{(0)}_{gg,\mathbf{1}},f^{(0)}_{gg,\mathbf{8}}\bigr)
     = \left(\frac{2}{7},\frac{5}{7}\right) \,,
  \qquad
  \bigl(f^{(0)}_{q\bar q,\mathbf{1}},f^{(0)}_{q\bar q,\mathbf{8}}\bigr)
     = (0,1) \,,
  \label{eq:hard_match_born_fractions}
\end{equation}
where the fractions shown are evaluated at threshold.

To compare additive and multiplicative matching, we denote by $B_b S_b^{(1)}$
the single Coulomb-exchange contribution, to be removed according to the
subtraction prescription of Section~\ref{sec:fixedOrderSubtr}. At fixed
underlying Born kinematics, the Coulomb-subtracted NLO remainder is then
\begin{equation}
  K_b^{(1)} =
  \bar B_b^{\mathrm{NLO}} - B_b - B_b S_b^{(1)} \,.
\end{equation}
In terms of this remainder, the two matching prescriptions read
\begin{align}
  \bar B_b^{\mathrm{add}}
    &= B_b F_b + K_b^{(1)} \,,
    \label{eq:hard_match_add} \\
  \bar B_b^{\mathrm{mult}}
    &= \bigl(B_b+K_b^{(1)}\bigr) F_b \,.
    \label{eq:hard_match_mult}
\end{align}
Multiplicative matching thus generates the additional term $(F_b-1)K_b^{(1)}$.
In the standard higher-order counting, this term starts at relative order
$\as^2$ and is beyond the accuracy of the fixed-order NLO calculation. In the
threshold counting, however, $F_b-1$ is of order unity, so the additional term
contributes at relative order $\as$. In particular, the production part of
$K_b^{(1)}$ contains the NLO hard correction in the pair-threshold limit.
Multiplication by $F_b$ couples this correction to the Coulomb-resummed Green's
function.\footnote{When $F_b$ also includes the NLO correction to the potential,
  its product with $K_b^{(1)}$ generates subleading terms of relative order
  $\as^2(\as/v)^n$.} When a finite real remnant is present, we also multiply its
contribution by the threshold factor of the corresponding underlying Born
channel.

We have implemented eq.~\eqref{eq:hard_match_mult} in both
\hvqg{}~\cite{Frixione:2007nw} and \bbfl{}~\cite{Jezo:2016ujg}.
For each real contribution, we evaluate $F_b$ on the underlying Born
configuration associated with its singular region. The real contribution
and its local counterterm then carry the same factor in each singular
limit, preserving the cancellation of infrared singularities. The same
factor cancels in the ratio $R_{\mathrm{s}}^\alpha/B_b$ in
eq.~\eqref{eq:powheg_hard_match}, so radiation generation requires no
additional reweighting.

In \bbfl{} we apply the threshold factor only to doubly resonant
histories. Their Coulomb-subtracted NLO remainder includes corrections
to both production and decay. In \hvqg{} the NLO remainder contains
only production corrections.

\subsubsection{Correction to the Born colour average}
\label{sec:hard_match_colour}

The multiplicative prescription of eq.~\eqref{eq:hard_match_mult} assigns
the Born colour fractions to the NLO hard function. Beyond leading order,
however, the singlet and octet contributions can receive different
corrections. Both \hvqg{} and \bbfl{} provide NLO weights summed over the
colour of the heavy-quark pair. An explicit projection onto the singlet
and octet representations would therefore require a colour decomposition
of the underlying matrix elements. For \hvqg{}, we can correct the Born
colour average at leading power in the relative velocity using the
colour-decomposed production kernels of Ref.~\cite{Ju:2020otc}.

Consider first the gluon-fusion channel. Following Ref.~\cite{Ju:2020otc}, we
denote the NLO singlet and octet hard coefficients by $H_{gg,\mathbf{1}}^{(1)}$
and $H_{gg,\mathbf{8}}^{(1)}$, respectively, and using
$F_{gg}=(2F_{\mathbf{1}}+5F_{\mathbf{8}})/7$, we obtain the correction term
\begin{align}
  & H_{gg,\mathbf{1}}^{(1)} F_{\mathbf{1}}
    + H_{gg,\mathbf{8}}^{(1)} F_{\mathbf{8}}
    - \bigl(H_{gg,\mathbf{1}}^{(1)}+H_{gg,\mathbf{8}}^{(1)}\bigr) F_{gg}
    \nonumber\\
  &\hspace{2em} =
    \bigl(F_{\mathbf{1}}-F_{\mathbf{8}}\bigr)
    \frac{5 H_{gg,\mathbf{1}}^{(1)}-2 H_{gg,\mathbf{8}}^{(1)}}{7} \,.
  \label{eq:hard_match_gg_difference}
\end{align}
The correction is thus proportional to the difference between the singlet
and octet Green-function factors and it vanishes when the two hard
coefficients occur in the Born ratio $2:5$.

In \hvqg{} we evaluate this difference at fixed underlying Born kinematics
$\Phi_B$. We denote the pair invariant mass and rapidity in the hadronic
centre-of-mass frame by $M=\mtt$ and $Y_B$, respectively. The angle
$\theta_B$ is the top scattering angle with respect to beam~1 in the Born
pair rest frame. We use the same projection as in the \hvqg{} production
matrix element and write $\beta_B=2|\boldsymbol p_t^{\,*}|/M$, where
$\boldsymbol p_t^{\,*}$ is the projected top three-momentum in that
frame. Collecting the sampled virtualities in $\nu_B$, we write
$\Phi_B=(M,Y_B,\cos\theta_B,\nu_B)$. In particular, the top virtualities
$s_t$ and $s_{\bar t}$ fix
$\beta_B=\sqrt{(M^2-s_t-s_{\bar t})^2-4s_t s_{\bar t}}/M^2$.
They also enter the Born phase space and affect the Green-function factors.

Let $\mathcal H^{(1)}_{b,\ell}(\Phi_B)$ denote the NLO hard
coefficient for a pair in representation $\ell$, convolved with
the PDFs and assigned to the ordered underlying Born channel $b$. With
$f_b(\Phi_B)=f^{(0)}_{b,\mathbf{1}}(\Phi_B)$, the finite addition to
$\bar B_b^{\mathrm{mult}}$ in eq.~\eqref{eq:hard_match_mult} is
\begin{align}
  \delta\bar B_b^{\mathrm{col}}(M,Y_B,\cos\theta_B,\nu_B)
  &= \frac{[4\pi\as(\muR)]^2}{2M^2}\,\frac{\as(\muR)}{4\pi}\,
     \bigl[F_{\mathbf{1}}(\Phi_B)-F_{\mathbf{8}}(\Phi_B)\bigr]
     \nonumber\\[-1pt]
  &\quad\times
     \bigl\{[1-f_b(\Phi_B)]\,\mathcal H^{(1)}_{b,\mathbf{1}}(\Phi_B)
              - f_b(\Phi_B)\,\mathcal H^{(1)}_{b,\mathbf{8}}(\Phi_B)
     \bigr\} \,.
  \label{eq:hard_match_colour_insertion}
\end{align}
Here $\delta\bar B_b^{\mathrm{col}}$ is a density with respect to
$\mathrm d\Phi_B$, as in eq.~\eqref{eq:powheg_hard_match}. In the Monte Carlo
integration it is multiplied by the usual Born phase-space Jacobian. The prefactor includes the Born
coupling and flux, with one additional power of $\as/(4\pi)$ for the NLO
hard coefficient. With the threshold fractions of
eq.~\eqref{eq:hard_match_born_fractions}, $f_{gg}=2/7$ and $f_{q\bar q}=0$.
When the exact Born fractions are used (\texttt{fullSngOct=1}), the same
subtraction uses $f_{gg}(\Phi_B)=2/(7+9\beta_B^2\cos^2\theta_B)$.

We construct the coefficients from the factorization formula in
eq.~(2.17) of Ref.~\cite{Ju:2020otc}, in which the top angular factor
multiplies the hard kernel for each colour representation. In our
normalization the convolution reads
\begin{align}
  \mathcal H^{(1)}_{b,\ell}(\Phi_B)
  &= \sum_{i,j} A_{ij,\ell}(\beta_B,\cos\theta_B)
     \int_\tau^1 \frac{\mathrm dz}{z^2}\int_{-1}^{1}\mathrm dy\,
     f_{i/h_1}(x_1,\muF)\,f_{j/h_2}(x_2,\muF)
     \nonumber\\
  &\quad\times \mathcal S_{ij\to b}(y)\,
     \widetilde H^{(1)}_{ij,\ell}(z,M,y,\muR,\muF) \,,
  \qquad \tau=\frac{M^2}{S} \,.
  \label{eq:hard_match_colour_coefficient}
\end{align}
Here $S$ is the hadronic centre-of-mass energy squared,
$z=M^2/\hat s$, and $y$ is the cosine of the angle of the recoiling
pair with respect to beam~1 in the partonic centre-of-mass frame.
The kernels $\widetilde H^{(1)}$ follow from the recoil-differential
kernels in eq.~(3.21) of Ref.~\cite{Ju:2020otc} by the change of
variables in eqs.~(3.22) and (3.23), including the endpoint terms.
Using the pair rapidity $Y_*$ in the partonic frame from their eq.~(3.12),
the fixed-rapidity convolution in their eq.~(4.2) gives
\begin{equation}
  Y_*=\frac{1}{2}\log\frac{1+z+(1-z)y}{1+z-(1-z)y} \,,
  \qquad
  x_1=\sqrt{\frac{\tau}{z}}\,e^{Y_B-Y_*} \,,
  \qquad
  x_2=\sqrt{\frac{\tau}{z}}\,e^{-Y_B+Y_*} \,.
  \label{eq:hard_match_colour_rapidity}
\end{equation}
Thus $z$ and $y$ are integrated at fixed $M$, $Y_B$ and $\theta_B$,
with support restricted to $x_1,x_2\leq 1$.

For gluon fusion we use $A_{gg,\ell}=2c_{gg,\ell}$, with
$c_{gg,\ell}$ given in eq.~(2.6) of Ref.~\cite{Ju:2020otc}.
Both angular factors tend to unity at threshold. For the $q\bar q$
singlet and the $qg$ channels, which first contribute at NLO, we use a
unit-normalized isotropic $S$-wave density, $\mathrm d\cos\theta_B/2$,
corresponding to $A_{ij,\ell}=1$. In these channels
Ref.~\cite{Ju:2020otc} sets $c_{ij,\ell}=1$ in eq.~(2.17).
We normalize the angular integral to the inclusive coefficients
of Ref.~\cite{Kiyo:2008bv}. The $q\bar q$
octet coefficient drops out of eq.~\eqref{eq:hard_match_colour_insertion}
because $f_{q\bar q}=0$.

The weight $\mathcal S_{ij\to b}$ implements the POWHEG partition into
underlying Born channels. The $gg$ and $q\bar q$ initial states are
assigned with unit weight to their respective Born channels. A $qg$
initial state can contribute to either channel. With unit power in the POWHEG initial-state distance, the
fractions assigned to $gg$ and $q\bar q$ are $(1-y_q)/2$ and
$(1+y_q)/2$, respectively. Here $y_q$ is the cosine of the pair angle
relative to the incoming quark or antiquark, so that $y_q=y$ for $qg$
and $y_q=-y$ for $gq$. The partition also acts on the endpoint distributions. The sum
in eq.~\eqref{eq:hard_match_colour_coefficient} includes both beam
orderings, all light flavours and their charge conjugates.

This Born-differential insertion is implemented as \texttt{multMatch=2}
in \hvqg{}. It gives the spin-summed threshold correction for
distributions in the underlying Born production variables. The
recoil-inclusive prescription averaged over pair rapidity at fixed $M$
is retained as \texttt{multMatch=3}.

For \bbfl{}, the same refinement would require relating the colour-resolved
kernels for on-shell $t\bar t$ production to the off-shell amplitudes, including
top decays and interference effects. In this case, we have not attempted to pursue this
direction, and simply retained the Born colour average.

\section{Phenomenological results} \label{sec:pheno}
In this section, we study
the phenomenological impact of including the momentum-dependent Green's function
in the threshold corrections to top--antitop production. We consider the \hvqg{}
and \bbfl{} generators. The implementation of our calculation has been built as
an extension of the codes developed in NPRR, where we have added new option
\texttt{44} that activate the use of the momentum dependent Green's
function of eq.~(\ref{eq:G1NiceForm}). It is triggered by including the line
\texttt{ithreshold~44} in \texttt{powheg.input} (see appendix~\ref{app:powheg_input}).

In the following we will compare the new predictions with those obtained using
option \texttt{ithreshold~33}, which was the default choice in NPRR (we will
refer to these options as {\tt 44} and {\tt 33}). In particular, we consider the
\texttt{thr2} variant of the \hvqg{} generator introduced in NPRR, with the
inclusion of running-width effects,\footnote{The running width is used only in
  the phase space, not in the Green's function where we use the nominal top
  width} as our default. We refer to NPRR for further details on these settings
and for an extensive investigation and comparison of alternative choices. We
have also added the options \texttt{ithreshold~45}/\texttt{ithreshold~46} for
considering only the bound states contribution to the Green's function
without/with the interference between the bound-states and the continuum.

We focus on the invariant-mass spectrum of the reconstructed top--antitop pair
in the threshold region. Following NPRR we define a fiducial region for the top
and antitop, requiring that the mass of system comprising their decay products
lie in the interval of $\pm 15$~GeV around the nominal top mass. We then label
as \texttt{dt} (for double top) the events where both the top and antitop lie in
the fiducial region, \texttt{st} (for single top) the events where one of the
two lies inside and the other lies outside, and \texttt{nt} (for no top) the
events where they both lie outside. We denote by \texttt{dt+st+nt} the fully
inclusive sample. In this work, we restrict our analysis to events generated at
the Les Houches~\cite{Alwall:2006yp} level, without subsequently evolving them
with a parton shower.

The top and antitop momenta are reconstructed from their respective decay
products, namely $\nu_{\ell}$, $\ell^+$ and the $b$-jet for the top, and
$\bar{\nu}_{\ell}$, $\ell^-$ and the $\bar b$-jet for the antitop. Jets are
reconstructed using the anti-$k_T$ clustering algorithm~\cite{Cacciari:2008gp}
with radius parameter initially chosen at $R=0.5$ and are tagged as $b$
($\bar b$) jets if they contain a $b$ ($\bar b$) quark. If a jet contains a
bottom--antibottom pair, the momentum of the $b$ ($\bar b$) jet is defined by
subtracting the $\bar b$ ($b$) momentum from the jet momentum. Notice that the
definition of the top kinematics will strongly depend upon the level of our
simulations. At leading order the $b$-jet will be immediately identified with
the $b$ quark. At NLO the jet may cluster also radiated light partons. However,
in this case, the \hvqg{} and the \bbfl{} will behave very differently, since
the latter may contain up to three light partons (one from production, and two
radiated from the top and antitop decays), while for the former only one parton
from production may be present. This difference is reduced once the
generators are interfaced with a parton shower.

We also consider the top and antitop momenta at Monte Carlo truth level, which
we refer to as \texttt{MCtops}. In this case, also at the LO level in \bbfl{} we
may have events that have one or no top/antitop, depending upon the
classification of the resonance regions in the \bbfl{} generator. For this case,
the momentum of the missing top/antitop is the reconstruted top/antitop as
described above with the default radius $R=0.5$.

All our calculations are performed for the 13~TeV LHC. We use the {\small\tt
  NNPDF30\_nlo\_as\_0118} PDF set version 2 (LHAPDF ID =
260000)~\cite{NNPDF:2014otw}.
As usual, any set included in the LHAPDF
interface~\cite{Buckley:2014ana}, like the popular sets of
Refs~\cite{Hou:2019efy,Bailey:2020ooq}, can be used transparently within the
\POWHEGBOX{}, but we do not intend to perform a study of PDF dependence here. We
use $m=172.5$~GeV for the top pole mass. For \hvqg{}, we use a nominal top width
of $\Gamma=1.31$~GeV. For \bbfl{} the top width is computed from the physics
input parameters, leading to the values $\Gamma=1.453$~GeV for the LO case, and
$\Gamma=1.330$~GeV for the NLO one. Factorization and renormalization scales are
set to the default of the corresponding generators.

The central scale used in the coupling appearing in the threshold corrections is
set to
\begin{equation}
  \mu_{0} = |\kappa| = \sqrt{ m \sqrt{E^{2}+\Gamma^{2}}},
\end{equation}
where, as before, $E=\mtt-2m$. Notice that for small $\Gamma$ and in the
non-relativistic limit, the argument of the square root is the top momentum,
which justifies this choice heuristically. $\Gamma^{2}$ represents the
minimal energy resolution associated with the top-anti-top system in accordance
with the uncertainty principle.

We are particularly interested in the threshold region. Thus we ran
our \POWHEG{} generators with weighted events, biasing the threshold
region with the Born suppression factor
\begin{equation}
  \frac{\Delta_m^2}{(\mtt-2m)^2+\Delta_m^2}.
\end{equation}
This is activated in our code by including the lines
\vskip 0.1cm \noindent
{\tt threshold\_sampling~1} \\
{\tt bornsuppfact~$\langle \Delta_m\rangle$}
\vskip 0.1cm \noindent
in the {\tt powheg.input} file.
In the present work we use $\Delta_m=7\,$GeV.

\subsubsection{Relativistic limit of the resummation formula} \label{sec:rel-limit}

Our resummation formula of the threshold-enhanched corrections is valid in the
non-relativistic regime. It is important for us that it remains limited also in
the relativistic limit, where no enhancement is present. We find that in order
to enforce this property it is better to modify the expression for the momentum
$p$ as follows
\begin{equation}
  p \to \sqrt{2m\sqrt{p^{2}+m^{2}}-2m^{2}}\,.
\end{equation}
This form is correct in the non-relativistic limit, and in the relativistic
limit approaches $\sqrt{mE}$, which is what appears in our $x$ variable (see
Eq.~\eqref{eq:xdef}) in the Green's function. In doing so, we find small
corrections in the relativistic limit so that we have no need to switch off the
resummation at any scale.

\subsection{Relevant Plots} \label{sec:Plots}

\begin{figure}[htb]
  \centering
  \includegraphics[width=0.49\textwidth,page=1]{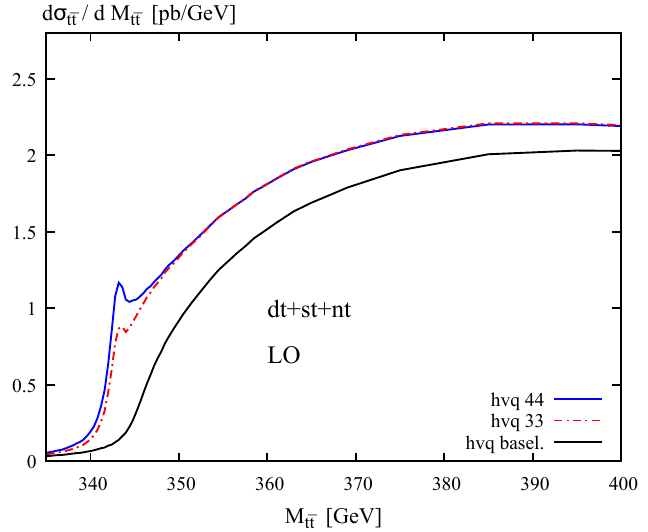}
  \includegraphics[width=0.49\textwidth,page=2]{paperPlots-R0p5}
  \caption{\label{fig:mtt-LO-all} Invariant-mass distribution of the top-quark
    pair near threshold. The new implementation of the threshold corrections,
    option \texttt{44}, is compared with the old implementation, option
    \texttt{33}, for the inclusive \texttt{dt+st+nt} sample at LO,
    generated with the \hvq{} (left) and \POWHEGbbfourl{} (right) generators.
    Baseline results without threshold corrections are also shown for reference.}
\end{figure}

We begin by considering events generated at leading order. We remind the reader that
in this case jet reconstruction is independent of the jet radius $R$. In
Fig.~\ref{fig:mtt-LO-all}, we show the results obtained with the \hvqg{} (left
panel) and \bbfl{} (right panel) generators using options \texttt{44}
and \texttt{33} for the inclusive {\tt dt+st+nt} contribution. For reference, we
also show the baseline leading-order predictions obtained without threshold
corrections. Visible differences between options \texttt{44} and \texttt{33} are
confined to a narrow region around the threshold peak. In the case of the \hvqg{}
generator, the inclusion of the momentum-dependent Green's function
(option {\tt 44}) leads to a
more pronounced threshold peak. For \bbfl{}, on the other hand, the
effect is milder and results in a reduction of the cross section at the peak. In
the inclusive case (i.e. \texttt{dt+st+nt}), however, the interpretation of the
\bbfl{} results is complicated by the sizeable contamination from
single-top contributions.

\begin{figure}[htb]
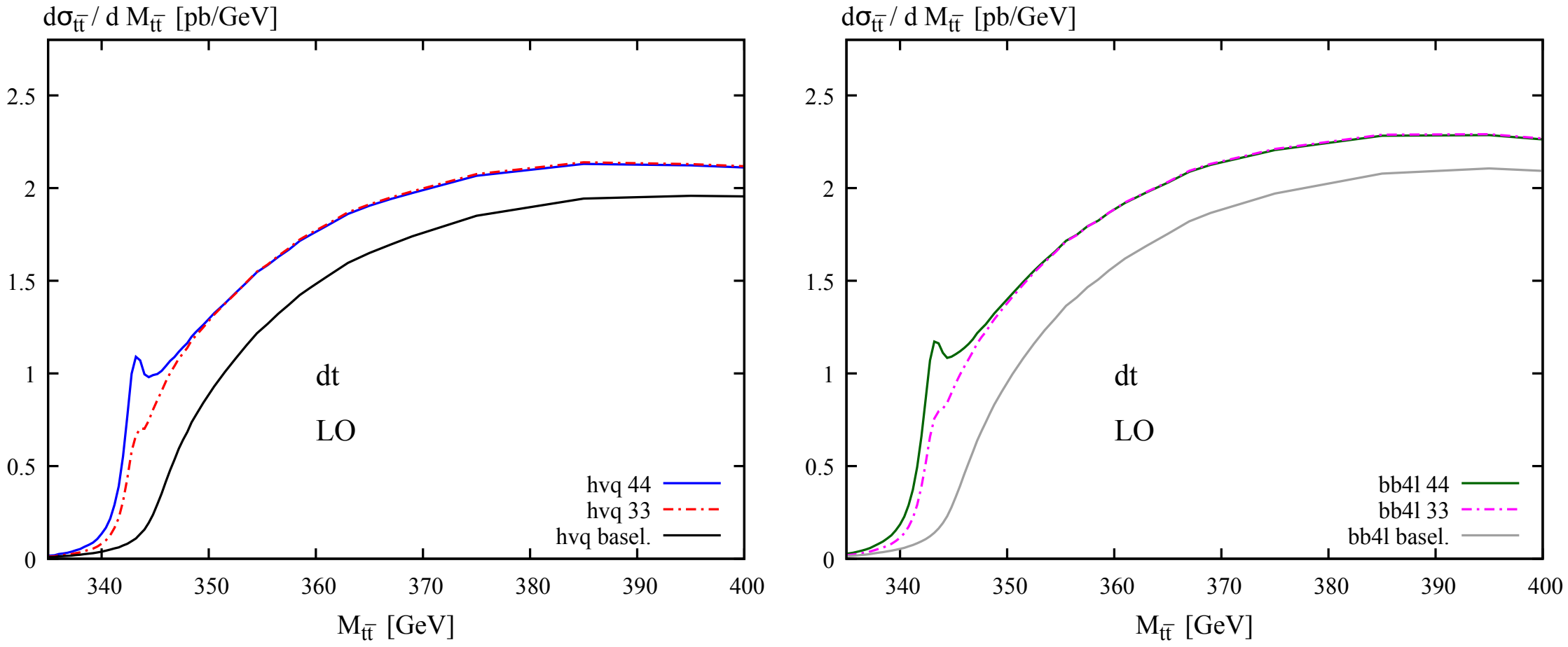

  \centering
  \includegraphics[width=0.49\textwidth,page=3]{paperPlots-R0p5}
  \includegraphics[width=0.49\textwidth,page=4]{paperPlots-R0p5}
  \caption{\label{fig:mtt-LO-dt} As in Fig.~\ref{fig:mtt-LO-all} for the
    \texttt{dt} sample.}
\end{figure}

\begin{figure}[htb]
  \centering
  \includegraphics[width=0.8\textwidth]{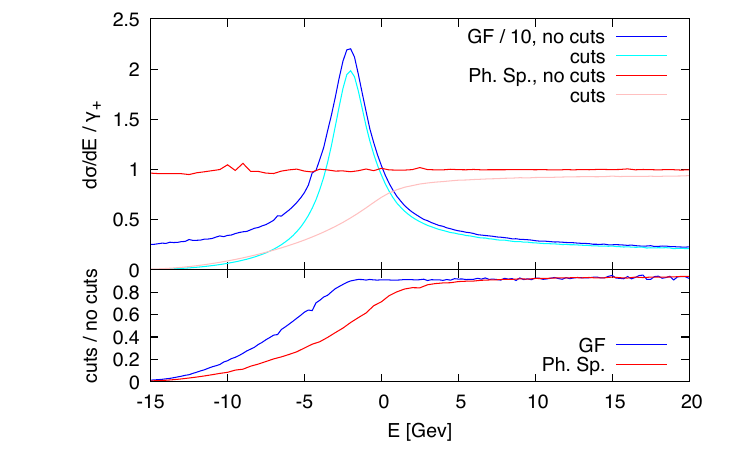}
  \caption{\label{fig:massCutsStudy}
    Phase space for ${t\bar{t}}$ production with and without fiducial cut on the top
    virtualities, divided by $\gamma_+$. The normalization is such that the pure phase
    space curve should equal 1 exactly. The blue and cyan curves are obtained by including the
    Green's function factor eq.~(\ref{eq:G1NiceForm}), and dividing the result by 10.}
\end{figure}

For this reason, we next consider the results for the \texttt{dt} sample, shown
in Fig.~\ref{fig:mtt-LO-dt}.
In this case, it becomes apparent that, for both generators, the implementation
of the threshold corrections corresponding to option \texttt{33} leads to a
suppression of the threshold peak. This feature was extensively investigated in
NPRR, where it was shown to originate from phase-space
effects. However, when the momentum-dependent Green's function is included
this suppression becomes less effective, leading to the reappearance of
the threshold peak with option \texttt{44}.
We must then conclude that the threshold enhancement is
concentrated in regions that are not phase-space suppressed by the mass-window
restriction. This fact is illustrated in fig.~\ref{fig:massCutsStudy}.
The figure is obtained by computing the phase space alone, and the phase space including
the Green's function factor of eq.~(\ref{eq:G1NiceForm}), with or without fiducial cuts
on the top virtualities (which amount to requiring that the top virtualities are in a window
of $\pm 15$~GeV around the nominal mass). The results in the upper plots are divided by
$\gamma_+$, since the integrated phase space with no cuts is proportional to $\gamma_+$ (see eq.~(A.23) of NPRR),
and the normalization is chosen in such a way that the curve for the integrated phase space with no cuts
is exactly one.
It is clear from the figure that the phase space suppression in presence of the
Green's function factor is displaced to the left by about 5~GeV, thus leading
to a reduced suppression of the Green's function peak.

\begin{figure}[htb]
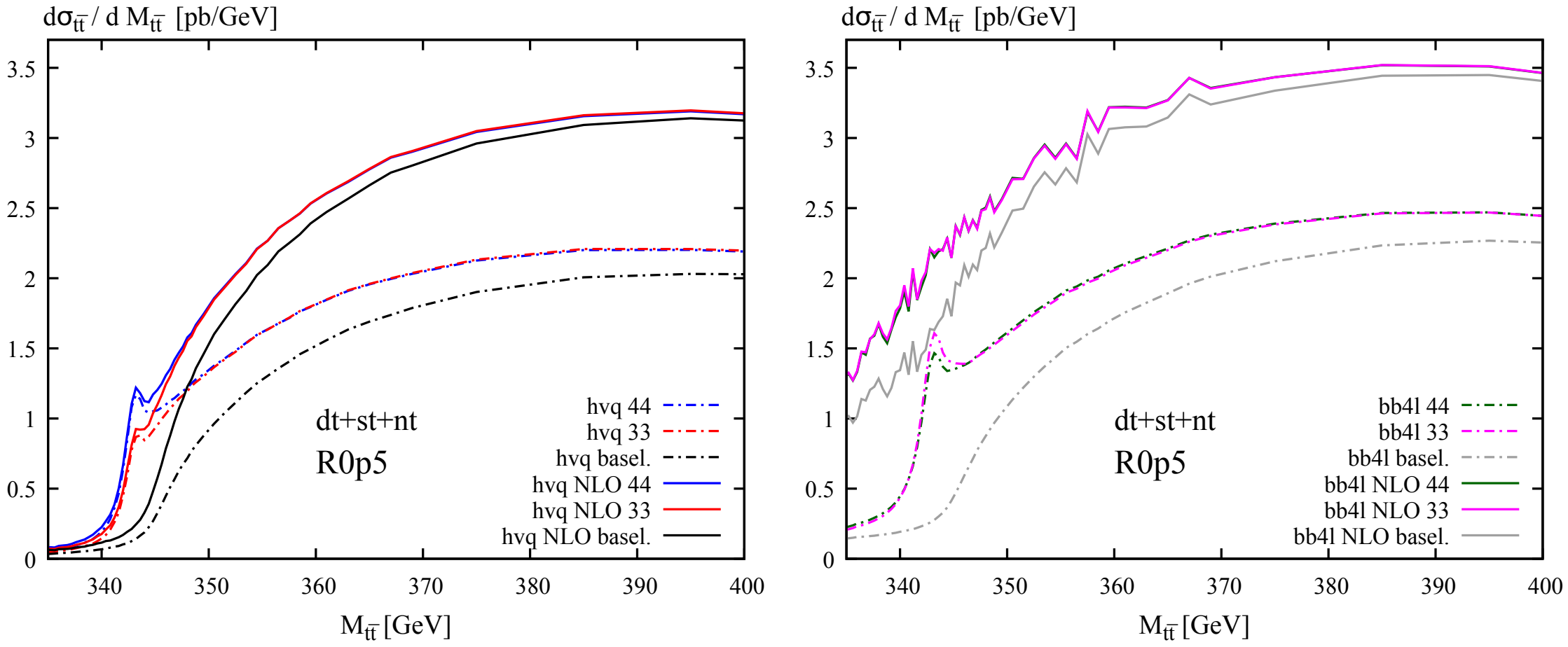

\centering
\includegraphics[width=0.49\textwidth,page=5]{paperPlots-R0p5}
\includegraphics[width=0.49\textwidth,page=6]{paperPlots-R0p5}
\caption{\label{fig:mtt-NLO-dt+st+nt} Invariant-mass distribution of the
  top-quark pair near threshold. The new implementation of the threshold
  corrections, option \texttt{44}, is compared with the old implementation,
  option \texttt{33}, for the inclusive \texttt{dt+st+nt} sample at NLO
  (solid curves) and LO (dot-dashed curves), generated with the \hvq{} (left)
  and \POWHEGbbfourl{} (right) generators. Baseline results without threshold
  corrections are also shown for reference. The top (anti-top) quark is
  reconstructed from the decay products of the $W^+$ ($W^-$) boson and an
  anti-$k_T$ $b$ (anti-$b$) jet with radius $R=0.5$.}
\end{figure}

We now turn to the results shown in Fig.~\ref{fig:mtt-NLO-dt+st+nt},
obtained by analyzing events generated at NLO with the \hvqg{} (left panel) and
\bbfl{} (right panel) generators, for the fully inclusive sample. Here we
observe that while the \hvqg{} result is in line with the LO one, the \bbfl{}
NLO result has a very different shape with respect to the LO one. This is a
consequence of the contamination from $t W$ production and the reconstruction of
the top and antitop as we will explain below.

\begin{figure}[htb]
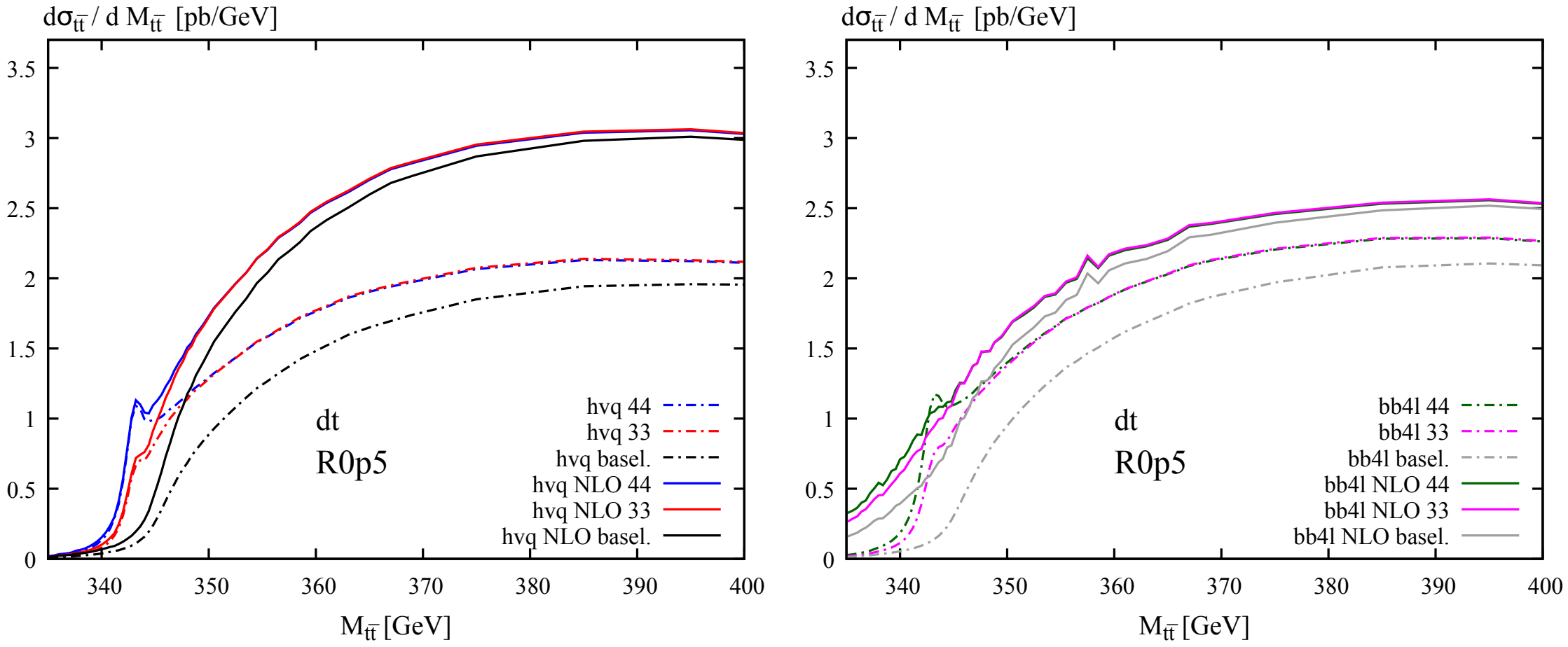

\centering
\includegraphics[width=0.49\textwidth,page=7]{paperPlots-R0p5}
\includegraphics[width=0.49\textwidth,page=8]{paperPlots-R0p5}
\caption{\label{fig:mtt-NLO-dt} As in Fig.~\ref{fig:mtt-NLO-dt+st+nt} for the
    \texttt{dt} sample}
\end{figure}

In Fig.~\ref{fig:mtt-NLO-dt} we present the same plots of Fig.~\ref{fig:mtt-NLO-dt+st+nt}
for the double top sample {\tt dt}.
We observe the expected behavior away from the threshold region, where the
predictions including threshold corrections approach the NLO baseline result.
This provides a validation of both the kinematic dependence of the threshold
corrections and the corresponding $\alpha_s$ subtraction term. In the threshold
region, however, the results obtained with \bbfl{} exhibit a sizeable smearing
of the peak, in contrast to those obtained with the \hvqg{} generator. As
anticipated above, this effect originates from the reconstruction of the top and
antitop kinematics. Notice also that for the same reason a large difference
arises between the two implementations at large $\mtt$, even at the baseline
level, mostly due to the differences in clustering and the consequent interplay
with the top-virtuality cuts.

The difference between the two generators can be traced back to the fact that
\bbfl{} also generates radiation from the final-state bottom and antibottom
quarks. We stress that this is a physical effect and provides an indication of
what is expected once the events are matched to a parton shower, which generates
additional radiation from the bottom and antibottom quarks.

\begin{figure}[htb]
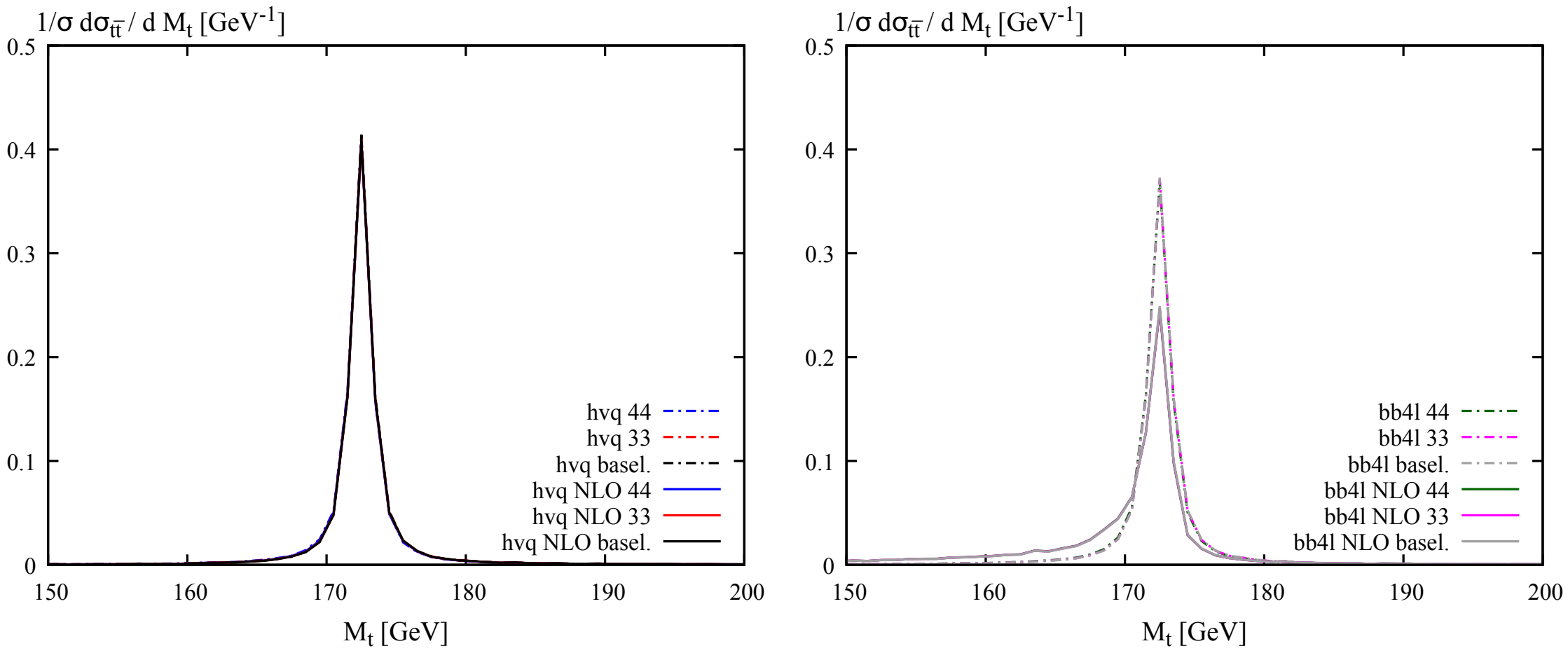

  \centering
  \includegraphics[width=0.49\textwidth,page=9]{paperPlots-R0p5}
  \includegraphics[width=0.49\textwidth,page=10]{paperPlots-R0p5}
  \caption{\label{fig:mt-NLO-LO} Normalized invariant-mass distribution of the
    reconstructed top. The top quark is
    reconstructed from the decay products of the $W^+$ ($W^-$) boson and an
    anti-$k_T$ $b$ (anti-$b$) jet with radius $R=0.5$. Results for the inclusive
    \texttt{dt+st+nt} sample at NLO obtained with the \hvqg{} (left) and
    \bbfl{} (right) generators are compared. The latter exhibits a
    migration of events towards lower invariant masses due to energy carried
    away by FSR gluons that escape the $b$ (anti-$b$) jet. LO results are also
    shown for reference. }
\end{figure}

The smearing in the \bbfl{} result arises when
a gluon emitted from a bottom or antibottom quark is
not clustered into the corresponding $b$-jet, thereby modifying the
reconstructed top momentum with respect to the momentum of the top quark
generated at the Monte Carlo level. This reconstruction effect can be directly
observed in the invariant-mass distribution of the reconstructed top or
antitop, which we display in Fig.~\ref{fig:mt-NLO-LO} comparing
the NLO distributions with their LO
counterparts for both the \hvqg{} and \bbfl{} generators.
For the latter, at NLO, we observe the appearance of a tail below the top-mass
peak, consistent with energy being carried away by radiation that is not
included in the reconstructed $b$-jet. The resulting migration of events
between invariant-mass bins is responsible for the smearing of the
top--antitop invariant-mass distribution observed in
Fig.~\ref{fig:mtt-NLO-dt}.

\begin{figure}[htb]
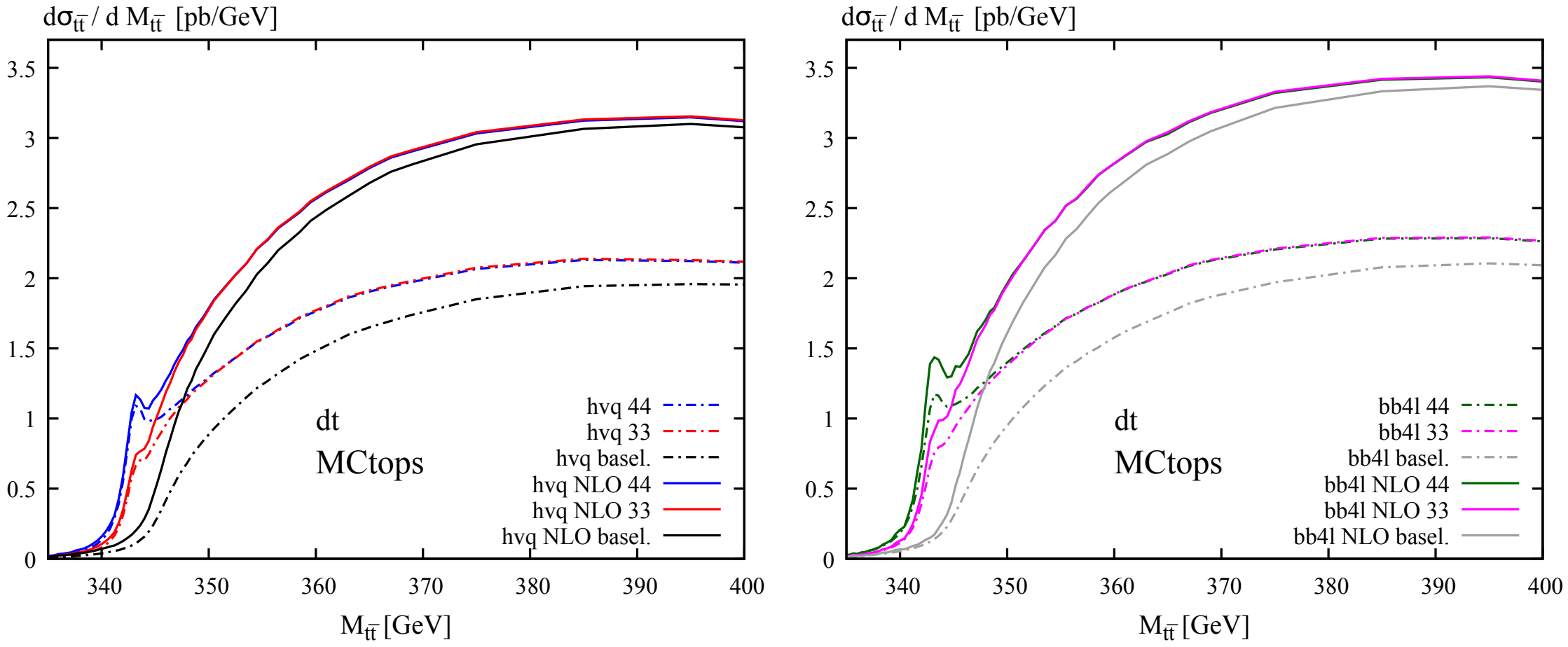

  \centering
  \includegraphics[width=0.49\textwidth,page=7]{paperPlots-MCtops}
  \includegraphics[width=0.49\textwidth,page=8]{paperPlots-MCtops}
  \caption{\label{fig:mtt-NLO-dt-Mctops} As in Fig.~\ref{fig:mtt-NLO-dt+st+nt}, but for the
    \texttt{dt} sample, using the Monte Carlo truth top and anti-top quarks. }
\end{figure}

\begin{figure}[htb]
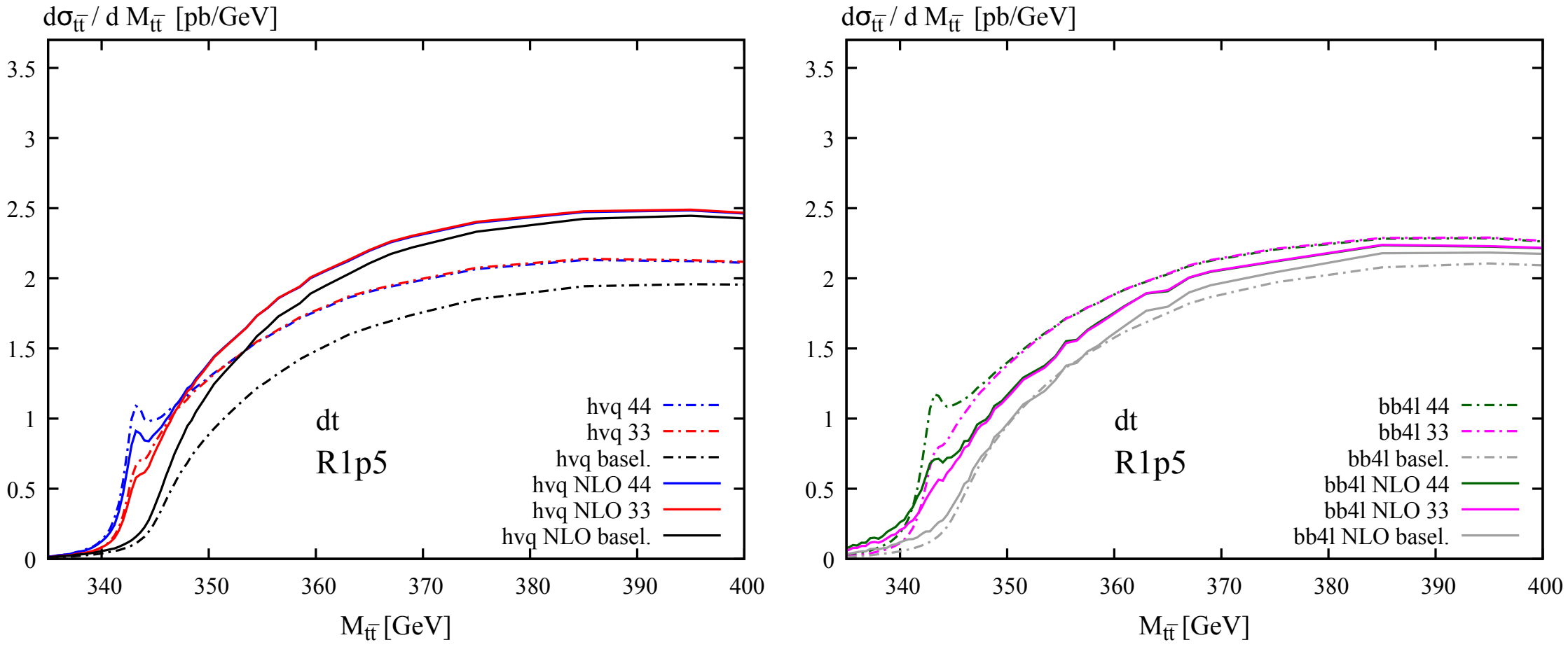

  \centering
  \includegraphics[width=0.49\textwidth,page=7]{paperPlots-R1p5}
  \includegraphics[width=0.49\textwidth,page=8]{paperPlots-R1p5}
  \caption{\label{fig:mtt-NLO-dt-R1p5} As in Fig.~\ref{fig:mtt-NLO-dt+st+nt}, but for the
    \texttt{dt} sample, using anti-$k_T$ $b$ and anti-$b$ jets with a larger
    radius, $R=1.5$, for the top- and anti-top-quark reconstruction.}
\end{figure}

We further investigate this effect by first considering the top and
antitop momenta
directly at Monte Carlo truth level, and then by reconstructing the
top and antitop using jets with a larger radius $R=1.5$. In
Fig.~\ref{fig:mtt-NLO-dt-Mctops},
we show the results for the $\mtt$ distribution obtained using the Monte
Carlo ``truth'' top quarks, labelled as \texttt{MCtops}. The recovery of the
threshold structure confirms that the smearing observed with reconstructed tops
originates from the reconstruction procedure rather than from the threshold
corrections themselves.
Furthermore, we see that the suppression of the large $\mtt$ region
previously observed in the \bbfl{} case is no longer present
now, confirming our earlier interpretation of the effect.
In Fig.~\ref{fig:mtt-NLO-dt-R1p5},
we instead show the results obtained using the
larger jet radius $R=1.5$, labelled as \texttt{R1p5}.
As expected, the smearing of the threshold peak is
mitigated, since a larger fraction of the final-state radiation is clustered
into the $b$-jets. On the other hand, for such a large value of the jet radius,
the NLO cross section is reduced. This
behavior is consistent with an increased contamination from initial-state
radiation, which can be clustered into the $b$-jets leading to a
violation of the invariant
mass constraint of the \texttt{dt} sample.

\begin{figure}[htb]
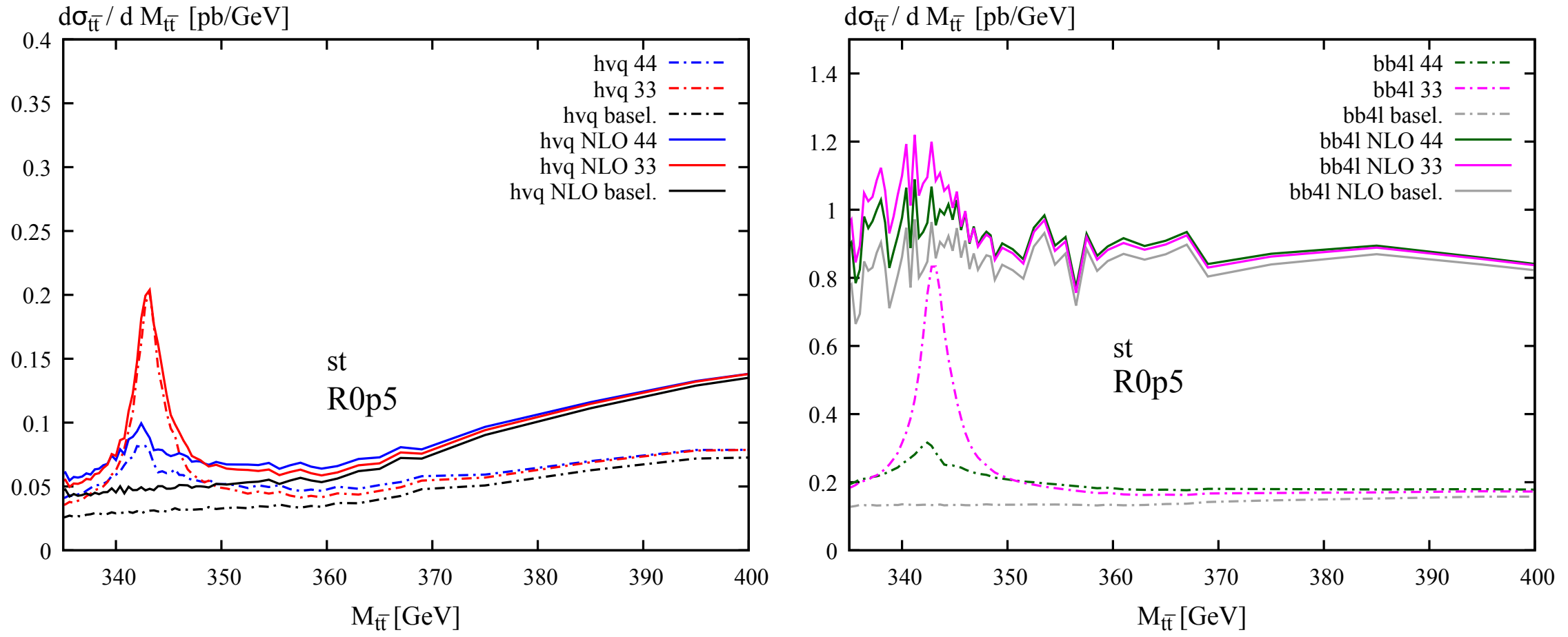

  \centering
  \includegraphics[width=0.49\textwidth,page=11]{paperPlots-R0p5}
  \includegraphics[width=0.49\textwidth,page=12]{paperPlots-R0p5}
  \caption{\label{fig:mtt_st} As in Fig.~\ref{fig:mtt-NLO-dt} for the
    \texttt{st} sample.}
\end{figure}

The presence of a large single-top contribution in the NLO {\tt bb4l} result has
prompted us to examine whether the threshold corrections that we have introduced
in our generator are also affecting the single top signal. In fact, the
separation of the double top and single top (with an associated $W$)
contribution is not unambiguous. In the \bbfl{} code we have taken care to apply
the threshold corrections only to the events that are classified as ``double
top'' according to the internal separation of the two processes in the {\tt
  POWHEG-BOX-RES} code (see Ref.~\cite{Jezo:2015aia}), in order to minimize such
contamination. In fig.~\ref{fig:mtt_st}
we display the invariant mass distribution of the {\tt st} sample. There we see
that we do have some spill of the threshold corrections into the single top
signal, which is slightly larger in option {\tt 33}. The effect,
however, is not dramatic for the NLO sample. Furthermore we see a comparable
effect also in the \hvqg{} sample (left panel), which does not include single-top
contributions. This reminds us that our {\tt st} sample also receives
contributions from double resonant events.
Since the option {\tt 33} will not be our final recommendation, we do not investigate
this issue any further.

\begin{figure}[htb]
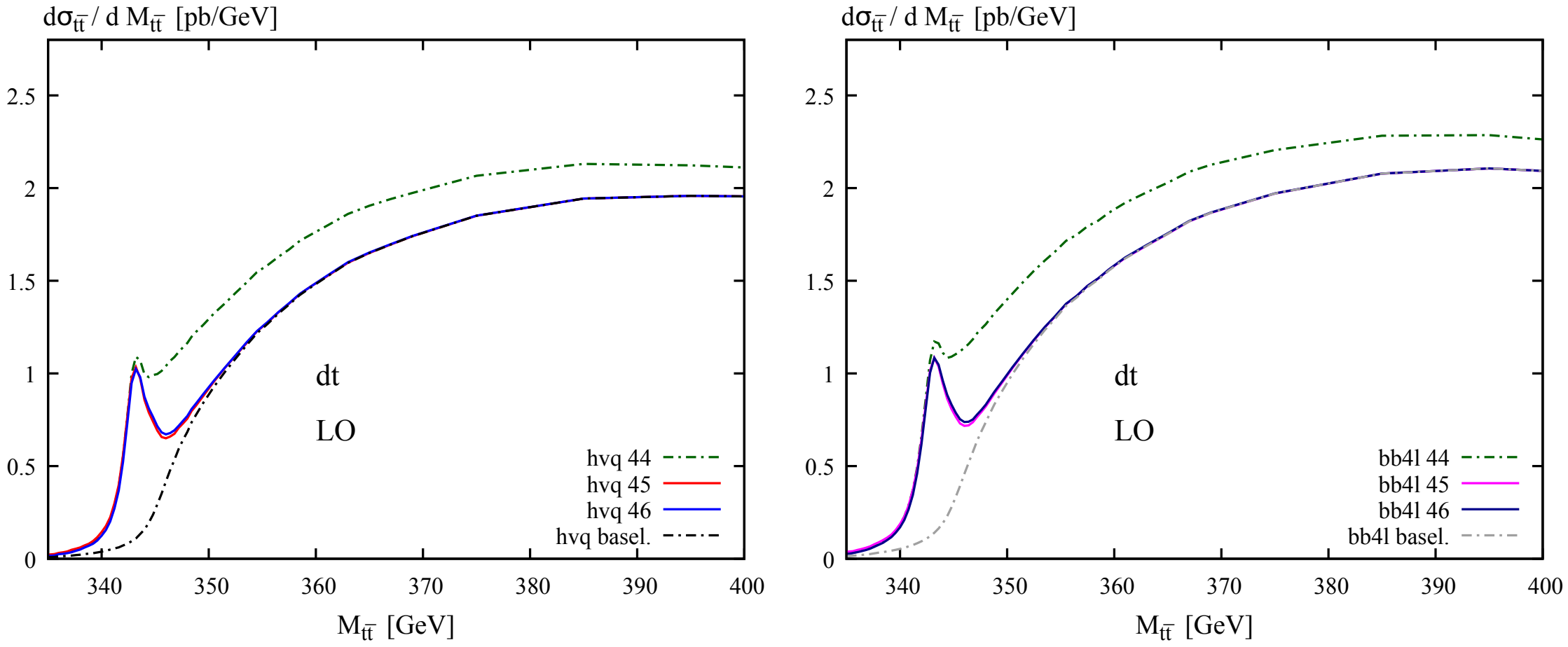

  \centering
  \includegraphics[width=0.49\textwidth,page=13]{paperPlots-R0p5}
  \includegraphics[width=0.49\textwidth,page=14]{paperPlots-R0p5}
  \caption{\label{fig:mtt-LO-dt-bnd} Invariant-mass distribution of the
    top-quark pair near threshold. Results for the \texttt{dt} sample at LO with
    threshold corrections including only the bound-state contribution, without
    and with its interference with the continuum (options \texttt{45} and
    \texttt{46}, respectively), are shown for the \hvqg{} (left) and
    \bbfl{} (right) generators. Results including the full threshold
    corrections (option \texttt{44}) and without threshold corrections
    (baseline) are also shown for reference.}
\end{figure}

\begin{figure}[htb]
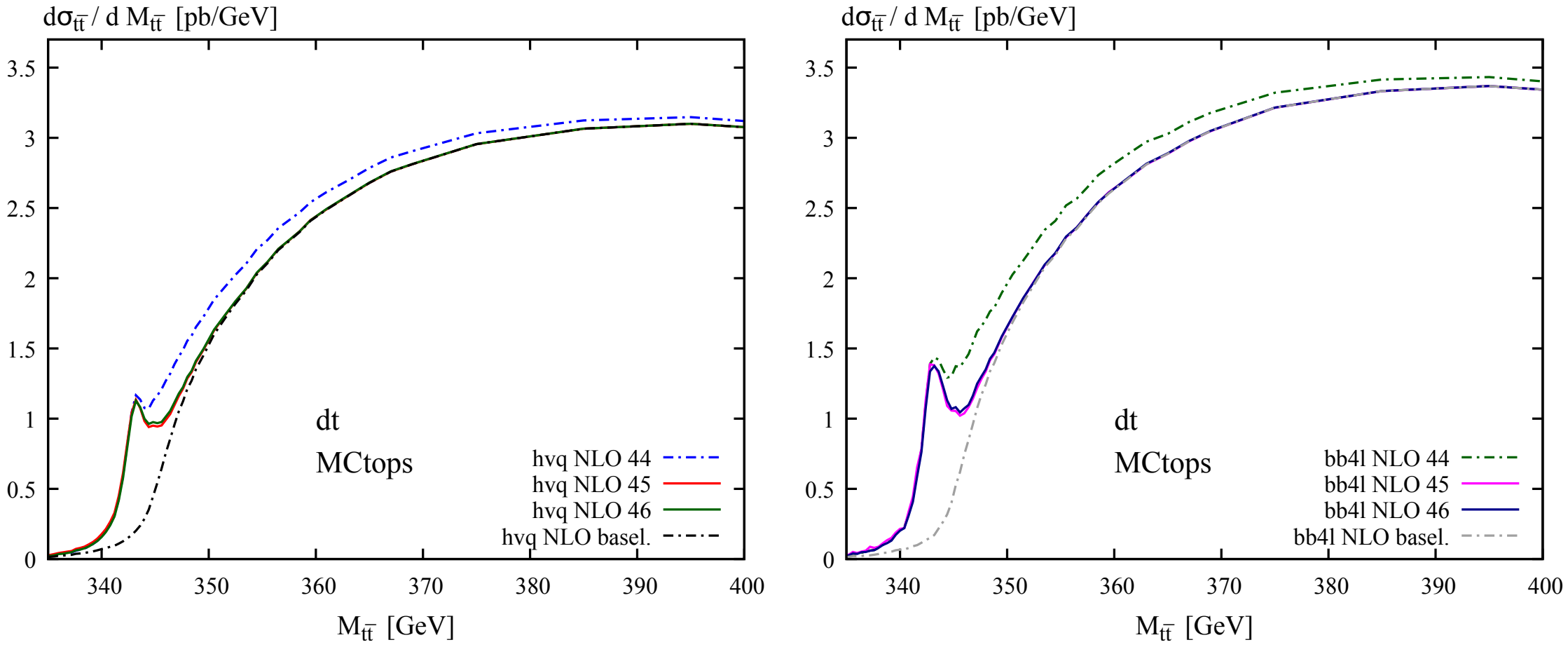

  \centering
  \includegraphics[width=0.49\textwidth,page=15]{paperPlots-MCtops}
  \includegraphics[width=0.49\textwidth,page=16]{paperPlots-MCtops}
  \caption{\label{fig:mtt-NLO-dt-bnd} As in Fig.~\ref{fig:mtt-LO-dt-bnd} for
    the NLO samples with Monte Carlo truth tops.}
\end{figure}

Finally, in Fig.~\ref{fig:mtt-LO-dt-bnd} and~\ref{fig:mtt-NLO-dt-bnd}
we investigate the contribution of the bound states to the threshold corrections
for the \texttt{dt} sample at LO and NLO, respectively. As discussed before, we
have implemented two definitions of the bound-state contribution, corresponding
to the options \texttt{45} and \texttt{46}, which exclude
and include, respectively, the interference between the bound states and the
continuum. The same qualitative pattern is observed at both perturbative orders.
As expected, the bound-state contribution dominates below and around the
threshold, where it is responsible for the emergence of the characteristic peak
structure. Its impact rapidly decreases with increasing invariant mass, and the
predictions approach the corresponding baseline results away from the threshold
region. The interference between the bound states and the continuum is found to
be negligible over the invariant-mass range considered.

\subsection{Cross sections in the ATLAS bin} \label{sec:tables}
We now present
cross section in the bin used by ATLAS to model threshold enhanced effects in
their analysis~\cite{ATLAS:2026dbe}.
The bin is defined by the requirements $\mtt<350$~GeV and $p^*<50$~GeV. We
neglect the lower $\mtt$ cut, as its numerical impact is very small.
For this comparison we use the running Coulomb scale with
$\mu_{\rm fac}=1$ and include the leading threshold corrections only.

\begin{figure}[htb]
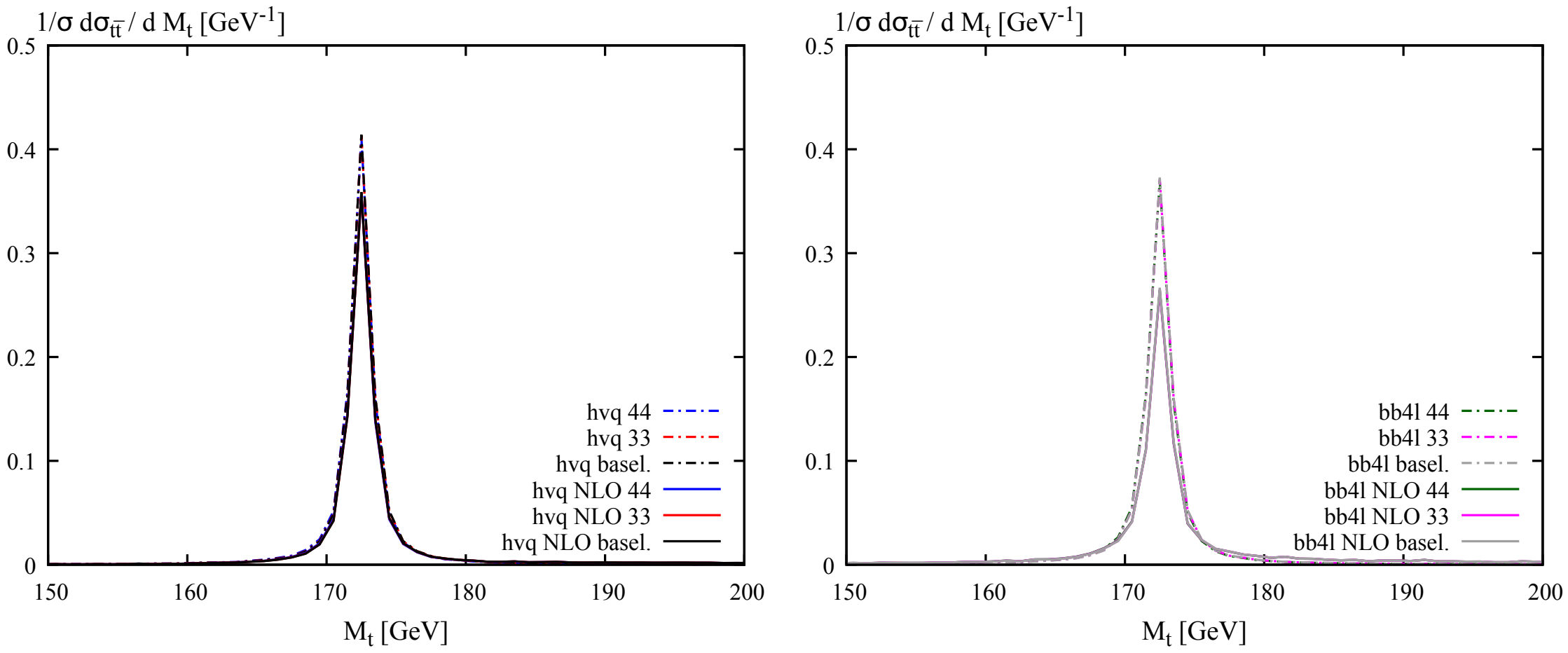

  \centering
  \includegraphics[width=0.49\textwidth,page=9]{paperPlots-R1p5}
  \includegraphics[width=0.49\textwidth,page=10]{paperPlots-R1p5}
  \caption{\label{fig:mt-NLO-LO-R1p5} As in fig.~\ref{fig:mt-NLO-LO}
    for $R=1.5$.}
\end{figure}

For the reconstruction of the top and antitop we use a jet radius parameter
$R=1.5$, which we find to yield the most symmetric reconstruction of the top and
antitop invariant-mass peaks, as illustrated in Fig.~\ref{fig:mt-NLO-LO-R1p5}.
This value is considerably larger than the one employed in the experimental
analyses, where however dedicated jet-energy calibrations are also applied. The
results presented here are intended primarily to illustrate the numerical impact
of the threshold corrections within our framework, rather than to reproduce the
full experimental reconstruction procedure. A realistic implementation of the
experimental analysis involves additional reconstruction and calibration steps
that are more appropriately performed by the experimental collaborations, with
our code incorporated into their simulation chain.

Our results are collected in Tab.~\ref{tab:Results}.
\begin{table}[htb]
  \begin{center}
   \begin{tabular}{|l|c|c|c|c|c|c|}
 \hline
 & LO & NLO               &  NLO   & LO + thr & NLO + thr        & NLO + thr \\
 &    & \texttt{MCtops}   & R=1.5  &          & \texttt{MCtops}  &  R=1.5    \\
 \hline
 \multicolumn{7}{|c|}{\thrt{} results} \\
 \hline
 ithr=33, dt & 3.629(4) & 6.429(7) & 5.008(7) & 7.755(7) & 9.753(9) & 7.607(9) \\ 
 \hline
 Spin 0 & 2.672(5) & 4.482(9) & 3.521(8) & 6.766(9) & 7.10(1) & 5.58(1) \\ 
 \hline
 ithr=33, st & 0.313(7) & 0.51(1) & 0.402(8) & 0.457(7) & 0.610(9) & 0.480(8) \\ 
 \hline
 \hline
 ithr=44, dt &          &          &          & 9.291(7) & 11.29(1) & 8.812(9) \\ 
 \hline
 Spin 0 &          &          &          & 8.26(1) & 8.34(1) & 6.54(1) \\ 
 \hline
 ithr=44, st &          &         &          & 0.497(8) & 0.65(1) & 0.511(9) \\ 
 \hline
 \multicolumn{7}{|c|}{\bbfl{} results} \\
 \hline
 ithr=33, dt & 4.022(3) & 6.46(2) & 4.74(2) & 8.587(4) & 11.18(3) & 7.24(2) \\ 
 \hline
 Spin 0 & 2.969(3) & 4.68(2) & 3.31(2) & 7.397(5) & 9.13(4) & 5.65(3) \\ 
 \hline
 ithr=33, st & 1.76(1) & 2.09(6) & 4.03(6) & 2.15(1) & 2.41(6) & 5.00(6) \\ 
 \hline
 \hline
 ithr=44, dt &          &         &         & 10.312(4) & 13.16(5) & 8.20(4) \\ 
 \hline
 Spin 0 &          &         &         & 9.049(6) & 11.02(6) & 6.56(4) \\ 
 \hline
 ithr=44, st &         &         &         & 2.39(2) & 2.57(6) & 5.29(6) \\ 
 \hline
 \end{tabular}

  \caption{\label{tab:Results}Cross sections in the ATLAS bin, in pb, computed
    with the \hvqg{} and \bbfl{} generators. Results are shown at LO and
    NLO, with and without threshold corrections, using either Monte Carlo truth
    top and antitop quarks (\texttt{MCtops}) or reconstructed tops with $R=1.5$.
    The {\tt 33} prescription reweights the cross section using the
    momentum-integrated Green's function, while the {\tt 44} prescription uses
    the momentum-dependent Green's function. For the \texttt{dt} sample we also
    report separately the spin-zero component. We also report results for the
    \texttt{st} contribution.}
  \end{center}
\end{table}

The main results concern the \texttt{dt} sample. For comparison, we also report
results obtained using Monte Carlo truth top and antitop quarks (dubbed {\tt
  MCtops}). Due to the interplay between the reconstruction procedure and the
fiducial cuts on the top and antitop virtualities, we observe a reduction of NLO
cross sections in the {\tt dt} samples for reconstructed tops with $R=1.5$
relative to the corresponding results obtained with \texttt{MCtops}. This is
consistent with the behavior observed at the differential level in
Fig.~\ref{fig:mtt-NLO-dt-R1p5}.

From Tab.~\ref{tab:Results}, we can quantify the increase in the cross sections
obtained with option {\tt 44}, which uses the momentum-dependent Green's
function, compared to option {\tt 33}, which reweights the cross section using
the momentum-integrated Green's function. This increase is expected from their
different behavior near the threshold peak, as discussed extensively near
Figs.~\ref{fig:mtt-NLO-dt-Mctops},~\ref{fig:mtt-NLO-dt-R1p5}. At LO, the increase is
about $1.5$~pb and $1.7$~pb for the \hvqg{} and \bbfl{} generators,
respectively.
At NLO the increases are $1.54$~pb for \thrt{} and
$1.98$~pb for \bbfl{} at Monte Carlo truth level, and $1.20$ and
$0.97$~pb, respectively, for tops reconstructed with $R=1.5$.

For reference, we also report separately the spin-zero component, defined as the
angular projection with weight $(1 + 9 c)/4$ (see NPRR) with
$c = \cos \theta_{\ell\bar{\ell}}$ the cosine of the angle between the two
leptons in the frame obtained by boosting their momenta first in the rest frame
of the top-antitop and then into the rest frame of their respective parent
top/antitop, of the \texttt{dt} results, and the full \texttt{st} contribution.
As expected, the spin-zero component provides the dominant contribution to the
\texttt{dt} cross section. Concerning the \texttt{st} contribution, we find
substantially smaller cross sections with the \hvqg{} generator than with
\bbfl{}, the latter including the exact matrix elements for $tW$ production.
Furthermore, in the \bbfl{} results, going from Monte Carlo truth to
reconstructed tops leads to a sizeable reduction of the \texttt{dt} contribution
and, at the same time, to a sizeable increase of the \texttt{st} one. This
pattern suggests a migration of events from the \texttt{dt} to the \texttt{st}
sample upon reconstruction, which makes the two contributions more similar.

\subsection{Inclusion of Next-to-Leading order threshold corrections.}\label{sec:NLOTC1}

We now examine the effect of adding the next-to-leading threshold corrections,
corresponding to the inclusion of the first order correction to the potential in
the non-relativistic hamiltonian and of the matching corrections obtained
through multiplicative matching as discussed in Section~\ref{sec:nlo_thr_match}. To
ease the discussion, we will use the labels LOTC and NLOTC (shorts for
Leading-Order and Next-to-Leading-Order Threshold Corrections) to indicate
predictions including threshold corrections without and with effects of relative
order $\as$, respectively. Moreover, we will use the notation NLOTC$_{\rm GF}$
and NLOTC$_{\rm match.}$ to refer to the two components of the next-to-leading
order threshold corrections, namely the correction to the Green's function and
to the hard matching coefficients respectively.

\begin{figure}[htb]
  \begin{center}
    \includegraphics[width=0.8\textwidth,page=1]{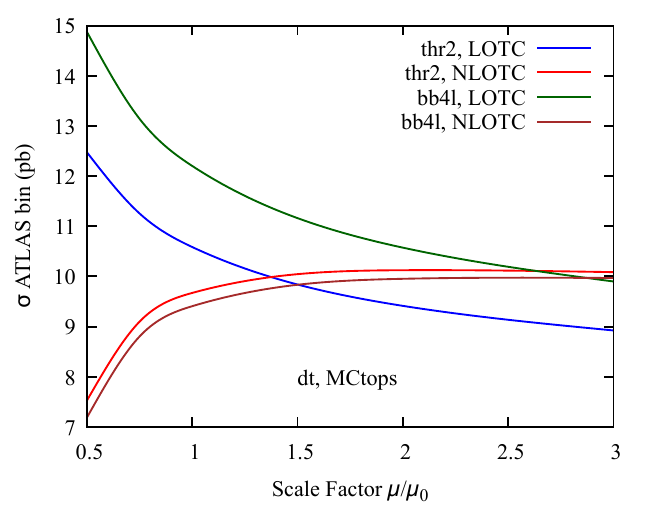}
  \end{center}
  \caption{\label{fig:scaleDep} Cross section in the ATLAS bin
    ($\mtt<350$~GeV and $p^*<50$~GeV) for the \texttt{dt} sample with
    Monte Carlo truth tops. The curves show the LOTC and NLOTC predictions
    as functions of $\mu_{\rm fac}=\mu/\mu_0$, with
    $\mu_0=\mu_{\rm cut}$ defined in eq.~\eqref{eq:muthr}.}
\end{figure}

We begin by showing in Fig.~\ref{fig:scaleDep}
the variation of the cross section when varying the renormalization-scale factor
used in the threshold corrections and the central scale is set to
$\mu_{0}=\sqrt{m (\mtt^{\rm (max)}-2m)}$. This choice was advocated in NRR and
NPRR and will be discussed further on. As we can see, the scale variation is
substantially reduced when including higher order threshold corrections. They
reach a maximum for scale factors between 2 and 2.5. We thus prefer to adopt the
choice $\mu_{\rm fac} \equiv \mu/\mu_0=1.5$ as central scale. This choice is not too far from what we
consider the natural scale choice $\mu_0$. Moreover, with this choice we avoid
to explore rather small scale values when performing scale variations. Indeed,
in the following we will consider scale variations comprised between
$\mu_{\rm fac} \equiv \mu/\mu_0=1.5/2$ and $1.5\times 2$.

\begin{figure}[htb]
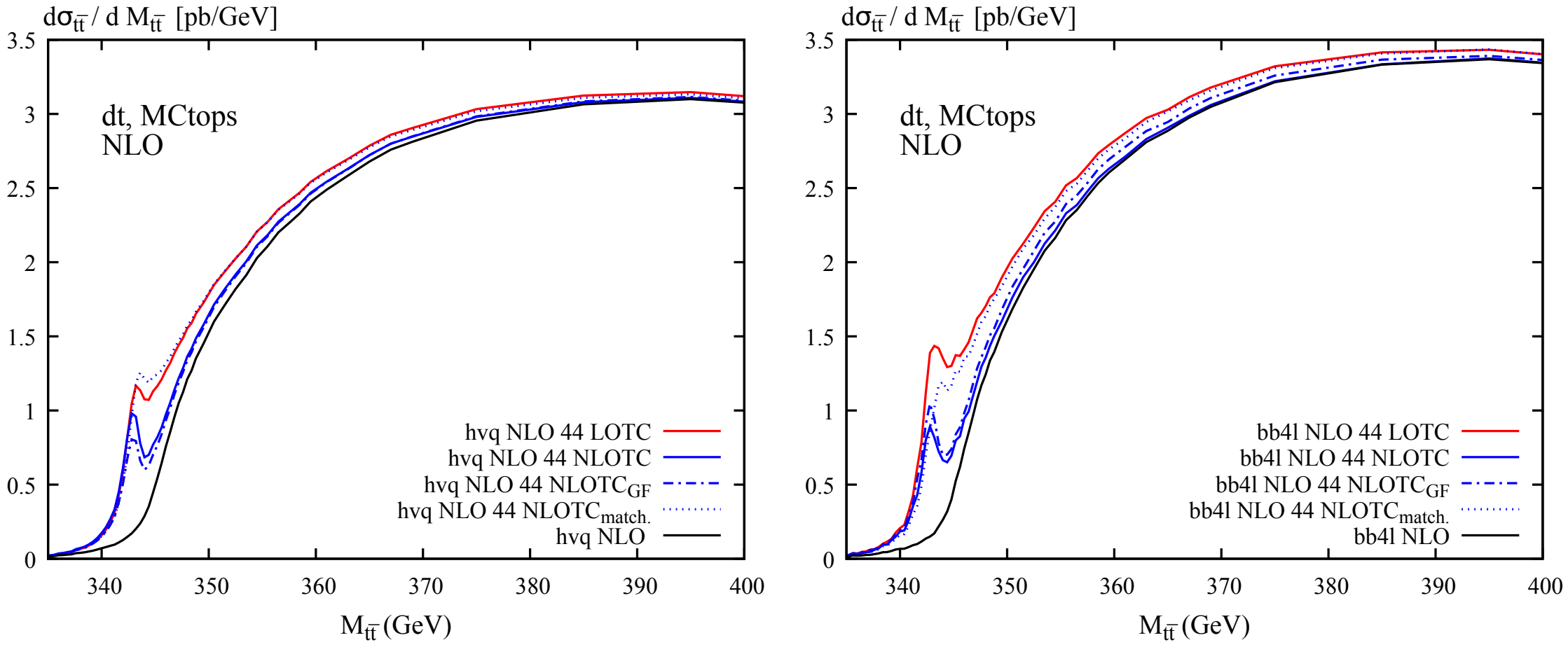

  \centering
  \includegraphics[width=0.49\textwidth,page=36]{paperPlots-MCtops}
  \includegraphics[width=0.49\textwidth,page=37]{paperPlots-MCtops}
  \caption{\label{fig:mtt-nlothr} Top-pair invariant-mass distributions
    for the \texttt{dt} sample with Monte Carlo truth tops in \hvqg{}
    (left) and \bbfl{} (right). We compare the NLO baseline with LOTC,
    NLOTC and the two predictions that include only the Green's-function
    or only the hard-matching correction. We use a running Coulomb scale
    with $\mu_{\rm fac}=1$ for LOTC and $1.5$ for all three NLOTC curves.}
\end{figure}

In Fig.~\ref{fig:mtt-nlothr}
we show the invariant mass distribution of the top-antitop pair obtained with
the \hvqg{} and \bbfl{} generators, at the baseline level, and with the
inclusion of the threshold corrections both at LOTC and NLOTC accuracy. For the
LOTC we use $\mu/\mu_0=1$, while for the NLOTC we use our preferred value
$\mu/\mu_0=1.5$. We see from the plot that the most of the reduction of the
cross section that one can evince from fig.~\ref{fig:scaleDep} is localized in
the region around the peak. Moreover, we observe that the NLOTC corrections is
mainly driven by the Green's function contribution.

\subsection{Fixed vs Running scale choice}\label{sec:scalechoice}
We now discuss in more details the choice of the scale and its impact on
measurements at hadron colliders, which have a limited energy resolution. As
argued in NRR and NPRR, for a cross section integrated over a finite
invariant-mass interval, the scale entering the threshold correction should
reflect the upper limit of the integration region. Accordingly, in
Tab.~\ref{tab:ResultsF}
we present the cross sections in the ATLAS bin using a scale corresponding to
the upper invariant-mass cut, $\mtt=350$~GeV. In terms of the non-relativistic
energy, this corresponds to $E = 350~\mathrm{GeV}-2m = 5~\mathrm{GeV}$. We
therefore fix the scale entering the threshold correction to $5$~GeV by
including the line {\tt alphathrscale 5} in the {\tt powheg.input} file. In
this way the reference scale $\mu_0$ for the coupling constant used in the
threshold corrections is set equal to
\begin{equation}
  \mu_0 = \mu_{\rm cut} = \sqrt{m\sqrt{\mbox{\tt alphathrscale}^2+\Gamma^2}}.
  \label{eq:muthr}
\end{equation}
We report results for the baseline NLO prediction and for the corresponding
prediction supplemented with threshold corrections using option {\tt 44}, for
both the \hvqg{} and \bbfl{} generators. As in Tab.~\ref{tab:Results}, results
are given both for Monte Carlo truth top and antitop quarks and for
reconstructed tops with $R=1.5$. We also report separately the contribution of
the threshold corrections associated solely with the bound states. Finally,
although we do not provide a full implementation matched to an NNLO calculation,
we also give the threshold corrections with the subtraction of the fixed-order
terms up to the NNLO order. These corrections gauge the impact of threshold
correction in the case one is using a NNLO baseline generator.
\begin{table}[htb]
  \begin{center}
   \begin{tabular}{|l|c|c|c||c|c|c|}
 \hline
 \multicolumn{7}{|c|}{NLO+LOTC xsec. in ATLAS bin; {\tt dt} sample; fixed thr. scale $\mu_{\rm cut}$} \\ 
 \hline
 & \multicolumn{3}{|c||}{MCtops} & \multicolumn{3}{|c|}{R1p5} \\
 \hline
 Code       & Base & thr & Base + thr &  Base & thr & Base + thr \\
 \hline
 {\tt thr2}   & $ \! 6.429(7) \! $ & $ \! 4.16(1)\! $ & $ \! 10.587(9) \upperlower{1.89}{-1.174} \! $ & $ \! 5.008(7) \! $ & $ \! 3.26(1)\! $ & $ \! 8.263(9) \upperlower{1.48}{-0.920} \! $ \\
 \hline
 {\tt bb4l}   & $ \! 6.46(2) \! $ & $ \! 5.75(4)\! $ & $ \! 12.20(4) \upperlower{2.68}{-1.63} \! $ & $ \! 4.74(2) \! $ & $ \! 3.01(4)\! $ & $ \! 7.74(3) \upperlower{1.38}{-0.85} \! $ \\
 \hline
 {\tt thr2}$_\texttt{BS}$   & & 3.05(1) & & & 2.39(1) & \\
 \hline
 {\tt bb4l}$_\texttt{BS}$   & & 4.2(1) & & & 2.2(1) & \\
 \hline
 {\tt NNLO}   & & 3.84(8) & & & 1.95(8) & \\
 \hline
 \hline
 {\tt thr2 33}   & & 2.85(1) & & & 2.23(1) & \\
 \hline
 {\tt bb4l 33}   & & 4.10(9) & & & 2.20(9) & \\
 \hline
 \end{tabular}

  \caption{\label{tab:ResultsF} Cross sections in pb for the
    \texttt{dt} sample in the ATLAS bin at the fixed reference scale
    $\mu_{\rm cut}$. The first two rows give the NLO baseline, the
    leading threshold correction (option~\texttt{44}) and their sum,
    for truth tops and for reconstructed tops with $R=1.5$. The central
    value corresponds to $\mu_{\rm fac}=1$ and the scale variations to
    $\mu_{\rm fac}=0.5$ and $2$. The BS rows give the bound-state
    contribution (option~\texttt{45}). The NNLO row gives the \bbfl{}
    threshold correction after subtraction of the fixed-order terms
    through NNLO. The last two rows use the momentum-integrated
    Green's function (option~\texttt{33}). For these three \bbfl{}
    comparisons we use an earlier sample and its own NLO baseline.}
  \end{center}
\end{table}

We start the discussion of the results in Tab.~\ref{tab:ResultsF}. In the first
two rows we report, for both \texttt{\thrt{}} and \texttt{\bbfl{}}, the baseline
NLO prediction, the threshold correction obtained with the new default option
\texttt{44}, and their sum. For the combined prediction, we also provide
scale-variation bands obtained by varying the scale factors up and down by a
factor of two relatively to the central value of 1. Compared with the central
values in Tab.~\ref{tab:Results}, obtained using a running scale, the threshold
corrections are reduced by approximately $0.7 (0.5)$~pb for {\tt
  MCtops}(reconstructed tops with $R=1.5$). This difference nevertheless lies
within the rather large leading-order scale-variation bands. The reduction is
expected, since the fixed threshold scale $\mu_{\rm cut}$ is, on average, larger
than the running scale.

The next two rows isolate the contribution from the would-be bound states. This
contribution is computed using option \texttt{45}, which neglects the small
interference with the continuum. The bound-state contribution accounts for
approximately $73\%$ of the threshold correction for both generators and the
different top-reconstruction prescriptions. For \texttt{\bbfl{}}, we also report
the threshold correction after subtracting both the $\mathcal{O}(\alpha_s)$ and
$\mathcal{O}(\alpha_s^2)$ fixed-order terms, as if the Monte Carlo generator
already included NNLO corrections. We show this to give an idea of the size of
threshold corrections to be used in association with NNLO-accurate samples. The
additional $\mathcal{O}(\alpha_s^2)$ subtraction reduces the threshold
correction by approximately $2$~pb for the MCtops reconstruction. For reference,
we also show the central values of the threshold corrections obtained with
option \text{33}.

\subsubsection{Threshold corrections order by order} \label{sec:ordbyord}
It was argued in NRR and NPRR that as long as the top cross section is measured
in fairly coarse bins (and this must be always the case in view of the poor
experimental resolution on $\mtt$) the cross section has a convergent
perturbative expansion, dominated by the first few orders. This is also the case
for our improved threshold resummation approach (i.e. the {\bf 44} approach). In
table~\ref{tab:ResultsFOExp}
\begin{table}[htb]
  \setlength{\tabcolsep}{4.8pt}
  \begin{center}
   \begin{tabular}{|l|c|c|c|c|c|c|c|c|}
 \hline
 &  LO  &   $+\alpha_s$  &  $+\alpha^2_s$ &   $+\alpha^3_s$ &  $+\alpha^4_s$ &  $+\alpha^5_s$ &  $+\alpha^6_s$ &  Full  \\
 \hline
 \multicolumn{9}{|c|}{\thrt{}, ithr=44, for increasing orders} \\
 \hline
 dt & 3.629(4) & 4.674(5) & 6.849(6) & 8.176(7) & 8.643(7) & 8.660(7) & 8.604(7) & 8.588(7) \\ 
 \hline
 Spin 0 & 2.672(5) & 3.881(6) & 5.911(8) & 7.175(9) & 7.62(1) & 7.645(9) & 7.593(9) & 7.575(9) \\ 
 \hline
 st & 0.313(7) & 0.361(7) & 0.425(8) & 0.465(8) & 0.489(8) & 0.503(8) & 0.510(8) & 0.517(8) \\ 
 \hline
 \end{tabular}

  \caption{\label{tab:ResultsFOExp} Cross sections in the ATLAS bin in
    pb for the LO \thrt{} generator at $\mu=\mu_{\rm cut}$. Each column
    includes all terms through the indicated relative order in $\as$ in
    the expansion of the threshold factor. The last column gives the
    resummed result (option~\texttt{44}).}
  \end{center}
\end{table}
we illustrate this fact by presenting the cross sections in the ATLAS bin
for increasing perturbative accuracy. This is achieved in our code by
setting \\
{\tt ithreshold <50 + n>},\\
with n from 1 to 6 for the corresponding truncation order.
We see that very little is left after the
inclusion of the third order term, which by itself is slightly larger than a picobarn.

\subsubsection{Final results at NLOTC}
We now consider the inclusion of NLO threshold corrections, that we dubbed NLOTC
in order to distinguish them from the hard NLO correction included in the
baseline generators.
We have seen that the variation of the scale used in the threshold
correction is quite sizeable, and we expect some reduction if NLOTC are
included. In table~\ref{tab:ResultsF-nlothr}
\begin{table}[htb]
  \begin{center}
   \begin{tabular}{|l|c|c|c||c|c|c|}
 \hline
 \multicolumn{7}{|c|}{NLO+NLOTC xsec. in ATLAS bin; {\tt dt} sample; fixed thr. scale $\mu_{\rm cut}$ } \\ 
 \hline
 & \multicolumn{3}{|c||}{MCtops} & \multicolumn{3}{|c|}{R1p5} \\
 \hline
 Code       & Base & thr & Base + thr &  Base & thr & Base + thr \\
 \hline
 {\tt thr2}   & $ \! 6.429(7) \! $ & $ \! 3.62(1)\! $ & $ \! 10.045(9){\scriptstyle{}\pm 0.949} \upperlower{0.079}{-0.949} \! $ & $ \! 5.008(7) \! $ & $ \! 2.83(1)\! $ & $ \! 7.839(9){\scriptstyle{}\pm 0.742} \upperlower{0.061}{-0.742} \! $ \\
 \hline
 {\tt bb4l}   & $ \! 6.46(2) \! $ & $ \! 3.38(4)\! $ & $ \! 9.83(4){\scriptstyle{}\pm 1.03} \upperlower{0.14}{-1.03} \! $ & $ \! 4.74(2) \! $ & $ \! 1.79(4)\! $ & $ \! 6.52(3){\scriptstyle{}\pm 0.62} \upperlower{0.11}{-0.62} \! $ \\
 \hline
 \multicolumn{7}{|c|}{Running scale {\tt opt1}} \\ 
 \hline
 {\tt thr2}   & $ \! 6.429(7) \! $ & $ \! 3.13(1)\! $ & $ \! 9.555(9) \upperlower{0.429}{-1.583} \! $ & $ \! 5.008(7) \! $ & $ \! 2.45(1)\! $ & $ \! 7.456(8) \upperlower{0.334}{-1.237} \! $ \\
 \hline
 {\tt bb4l}   & $ \! 6.46(2) \! $ & $ \! 2.86(4)\! $ & $ \! 9.31(4) \upperlower{0.51}{-1.65} \! $ & $ \! 4.74(2) \! $ & $ \! 1.52(4)\! $ & $ \! 6.26(3) \upperlower{0.31}{-0.94} \! $ \\
 \hline
 \hline
 \multicolumn{7}{|c|}{Running scale {\tt opt2}} \\ 
 \hline
 {\tt thr2}   & $ \! 6.429(7) \! $ & $ \! 3.86(1)\! $ & $ \! 10.29(1) \upperlower{0.71}{-1.129} \! $ & $ \! 5.008(7) \! $ & $ \! 3.02(1)\! $ & $ \! 8.031(9) \upperlower{0.552}{-0.882} \! $ \\
 \hline
 {\tt bb4l}   & $ \! 6.46(2) \! $ & $ \! 3.68(5)\! $ & $ \! 10.14(4) \upperlower{0.80}{-1.21} \! $ & $ \! 4.74(2) \! $ & $ \! 2.03(4)\! $ & $ \! 6.76(3) \upperlower{0.48}{-0.72} \! $ \\
 \hline
 \end{tabular}

  \caption{\label{tab:ResultsF-nlothr} Cross sections in pb for the
    \texttt{dt} sample in the ATLAS bin. The scale envelope is obtained
    by varying $\mu_{\rm fac}$ over $\{0.75,1,1.5,2,3\}$ about the
    central value $1.5$. For the fixed reference scale $\mu_{\rm cut}$
    we also give the symmetrised uncertainty before the two shifts
    defining the envelope. The fixed-scale results and the running-scale
    results labelled \texttt{opt1} omit $|\delta G^{(1)}|^2$.
    The running-scale results labelled \texttt{opt2} retain this term.}
  \end{center}
\end{table}
we show such results.

For the fixed reference scale $\mu_{\rm cut}$, the inclusion of NLOTC
substantially reduces the scale dependence compared with the LOTC
results of table~\ref{tab:ResultsF}. At the respective central scales,
the cross section for truth tops decreases by $0.54$~pb in \thrt{}
and by $2.37$~pb in \bbfl{}, bringing the two predictions closer
together. For reconstructed tops the corresponding decreases are
$0.42$ and $1.22$~pb. We take the larger of the two absolute scale
variations as a symmetric uncertainty, for the reasons discussed in
Section~\ref{sec:HO}.

For the running scale we compare two prescriptions. In \texttt{opt1}
we expand the squared Green's function through NLO, as for the fixed
scale. In \texttt{opt2} we also retain the square of the first-order
correction, $|\delta G^{(1)}|^2$. This term increases the central
values and makes the scale variations more symmetric. With
\texttt{opt2} the central values exceed the fixed-scale results by
$0.19$--$0.31$~pb, depending on the generator and the top definition,
and the scale envelopes are wider. Following NRR, we prefer the fixed
scale for the cross section integrated over the ATLAS bin. For
simulations with a running scale we recommend \texttt{opt2}.

To study the dependence on the bin size, we remove the cut on $p^*$
and vary the upper limit $M_{\rm cut}$ on $\mtt$. The results are
given in table~\ref{tab:ResultsSigmaCuts}.
\begin{table}[htb]
  \begin{center}
   \begin{tabular}{|l|c|c|c|}
 \hline
 \multicolumn{4}{|c|}{NLO+NLOTC accurate cross sections for $\mtt<M_{\rm cut}$} \\
 \hline
  Scale Choice & $M_{\rm cut}=350$ & $M_{\rm cut}=360$ & $M_{\rm cut}=370$ \\
 \hline
 \multicolumn{4}{|c|}{\thrt{}} \\
 \hline
  Baseline & 6.529(8) & 26.91(3) & 53.56(6) \\
 \hline
 $\delta$ fixed thr. scale $\mu_{\rm cut}$ & $ \! 3.66(1) \upperlower{0.08}{-0.96} \! $ & $ \! 4.66(4) \upperlower{0.01}{-0.55} \! $ & $ \! 5.14(8) \upperlower{0.00}{-0.47} \! $ \\
 \hline
 $\delta$ running scale {\tt opt1} & $ \! 3.17(1) \upperlower{0.43}{-1.593} \! $ & $ \! 4.01(4) \upperlower{0.63}{-2.10} \! $ & $ \! 4.44(8) \upperlower{0.72}{-2.37} \! $ \\
 \hline
 $\delta$ running scale {\tt opt2} & $ \! 3.90(1) \upperlower{0.71}{-1.13} \! $ & $ \! 5.44(4) \upperlower{1.07}{-1.82} \! $ & $ \! 6.49(8) \upperlower{1.27}{-2.23} \! $ \\
 \hline
 \multicolumn{4}{|c|}{\bbfl{}} \\
 \hline
  Baseline & 6.56(2) & 28.49(5) & 57.3(1) \\
 \hline
 $\delta$ fixed thr. scale $\mu_{\rm cut}$ & $ \! 3.41(5) \upperlower{0.14}{-1.04} \! $ & $ \! 4.18(8) \upperlower{0.13}{-0.85} \! $ & $ \! 4.5(2) \upperlower{0.2}{-0.9} \! $ \\
 \hline
 $\delta$ running scale {\tt opt1} & $ \! 2.89(4) \upperlower{0.52}{-1.66} \! $ & $ \! 3.35(8) \upperlower{0.88}{-2.40} \! $ & $ \! 3.5(2) \upperlower{1.1}{-2.9} \! $ \\
 \hline
 $\delta$ running scale {\tt opt2} & $ \! 3.72(5) \upperlower{0.80}{-1.21} \! $ & $ \! 5.10(9) \upperlower{1.36}{-2.15} \! $ & $ \! 6.1(2) \upperlower{1.7}{-2.8} \! $ \\
 \hline
 \end{tabular}

  \caption{\label{tab:ResultsSigmaCuts} NLO baseline and threshold
    corrections $\delta$ at NLOTC in pb for the \texttt{dt} sample with
    truth tops, $\mtt<M_{\rm cut}$ and no cut on $p^*$. The mass cuts
    are given in GeV. For each column we set $E_{\rm cut}=M_{\rm cut}-2m$
    in eq.~\eqref{eq:muthr} for the fixed scale. The running scale uses
    $E=\mtt-2m$ instead. The central scale factor and the scale
    variations are as in table~\ref{tab:ResultsF-nlothr}.}
  \end{center}
\end{table}

For the fixed scale, the values of \texttt{alphathrscale} are $5$,
$15$ and $25$~GeV for the three columns, respectively. The difference
between the running-scale \texttt{opt2} and fixed-scale corrections
increases with $M_{\rm cut}$. At $350$~GeV it is $0.24$~pb for
\thrt{} and $0.31$~pb for \bbfl{}. At $370$~GeV it reaches $1.35$
and about $1.6$~pb, respectively. In each case the fixed-scale
central value lies within the running-scale envelope.

\subsection{Estimate of missing higher-order corrections}
\label{sec:HO}

We estimate the effect of two contributions of relative order $\as^2$ to the
momentum-dependent Green's function. This is not meant to be added as errors to
our final predictions but rather to verify that they are consistent with them
within the quoted uncertainties.

The first contribution arises from the two-loop running of the coupling in the static
potential. With $c_1$ absorbed into the potential-scheme coupling, it reads
\begin{equation}
  \delta V_{\rm run}^{(2)}(q)
  = -\frac{4\pi a_\ell}{q^2}
    \left(\frac{\as(\mu)}{4\pi}\right)^2
    \left[\beta_0^2\log^2\frac{\mu^2}{q^2}
          +\beta_1\log\frac{\mu^2}{q^2}\right] \,,
  \label{eq:ho_running_potential}
\end{equation}
where $\beta_1=102-38n_f/3$. We omit the two-loop constant of the static
potential. We also include the iteration of the one-loop correction
$\delta V_\beta$ of eq.~\eqref{eq:deltaVbeta}. In terms of the Coulomb
resolvent $\operator{G}_C=(E+i\Gamma-\operator{H})^{-1}$, the two contributions read
\begin{align}
  \delta G_{\rm run}^{(2)}
    &= \langle\vec{0}|\operator{G}_C\,\delta\operator{V}_{\rm run}^{(2)}
       \operator{G}_C|\vec{p}\rangle \,, \nonumber\\
  \delta G_{\rm it}^{(2)}
    &= \langle\vec{0}|\operator{G}_C\,\delta\operator{V}_\beta
       \operator{G}_C\,\delta\operator{V}_\beta
       \operator{G}_C|\vec{p}\rangle \,.
  \label{eq:ho_green_insertions}
\end{align}
We evaluate these matrix elements numerically in momentum space. For each
colour representation $\ell$, the correction to the normalised square is
\begin{equation}
  \delta F_\ell^{(2)}
  = \frac{|\delta G^{(1)}|^2
      +2\,\mathrm{Re}\!\left[
        G_C^*\bigl(\delta G_{\rm run}^{(2)}+\delta G_{\rm it}^{(2)}\bigr)
        \right]}{|G^{(\as^0)}|^2} \,,
  \label{eq:ho_threshold_factor}
\end{equation}
where $G_C$, $\delta G^{(1)}$ and $G^{(\as^0)}$ are the Coulomb Green's
function, its first-order correction and the free Green's function,
respectively, at the same energy and momentum.

In the \thrt{} variant of \hvqg{} we use \texttt{multMatch=2} for both
the NLOTC prediction (option~\texttt{44}) and its higher-order extension,
which we denote by NLOHOTC (option~\texttt{47}). At fixed underlying
Born kinematics we add the correction to the Born term alone,
\begin{equation}
  \bar B_b^{\rm NLOHOTC}
  = \bar B_b^{\rm NLOTC}
    + B_b \sum_{\ell=\mathbf{1},\mathbf{8}}
      f^{(0)}_{b,\ell}\,\delta F_\ell^{(2)} \,.
  \label{eq:ho_matching}
\end{equation}
The hard remainder $K_b^{(1)}$ in eq.~\eqref{eq:hard_match_mult} and
the colour correction in eq.~\eqref{eq:hard_match_colour_insertion}
therefore retain the NLO threshold factors. In particular,
$|\delta G^{(1)}|^2$ enters only once, through eq.~\eqref{eq:ho_threshold_factor}.

\begin{figure}[htb]
  \centering
  \includegraphics[width=0.65\textwidth,page=2]{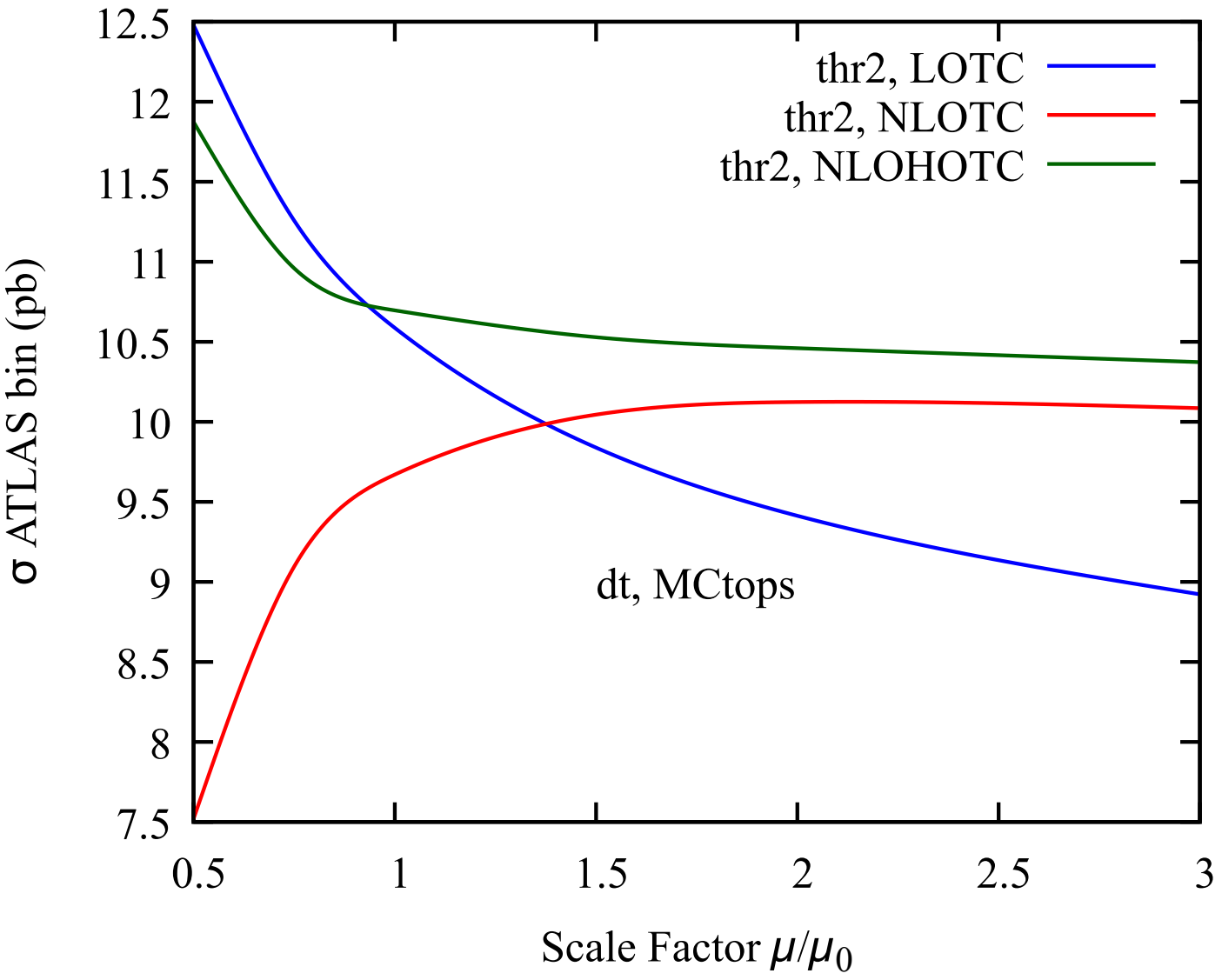}
  \caption{Scale dependence of the ATLAS-bin cross section for the
    \texttt{dt} sample of the NLO \thrt{} generator, with Monte Carlo
    truth tops (\texttt{MCtops}). The fixed reference scale is
    $\mu_0=\mu_{\rm cut}$ of eq.~\eqref{eq:muthr}.}
  \label{fig:scaleDepHO}
\end{figure}

For truth tops, the NLOHOTC cross section decreases as the scale
increases and lies above the NLOTC prediction throughout the range
shown in figure~\ref{fig:scaleDepHO}. The difference decreases from
$1.86$~pb at $\mu_{\rm fac}=0.75$ to $0.29$~pb at $\mu_{\rm fac}=3$.

\begin{table}[htb]
  \centering
  \setlength{\tabcolsep}{5pt}
   \begin{tabular}{|l|l|c|c|c|}
 \hline
 Top definition & Scale uncertainty & LOTC & NLOTC & NLOHOTC \\
 \hline
 \texttt{MCtops} & Envelope & $10.587(9)\upperlower{1.89}{-1.17}$ & $10.045(9)\upperlower{0.08}{-0.95}$ & $10.53(2)\upperlower{0.43}{-0.16}$ \\
 & Symmetrised & $10.587(9)\pm 1.89$ & $10.045(9)\pm 0.95$ & $10.53(2)\pm 0.43$ \\
 \hline
 $R=1.5$ & Envelope & $8.263(9)\upperlower{1.48}{-0.92}$ & $7.839(9)\upperlower{0.06}{-0.74}$ & $8.20(2)\upperlower{0.34}{-0.12}$ \\
 & Symmetrised & $8.263(9)\pm 1.48$ & $7.839(9)\pm 0.74$ & $8.20(2)\pm 0.34$ \\
 \hline
 \end{tabular}

  \caption{ATLAS-bin cross sections in pb for the \texttt{dt} sample of
    the NLO \thrt{} generator. Parentheses indicate Monte Carlo errors.
    For LOTC we take $\mu_{\rm fac}=1$ and form the scale envelope over
    $\{0.5,1,2\}$. For NLOTC and NLOHOTC we take $\mu_{\rm fac}=1.5$
    and use $\{0.75,1,1.5,2,3\}$.}
  \label{tab:ResultsF-nlothr-ho}
\end{table}

At our central scale, $\mu=1.5\,\mu_{\rm cut}$, the higher-order
terms increase the cross section by $0.48$~pb ($4.8\%$) for truth
tops and by $0.36$~pb ($4.6\%$) for reconstructed tops with $R=1.5$
(table~\ref{tab:ResultsF-nlothr-ho}).

For both top definitions, the NLOHOTC scale envelope lies entirely
above the NLOTC envelope. For truth tops the largest
NLOTC cross section is $10.12$~pb, while the smallest NLOHOTC cross
section is $10.37$~pb. For this sample, the NLOTC scale variation
extends only $0.08$~pb above the central value and
$0.95$~pb below it. We therefore retain the NLOTC central prediction
and take the larger absolute shift in both directions. The resulting
uncertainties of $\pm0.95$~pb for truth tops and $\pm0.74$~pb for
reconstructed tops cover the full NLOHOTC envelopes over the five
scale factors used in table~\ref{tab:ResultsF-nlothr-ho}.

\subsubsection{Available results for the inclusive Green's Function}
\label{sec:BKMP}

The inclusive $S$-wave Green's function for a colour-singlet $t\bar t$ pair
is known through N$^{3}$LO in the non-relativistic expansion from calculations
of $e^+e^-$ annihilation near threshold~\cite{Beneke:2015kwa,Beneke:2024sfa}.
The results of these publications are implemented in the 
public code \texttt{QQbar\_threshold}~\cite{Beneke:2016kkb}, which we adapt
to hadroproduction. We include the colour-octet Green's function through
NLO and the colour-singlet ${}^{1}S_0$ Green's function through NNLO.%
\footnote{%
  At NNLO we replace the ${}^{3}S_1$ projection appropriate to the vector
  current in $e^+e^-$ annihilation by the ${}^{1}S_0$ projection of the
  $1/m^2$ potentials in eq.~(4.57) of Ref.~\cite{Beneke:2013jia}.
  Applying eq.~(4.94) of that reference in $d=4-2\epsilon$ dimensions
  gives $V_{1/m^2}^{(0)}=-\epsilon/2$ in the normalisation of eq.~(4.98).
  The Darwin and spin--spin terms thus cancel in four dimensions, but
  their $\mathcal{O}(\epsilon)$ remainder yields a finite contribution
  when multiplied by an ultraviolet pole. We use the pole mass $m=172.5$~GeV,
  the complex energy $E+i\Gamma$ with $\Gamma=1.31$~GeV and the
  five-flavour \MSbar{} coupling $\as(\mu)$. We include non-Coulomb
  corrections and treat the shifts in the positions and residues of
  the Coulomb poles at fixed order.}
In the singlet channel we also retain the spin-independent third-order
corrections, omitting spin-dependent potential insertions and the
spin-singlet annihilation contribution at that order. We denote the
resulting predictions by BKMP, after the authors of Ref.~\cite{Beneke:2016kkb}.

Since we omit the NNLO and N$^{3}$LO matching corrections, we use these
results only to assess the size of missing higher-order terms in comparison
with our uncertainty estimate. They do not enter our final predictions.

\begin{figure}[htb]
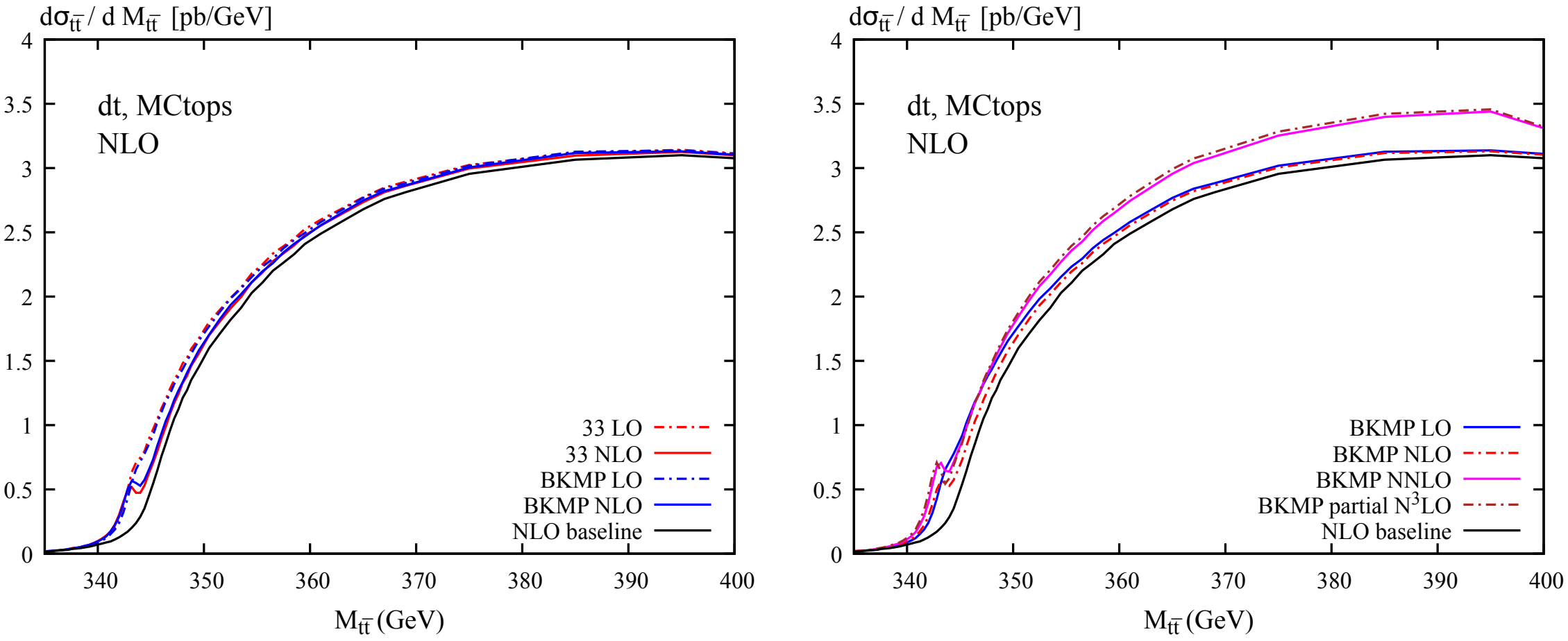

  \centering
  \includegraphics[width=0.49\textwidth,page=62]{paperPlots-MCtops}
  \hfill
  \includegraphics[width=0.49\textwidth,page=42]{paperPlots-MCtops}
  \caption{Top-pair invariant-mass distribution for the \texttt{dt} sample
    in \hvqg{}, with the top and antitop identified at Monte Carlo truth
    level. The left panel compares option~\texttt{33} with BKMP at LO and
    NLO in the threshold expansion. The right panel shows the successive
    BKMP approximations obtained with options~\texttt{40} (LO),
    \texttt{41} (NLO), \texttt{42} (NNLO) and \texttt{43} (partial
    N$^{3}$LO). The black curve in each panel is the NLO \hvqg{}
    baseline without threshold corrections.}
  \label{fig:BKMP}
\end{figure}

To isolate the corrections to the Green's function, we retain the NLO
\hvqg{} baseline and switch off the hard-matching correction. The
perturbative order quoted for each BKMP prediction therefore refers to the
Green's function. For the spectra in Fig.~\ref{fig:BKMP}, we use the
running Coulomb scale with $\mu_{\rm fac}=1.5$. The left panel compares
BKMP with option~\texttt{33} at LO and NLO.
The two implementations give
very similar threshold line shapes at both orders.
By default,
option~\texttt{33} absorbs the one-loop constant $c_1$ into the
potential-scheme coupling, whereas BKMP retains it in the NLO potential. This explains the mild difference near the peak.

In the right panel of Fig.~\ref{fig:BKMP}, the height of the local threshold
peak increases from $0.57$~pb/GeV at NLO to $0.71$~pb/GeV at NNLO. At both
orders the maximum lies in the $343.0$--$343.4$~GeV bin. At partial N$^{3}$LO
the highest bin is the adjacent one at $342.6$--$343.0$~GeV, again with a height
of $0.71$~pb/GeV. Higher-order shifts in the height and position of the
threshold peak are also observed in $e^+e^-$ annihilation~\cite{Beneke:2024sfa},
where such corrections were fully included. Also in our incomplete estimate, we
see that in order to get accuracy below $1$\,pb higher-order corrections beyond
NLO may be needed.

The NNLO enhancement persists well above the peak. Between $350$ and $400$~GeV,
the BKMP spectrum lies approximately $7.4$--$9.9\%$ above its NLO counterpart. A
possible cause of the marked increase at NNLO above threshold is the appearance
at this order of relativistic corrections. Roughly speaking, these corrections
arise from the expansion of the relativistic kinetic energy in powers of the
momentum, which is not very well behaved for large momenta. We remind the reader
that the scope of Ref.~\cite{Beneke:2024sfa} was confined to the region very
near threshold, where this problem does not appear.

For comparison, Fig.~4 of Ref.~\cite{Czakon:2015owf} shows the absolute
$\mtt$ spectrum for stable top quarks at the $8$~TeV LHC and, in the
middle panel, the NNLO/NLO ratio. The authors use MSTW2008 PDFs of the
corresponding order and central scales $\muR=\muF=m_t=173.3$~GeV (pole
mass). From their tabulated cross sections we obtain
$\sigma_{\rm NNLO}/\sigma_{\rm NLO}-1\simeq 15.3\%$, $7.4\%$ and $6.0\%$
in the $340$--$360$, $360$--$380$ and $380$--$400$~GeV bins, respectively.
Only the region above $2m_t=346.6$~GeV contributes to the first bin.

This comparison is qualitative. Ref.~\cite{Czakon:2015owf} includes the
full NNLO QCD correction, whereas in our $13$~TeV \texttt{dt} sample
the NNLO terms enter only through the Green's function. The event
selections and scale choices also differ. An NNLO prediction in the
transition region would require matching to the NNLO continuum and
subtracting the common fixed-order terms. We therefore regard the BKMP
spectrum for $\mtt>350$~GeV as illustrative.

Table~\ref{tab:ResultsF-BKMP} gives the cross section in the ATLAS bin,
defined by $\mtt<350$~GeV and $p^*<50$~GeV. For this integral we use the
fixed Coulomb scale $\mu=1.5\,\mu_{\rm cut}$, with $\mu_{\rm cut}$
defined in eq.~\eqref{eq:muthr}.

\begin{table}[H]
  \centering
  \setlength{\tabcolsep}{5pt}
   \begin{tabular}{|c|c|c|c|}
 \hline
 \multicolumn{4}{|c|}{NLO \texttt{thr2} cross section in the ATLAS bin (pb), $\mu=1.5\,\mu_{\rm cut}$} \\
 \hline
 \multicolumn{4}{|c|}{\texttt{dt} sample, \texttt{MCtops}} \\
 \hline
 LO BKMP & NLO BKMP & NNLO BKMP & partial N$^{3}$LO BKMP \\
 \hline
  8.513(8) & 8.311(8) & 9.374(9) & 9.637(9) \\
 \hline
 \end{tabular}

  \caption{Cross sections in the ATLAS bin, in pb, for the \texttt{dt}
    sample of the NLO \texttt{thr2} generator, with the top and antitop
    identified at Monte Carlo truth level. The four columns give the BKMP
    predictions with the Green's function evaluated at LO, NLO, NNLO and
    partial N$^{3}$LO, all at $\mu=1.5\,\mu_{\rm cut}$.}
  \label{tab:ResultsF-BKMP}
\end{table}

The cross section decreases from $8.513$~pb at LO to $8.311$~pb at
NLO. The NNLO correction raises it to $9.374$~pb, an increase of
$1.06$~pb. At partial N$^{3}$LO it reaches $9.637$~pb, a further
increase of $0.26$~pb. The cumulative increase of $1.33$~pb relative
to NLO is somewhat larger than the symmetrised NLOTC uncertainty of
$0.95$~pb for truth tops. The comparison is indicative. The inclusive
Green's function is integrated over the relative momentum of the pair,
so the acceptance of the $p^*$ cut depends on the event kinematics
supplied by \hvqg{}. In addition, the BKMP comparison omits the
hard-matching correction.

\section{Conclusions} \label{sec:Conc}
The present work is the last of a sequence of three publications regarding top
pair production and spin correlations near threshold. In the first publication,
Ref.~\cite{Nason:2025hix} (dubbed NRR in the present work), it was argued that,
since the experimental resolution on the top mass, and thus also on the mass of
the top pair, is quite poor, the relevant theoretical prediction can deal with a
smeared cross section, which by the uncertainty principle is sensitive only to
short distance phenomena. It was then argued that the formation of a toponium
bound state, which involves long distances, is largely irrelevant for the
computation of cross section and spin correlations, and so is the finite top
lifetime, that is again relatively long. The predictions presented in NRR were
thus computed using the non-relativistic approximation in the narrow width
limit. It was shown there that the first few orders of the perturbative
expansion were enough to obtain a relatively accurate prediction for the cross
section.

Further work on this subject was then performed in Ref.~\cite{Nason:2026oka}
(NPRR in the present work) to address some criticism regarding the possible
impact of higher orders and/or finite width effects. Perhaps more importantly,
the result of NRR was not applicable for the construction of a Monte Carlo
generator with sufficient accuracy near threshold. In fact a Monte Carlo must be
able to give a reasonably good representation of the final state including also
details that are not well measured by the experiments, while NRR was only
applicable to smeared cross sections.

In NPRR two Monte Carlo generators were improved with the inclusion of threshold
effects matched to the fixed order NLO calculation available in the Monte Carlo
generators. This was implemented by reweighting the cross section with the
threshold correction formula first obtained by Fadin and Khoze in
Ref.~\cite{Fadin:1988fn,Fadin:1987wz}. In NPRR it was also recognized that in
order to properly account for finite width effects the result of Fadin and Khoze
was not sufficient, and one should have instead used a resummation formula that
can accommodate off-shell tops. Such formula (see
eq.~(\ref{eq:masterThreshold})), which we dubbed ``exclusive'' in contrast with
the ``inclusive'' Fadin-Khoze formula, must also depend upon the relative
momentum of the top pair, and not only upon their invariant mass. It was also
found that, at the phase space level, standard cuts on the virtualities of the
top and antitop had a non-negligible impact on the cross section very near to
the nominal threshold, and it was unclear whether such suppression would have
persisted if the exclusive resummation formula was used.

The present work aimed at the construction of Monte Carlo generators with a
fully consistent treatment of the threshold region for off-shell tops, using the
exclusive resummation formula. Although much of the formalism needed here is not
new (having been developed in the past in the framework of top
pair production in $e^+e^-$ collisions), we have derived all what we needed from
scratch and in a self-contained framework. This allowed us to address issues
that are not so relevant in the $e^+e^-$ framework, like the separation of the
contribution of the (pseudo) bound states, and the isolation of the first few
orders in the perturbative expansion of the threshold corrections. We have found
the Sturm wavefunctions approach to the Green's function calculation to be
particularly useful for our purposes, allowing us to obtain very simple
expressions that are easily implemented into fast numerical code. This also
allowed us to obtain a simple analytical expression for the next-to-leading
order corrections to the threshold resummed result.

Regarding the effects of the phase space suppression due to cuts on the
invariant mass of the top quarks, we found that this effect is much less
pronounced when using the exclusive formula. More precisely, as illustrated in
Fig.~\ref{fig:massCutsStudy}, we find that the phase space suppression becomes
effective at smaller energies when the exclusive Green's function is considered
compared to the case of NPRR where only the phase space is
considered.

On the phenomenological side, we have presented results obtained with our
generators at the Les-Houches level, i.e. without including shower effects.
Nevertheless we have also considered a simple top quark reconstruction, by
defining the top mass as the mass of the system comprising the neutrino, the
lepton and a $b$-jet. In case of the \bbfl{} generator several radiated gluons
can be present in the final state, so that one can have a glimpse at the effects
of a full shower. On the other hand, we did not attempt to consider the full
shower since in that case top reconstruction becomes more complex, and a number
of other phenomenological issues must be addressed, which, we believe, are
better dealt with in the framework of an experimental analysis. We have focussed
in particular upon the cross section in what we dubbed ``the ATLAS
bin''~\cite{ATLAS:2026dbe}, i.e. in the region defined by an upper cut on the
mass of the top pair equal to 350~GeV, and an upper cut on the top
three-momentum in the $t{\bar t}$ rest frame equal to 50~GeV. In this threshold
region the experimental collaboration adds to its nominal generator a
contribution computed using some model of threshold enhanced correction whose
normalization is fitted to data. Lacking a more precise definition of what is
measured, we believe that the cross section in this region is the best we can
compute to attempt to interpret the experimental results.

At NLO with leading threshold corrections, the momentum-dependent
prescription increases the ATLAS-bin cross section relative to the
inclusive prescription by about $1$~pb for reconstructed tops and by
$1.5$--$2$~pb for truth tops. Including the next-to-leading threshold
corrections reduces the central predictions, particularly for \bbfl{}.
Our recommended results are given in table~\ref{tab:ResultsF-nlothr}.
For \thrt{}, the symmetrised scale uncertainties cover the higher-order
corrections to the momentum-dependent Green's function considered in
Section~\ref{sec:HO}. The separate estimate based on the inclusive
Green's function in Section~\ref{sec:BKMP} gives comparable
shifts, albeit subject to the limitations discussed there.

In the present work, we have included a number of important improvements in the
calculation of the threshold corrections, especially regarding the treatment of
off-shell tops and the inclusion of higher orders. In NRR and NPRR simpler
approaches were adopted, arguing on a physical ground that they should have
captured the most important effects. Our findings confirm this expectation. In
Tab.~4 of NPRR, a comparison is shown of the {\tt thr1} and {\tt thr2}
generators, the first one neglecting completely finite-width effects. Looking at
the central values and scale variations of these predictions we see that they
nicely overlap. The {\tt thr2} predictions there are almost equal to ours
(obtained with the option {\tt ithreshold 33}) with small differences due to top
reconstrunction. Furthermore our best predictions ({\tt ithreshold 44} including
NLO threshold corrections) are also in fair agreement with the previous results.
Nevertheless, our results are more accurate, they are not more demanding
numerically, and thus we encourage their use.

In all the approaches of NRR, NPRR and the current work, the perturbative
expansion of the threshold corrections in the ATLAS bin are well behaved, and
that once the third order (i.e. N$^3$LO term) is included, most of the cross
section enhancement is captured.

The experimental collaborations fit a cross section for the threshold
effects~\cite{CMS:2025kzt,ATLAS:2026dbe}, simulated either by adding a sample
for the production of a fictitious pseudoscalar decaying into a top pair near
threshold or using some models for threshold-enhanced contributions, with a
cross section of nearly nine picobarn, tantalizing close to our result in the
ATLAS bin. In the single lepton channel, CMS~\cite{CMS:2026ani} reports somewhat
smaller cross sections. Whether their finding represents an excess over the
Standard Model prediction depends upon the value of the cross section in the
ATLAS bin obtained with their baseline generator. Unfortunately, such value does
not appear in the experimental publications.

\section*{Acknowledgments}
We thank M. Beneke, G. Pelliccioli, E. Re and L. Rottoli for discussion, and M.
Beneke, E. Re and L. Rottoli for valuable comments on the manuscript. The work
of LB was funded by the European Union (ERC, grant agreement No.~101044599).
Views and opinions expressed are, however, those of the authors only and do not
necessarily reflect those of the European Union or the European Research Council
Executive Agency. Neither the European Union nor the granting authority can be
held responsible for them. The authors acknowledge the support of Large Language
Models for some code implementation and in the editing process of this
manuscript.

\appendix

\section{Computation of $S^{\rm an}$}\label{app:S_an}
In this section we present a derivation of Eq~\eqref{eq:SanalyticExplicit1}
obtained performing the bilateral sum in Eq~\eqref{eq:San0}. We first work on the
unit circle, $z=e^{i\theta}$ with $0<\theta<2\pi$, and take $b\notin\mathbb Z$.
Defining
\begin{equation}
    {\cal B}(b,\theta)
    \equiv\sum_{n\in\mathbb Z}e^{in\theta}f(-n;b)\,,
    \label{eq:Bdefinition}
\end{equation}
the analytic contribution is $S^{\rm an}=-{\cal B}$. All Fourier
identities below are understood on this boundary before analytic continuation.

\paragraph{The basic Fourier kernel.}
We introduce the quantities
\begin{equation}
  L_z\equiv\log(-z^{-1}),\qquad
  {\cal J}(b,z)=\frac{\pi e^{bL_z}}{\sin(\pi b)},
  \label{eq:Jdefinition}
\end{equation}
with the same branch used for the leading Coulomb Green's function. In particular,
on the unit circle it gives $L_z=i(\pi-\theta)$. The Fourier coefficients of
$ {\cal J}$ are easily computed by direct integration
\begin{equation}
    [z^n]{\cal J}
    =\frac{1}{2\pi}\int_0^{2\pi}
    \frac{\pi e^{ib(\pi-\theta)}}{\sin(\pi b)}
    e^{-in\theta}\,d\theta
    =\frac{e^{i\pi b}(1-e^{-2\pi ib})}
    {2i\sin(\pi b)(b+n)}
    =\frac{1}{b+n},\qquad n\in\mathbb Z,
    \label{eq:JFourier}
\end{equation}
and we have introduced the notation $[z^n]$ to denote a boundary Fourier
coefficient. The remaining terms in $f(-n;b)$, see Eq~\eqref{eq:fnb}, contain
digammas and the scale logarithm $L_{\mu}$. It is convenient to introduce the
quantities
\begin{equation}
    D_b=L_z-\pi\cot(\pi b),\qquad
    A_b=\psi(1-b)+\gamma_E,\qquad T_b=A_b-L_\mu.
    \label{eq:Dbapp}
\end{equation}
In particular, the first term is related to $ {\cal J}$ by differentiation with
respect to $b$ at fixed $z$:
\begin{equation}
    \partial_b{\cal J}={\cal J}D_b,\qquad
    \partial_b^2{\cal J}
    ={\cal J}\left[D_b^2+\pi^2\csc^2(\pi b)\right].
    \label{eq:JsecondDerivative}
\end{equation}

\paragraph{Reduction of the digamma coefficients.}
We turn to the digamma terms. Introducing $a_n=b+n$, we define
\begin{equation}
    d_n=\psi(b)-\psi(a_n),\qquad q_n=\frac{d_n}{a_n}.
    \label{eq:qnDefinition}
\end{equation}
The identities
$\psi(a_n+1)=\psi(a_n)+1/a_n$ and
$\psi(1-a_n)=\psi(a_n)+\pi\cot(\pi b)$ give
\begin{equation}
  a_n^2 f(-n;b)
  =1-\frac{b}{a_n}+nT_b-(n-b)d_n.
\end{equation}
Equivalently,
\begin{equation}
    f(-n;b)
    =-q_n+\frac{2bq_n}{a_n}
     +\frac{T_b}{a_n}
     +\frac{1-bT_b}{a_n^2}-\frac{b}{a_n^3}.
    \label{eq:fminusnCoefficients}
\end{equation}
To sum $q_n$, we first use the recurrence
\begin{equation}
    d_n-d_{n-1}=-\frac{1}{b+n-1}.
\end{equation}
Writing ${\cal D}=\sum_n z^n d_n$ and reindexing the recurrence
implies, away from $z=1$,
\begin{equation}
    (1-z){\cal D}=-z{\cal J},\qquad
    {\cal D}=-\frac{z}{1-z}{\cal J}.
    \label{eq:Dsum}
\end{equation}
Since $d_n$ grows logarithmically, this intermediate Fourier sum is
interpreted distributionally or by Abel regularization.

We introduce the Fourier multiplier
\begin{equation}
    {\cal L}_b=b-i\partial_\theta=b+z\partial_z.
    \label{eq:FourierMultiplier}
\end{equation}
We observe that its effect is that of multiplying the coefficient of $z^n$ by
$a_n$. Moreover, ${\cal L}_b{\cal J}=0$ for $0<\theta<2\pi$.
We then set ${\cal K}=\sum_n z^n q_n$ so that
\begin{equation}
  {\cal L}_b{\cal K}={\cal D}\,.
  \label{eq:FourierMultiplierK}
\end{equation}
Using the ansatz ${\cal K}={\cal J}h$, Eq.~\eqref{eq:FourierMultiplierK} implies
$z\partial_z h=-z/(1-z)$. The solution is $h=\log(1-z)+C_K(b)$, where the
boundary $C_K=A_b$ is fixed by the condition $q_0=0$. Indeed,
\begin{equation}
    [z^0]\bigl({\cal J}\log(1-z)\bigr)
    =-\sum_{j=1}^{\infty}\frac{1}{j(b-j)}
    =-\frac{A_b}{b}.
    \label{eq:logZeroMode}
\end{equation}
Thus, the explicit expression of the kernel ${\cal K}$ relevant for the
summation of the digamma terms is
\begin{equation}
    {\cal K}={\cal J}\left[A_b+\log(1-z)\right].
    \label{eq:Kdefinition}
\end{equation}
The product coefficients in Eq.~\eqref{eq:logZeroMode} can be obtained by first
expanding $\log(1-rz)$ for $r<1$ and taking $r \to 1$, and the resulting
coefficient sum converges absolutely.

\paragraph{A first-order equation for the bilateral sum.}
We now make the ansatz
\begin{equation}
    {\cal B}={\cal J}{\cal G}.
    \label{eq:bilateralAnsatz}
\end{equation}
After multiplying Eq.~\eqref{eq:fminusnCoefficients} by $a_n$, we perform the
Fourier sum algebrically thanks to kernels ${\cal J}$ and ${\cal K}$. We get
\begin{equation}
    {\cal L}_b{\cal B}
    =-{\cal D}+2b{\cal K}
      +(1-bT_b){\cal J}+b\partial_b{\cal J},
    \qquad 0<\theta<2\pi.
\end{equation}
The constant coefficient sequence $T_b$ contributes only a periodic
delta function at $\theta=0$ and hence is absent on this open interval.
Using Eqs.~\eqref{eq:Dsum} and \eqref{eq:Kdefinition}, together with
${\cal L}_b({\cal J}{\cal G})={\cal J}z\partial_z{\cal G}$,
we obtain the differential equation
\begin{equation}
  z\partial_z{\cal G}
  =\frac{z}{1-z}+2b\log(1-z)
  +1+b(A_b+L_\mu)+bD_b.
    \label{eq:Gode}
\end{equation}
Since $z\partial_zD_b=-1$ and
$z\partial_z\operatorname{Li}_2(z)=-\log(1-z)$, its integral is
\begin{equation}
  {\cal G}
  =-\log(1-z)-2b\operatorname{Li}_2(z)
  -\left[1+b(A_b+L_\mu)\right]D_b
  -\frac{b}{2}D_b^2+C(b).
  \label{eq:Gprimitive}
\end{equation}

\paragraph{Fixing the integration constant.}
The remaining constant is determined by the boundary condition $f(0;b)=0$,
namely $[z^0]({\cal J}{\cal G})=0$. Equation~\eqref{eq:JsecondDerivative}
provides
\begin{equation}
    [z^0]({\cal J}D_b)=-\frac{1}{b^2},\qquad
    [z^0]({\cal J}D_b^2)
    =\frac{2}{b^3}-\frac{\pi^2\csc^2(\pi b)}{b}.
\end{equation}
The remaining dilogarithm coefficient follows from performing the sum of the
dilogarithmic term
\begin{equation}
\begin{split}
    [z^0]\bigl({\cal J}\operatorname{Li}_2(z)\bigr)
    &=\sum_{j=1}^{\infty}\frac{1}{j^2(b-j)}
      =\frac{\pi^2}{6b}+\frac{A_b}{b^2},
\end{split}
    \label{eq:dilogZeroMode}
\end{equation}
where we used
\begin{equation}
    \frac{1}{j^2(b-j)}
    =\frac{1}{bj^2}+\frac{1}{b^2}
       \left(\frac{1}{j}+\frac{1}{b-j}\right).
\end{equation}
Substituting these coefficients and Eq.~\eqref{eq:logZeroMode}
into Eq.~\eqref{eq:Gprimitive} yields
\begin{equation}
    0=\frac{L_\mu+C(b)}{b}-\frac{\pi^2}{3}
      +\frac{\pi^2}{2}\csc^2(\pi b),
\end{equation}
and hence
\begin{equation}
    C(b)=-L_\mu+\frac{b\pi^2}{3}
          -\frac{b\pi^2}{2}\csc^2(\pi b).
    \label{eq:Gconstant}
\end{equation}
Equations~\eqref{eq:bilateralAnsatz}, \eqref{eq:Gprimitive}, and
\eqref{eq:Gconstant} determine the bilateral continuation.  Retaining
its minus sign in Eq.~\eqref{eq:bilateralDecomposition}, the analytic
contribution is
\begin{equation}
    S^{\rm an}(b,z)=-{\cal J}(b,z){\cal G}(b,z).
    \label{eq:SanalyticCompact}
\end{equation}
Explicitly,
\begin{equation}
\begin{split}
    S^{\rm an}(b,z)
    ={}&\frac{\pi e^{bL_z}}{\sin(\pi b)}
    \Bigg\{
       L_\mu+\log(1-z)
       -2b\left[\frac{\pi^2}{6}-\operatorname{Li}_2(z)\right]
\\
    &\qquad
       +\left[1+b(L_\mu+A_b)\right]D_b
       +\frac{b}{2}\left[D_b^2+\pi^2\csc^2(\pi b)\right]
    \Bigg\}.
\end{split}
\label{eq:SanalyticExplicit}
\end{equation}
The logarithm and dilogarithm branches are continued consistently
with $L_z$ from the unit-circle boundary into the physical region
$|z|<1$.


\section{Next-to-Leading Correction to the Fadin-Khoze formula}
\label{app:FadinKhozeNLO}
The coordinate space analog of eq.~\ref{eq:deltaGdouble}
is immediately written as
\begin{equation}
  \delta G(E,\vec{r},\vec{0})
  =-\frac{\aell c_\beta}{4}\sum_{n,k=1}^\infty
  \frac{\psi_{n}(\vec{r})\psi_{k}(0)}{x^2(b-n)(b-k)} {\cal M}_{nk}.
\end{equation}
Using our expression for the Sturm wavefunction,
eqs.~(\ref{eq:Psir}) and~(\ref{eq:psi0}), we find
\begin{eqnarray}
  \delta G(E,\vec{r},\vec{0})
  &=&-\frac{\aell c_\beta}{4\pi}
      \sum_{n,k=1}^\infty \frac{\kappa^2\sqrt{n k}\mathcal{M}_{nk}}{x^2(b-n)(b-k)}
      \frac{e^{-\kappa r}}{n}L^1_{n-1}(2\kappa r)
      \nonumber \\
  &=&-\frac{\aell c_\beta m^2}{4\pi}\sum_n f(n;b) \frac{e^{-\kappa r}}{n}L^1_{n-1}(2\kappa r)\,,
\end{eqnarray}
where the second equality was obtained using eq.~(\ref{eq:fnbdef}) (see also eq.~(\ref{eq:fnb})).
We must compute
\begin{equation}
\delta \rho = -\frac{1}{\pi}\,\lim_{r\to 0}{\rm Im} \delta G(E,\vec{r},\vec{0})
=\frac{\aell c_\beta m^2}{4\pi^2} \lim_{r\to 0} {\rm Im}
\left[ \sum_{n=1}^\infty f(n,b)
       \left(\frac{e^{-\kappa r}}{n}L^1_{n-1}(2\kappa r)\right)\right].
\end{equation}
Again, using the identity $L^1_{n-1}(0)=n$ one is tempted to drop the
factor in the
round bracket. But this could only be done if the remaining sum was convergent.
The asymptotic behaviour of $f(n;b)$ for large $n$ is
\begin{equation}
  f(n,b)\approx \frac{L_\mu-\gamma_E-\log n}{n}+{\cal O}
  \left(\frac{\log n}{n^2}\right).
\end{equation}
So, we can proceed by subtracting and adding back $f(n;0)$ to $f(n;b)$,
so that
\begin{equation}
  \delta\rho=\frac{\aell c_\beta m^2}{4\pi^2}\left\{{\rm Im}
    \sum_{n=1}^\infty \left[f(n;b)-f(n;0)\right] + Q\right\}, 
\end{equation}
where
\begin{equation}
  Q=\lim_{r\to 0}{\rm Im}  \sum_{n=1}^\infty f(n;0)
  \frac{e^{-\kappa r}}{n}L^1_{n-1}(2\kappa r).
\end{equation}
We have
\begin{equation}
  \frac{f(n;0)}{n}=\frac{1+ n(L_\mu-\psi(n+1)-\gamma_E)}{n^3}=\frac{L_\mu-H_{n-1}}{n^2}
\end{equation}
where $H_N(n)$ are the Harmonic numbers. We find the following identity
\begin{equation}
  \sum_{n=1}^\infty \frac{H_{n-1}\,L^1_{n-1}(y)}{n^2}
  = \frac{1}{2}(1-\gamma_{E}-\log y)^{2}+\frac{1}{2}-\frac{\pi^{2}}{12} + o(y^{0})\,.
\end{equation}
Combining this result with eq.~\eqref{eq:Lon2sum},
and recalling that $y=2\kappa r$ and
$L_\mu=\log(\mu/(2\kappa))$, we obtain
\begin{align}
  Q &= \lim_{r\to0}\mathrm{Im}\left\{
    \frac{1}{2}L_\mu^2
    -\frac{1}{2}\left[1-\gamma_E-\log(\mu r)\right]^2
    -\frac{1}{2}+\frac{\pi^2}{12}
  \right\}
  \nonumber\\
  &=\mathrm{Im}\left(\frac{1}{2}L_\mu^2\right).
\end{align}
This leads to the result
\begin{equation}\label{eq:rhoNLO}
    \rho=\frac{\aell c_\beta m^2}{4\pi^2} {\rm Im}\left\{\frac{1}{2} L_\mu^2
    + \sum_{n=1}^\infty \left[f(n;b)-f(n;0)\right]  \right\}. 
\end{equation}

\section{Published Code}\label{app:powheg_input}
The calculations presented in this work have been made available in the directories
\begin{Verbatim}[fontsize=\small]
POWHEG-BOX-V2/hvq/NonRelativisticCorrections2/
POWHEG-BOX-RES/b\_bbar\_4l/NonRelativisticCorrections2/
\end{Verbatim}
of the \POWHEGBOX{} git repository.

For both generators, the default settings perform the calculation of threshold
corrections to our best available accuracy, corresponding to the parameter
{\tt ithreshold 44}.
The option controlling the scale factor is {\tt coulombScaleFact}, which is set
by default equal to 1.5. The effect of scale variations can also be set by reweighting.
For example, including the following lines in the {\tt powheg.input} file
\begin{Verbatim}[fontsize=\small]
rwl_file '-'
<initrwgt>
<weightgroup name='threshold'>
<weight id='2'> coulombScaleFact=0.75 </weight>
<weight id='3'> coulombScaleFact=1    </weight>
<weight id='4'> coulombScaleFact=2    </weight>
<weight id='5'> coulombScaleFact=3    </weight>
</weightgroup>
</initrwgt>
\end{Verbatim}
leads to the appearance of four weights following each event in the Les Houches file,
corresponding to the different choice of scale factors. Inserting instead the
line~{\tt ithreshold 0} in the {\tt powheg.input} file, no threshold corrections
are included, and the program behaves as the default \POWHEG{}.
By default, the program uses a running scale choice. In order to use a scale appropriate
to a given $\mtt$ cut one includes the line `{\tt alphathrscale }$\langle E_{\rm cut}\rangle$`
with $E_{\rm cut}=\mtt^{\rm (cut)}-2m$, as illustrated in this work. Both the {\tt ithreshold}
and the {\tt alphathrscale} keys can be used for reweighting.

A user interested to run the program to produce predictions for experimental analysises should
not need to make any other adjustments

\subsection{Further flags}
A number of other options are available, both for the purpose of theoretical studies, and in order
to reproduce some of the results presented in this and previous works.
We list them below
\begin{Verbatim}[fontsize=\footnotesize]
  ithreshold 33                  ! Use of the inclusive (Fadin's Khoze) Green's function.
  effAlpha 1          (default)  ! Use of the coupling in the Coulomb scheme
  coulombScaleFact  1.5          ! Scalefactor for thr threshold corrections calculation
  thr_nlo_effects 1   (default)  ! Inclusion of NLO corrections to the Green's function
  multMatch 1    (bb4l default)  ! Activate multiplicative matching.
  multMatch 2    (thr2 default)  ! Activate multiplicative matching (see eq....)
  include_GrNLOsq 1    (for 44)  ! Include the square of the NLO correction to the Green's function
  ithreshold 45                  ! Compute only the contribution of the bound states.                  
  ithreshold 46                  ! As above, but including the interference with the continuum
\end{Verbatim}
The settings \texttt{ithreshold 33}, \texttt{coulombScaleFact 1},
\texttt{thr\_nlo\_effects 0} and \texttt{multMatch 0} should reproduce
the results of NPRR.

\bibliographystyle{JHEP} \bibliography{ttbcorr.bib}
 
\end{document}